\documentclass[11pt]{article}
\usepackage[utf8]{inputenc}
\usepackage[T1]{fontenc}
\usepackage{graphicx}
\usepackage[letterpaper,margin=1in]{geometry}
\usepackage{booktabs}
\usepackage{array}
\usepackage{longtable}
\usepackage[font=small,labelfont=bf]{caption}
\usepackage{amsmath,amssymb}
\usepackage{textcomp}
\usepackage{xurl}
\usepackage[hidelinks]{hyperref}
\usepackage[most]{tcolorbox}
\usepackage{microtype}

\newtcolorbox{promptbox}{breakable, enhanced, colback=gray!6, colframe=gray!45, boxrule=0.4pt, arc=1pt,
  left=4pt, right=4pt, top=3pt, bottom=3pt, fontupper=\small\sffamily}

\title{\vspace*{-1.8em}Exploring multicellular regulatory networks with a multi-agent AI system}
\author{%
  \normalsize
  \begin{tabular}{@{}l@{\hspace{5em}}l@{}}
    \textbf{Xiao Xiao} & \textbf{Jiashu He}\\
    Yale University & University of Pennsylvania\\
    \href{mailto:xiao.xiao.xx244@yale.edu}{\small\texttt{xiao.xiao.xx244@yale.edu}} &
    \href{mailto:jiashuhe@seas.upenn.edu}{\small\texttt{jiashuhe@seas.upenn.edu}}\\[1.1em]
    \textbf{Sizhuang He} & \textbf{Shiyang Zhang}\\
    Yale University & Yale University\\
    \href{mailto:sizhuang.he@yale.edu}{\small\texttt{sizhuang.he@yale.edu}} &
    \href{mailto:shiyang.zhang@yale.edu}{\small\texttt{shiyang.zhang@yale.edu}}
  \end{tabular}}
\hypersetup{pdfauthor={Xiao Xiao, Jiashu He, Sizhuang He, Shiyang Zhang}}
\date{}

\begin{document}

\maketitle
\vspace{-2em}

\begin{abstract}
\noindent
Identifying ligand--receptor interactions that drive pathogenic cell states can reveal targets for therapeutic
intervention. Yet linking intercellular signals to downstream transcriptional programs remains challenging: it
requires both single-cell spatial resolution and transcriptome-wide coverage from scRNA-seq and imaging-based
spatial transcriptomics but imputation results varies across methods, statistical models with different inductive
bias and assumpations often disagree, and running multiple pipelines and evaluating their predictions against
existing database and literature remain labor-intensive. Here we present MCRN-agent, a multi-agent framework for
exploring multicellular regulatory networks through a graphical interface and natural-language queries. Given
paired imaging-based spatial transcriptomics and single-cell RNA sequencing data, MCRN-agent prioritizes LR
interactions by consensus across imputation methods and spatial signaling models, then integrates evidence from 12
curated resources and the literature through large language model reasoning. In breast cancer and Alzheimer's
disease, MCRN-agent identified LR interactions significantly associated with \textit{MRC1} expression in
tumor-associated macrophages and microglial immune activation, respectively, with support across imputation
methods and statistical models, databases and published studies. MCRN-agent enables systematic exploration of
multicellular regulatory networks and prioritization of signaling interactions for experimental investigation.
\end{abstract}

\begingroup\linespread{0.955}\selectfont
\section{Introduction}

Cells in a tissue continuously exchange signals with their neighbors. When a ligand from a sender cell binds its
receptor on a receiver cell, the signal is relayed to transcription factors (TFs), which change the expression of
target genes in the receiver. These ligand--receptor (LR)$\rightarrow$TF$\rightarrow$target cascades connect the cells
of a tissue into a multicellular regulatory network whose rewiring underlies development, homeostasis and disease
\cite{armingol2021deciphering,armingol2024diversification}. Most analyses of cell--cell communication (CCI) ask which
cell types communicate and through which LR pairs \cite{li2026ccimethods,armingol2024diversification}; a key
aspect remains far less addressed: which CCI events, mediated by which LR pairs, cause a change of interest in the receiver cells?

This question matters because it leads directly to mechanism and to drug targets. A pathogenic process in a cell type
is often visible as the abnormal expression of a set of target genes, and the LR interaction upstream of this
expression is the intercellular signal that drives the pathogenic cell state---and therefore a pathway that can be
targeted to reverse it. In cancer, for example, immune suppression appears as a dysfunctional T-cell state with
increased expression of inhibitory and regulatory markers such as \textit{FOXP3} and \textit{TIGIT}. Tracing this state
to its upstream signals identified CTLA4-associated signaling as a regulator of the immune-suppressive program, and
blocking this checkpoint axis relieves immune suppression by restoring T-cell activation and effector function,
thereby enhancing antitumor immunity \cite{leach1996ctla4,hodi2010ipilimumab}. Such regulation is also specific to
the receiver: CTLA4 signaling acts mainly on the transcriptional programs of T cells and other immune cells, not on
those of unrelated compartments such as stromal cells. The question must therefore be asked for a defined receiver
and a defined readout: \emph{in a given receiver cell type, which LR interactions regulate a target gene, or a gene
program, of interest?} However, validating these ligand-to-target-gene (LR--TG) links experimentally requires the development of molecules that selectively interfere with LR interactions, followed by perturbation screening in multicellular systems. The technical complexity and cost of such experiments motivate computational approaches to prioritize candidate LRs with the greatest potential to regulate a target gene or gene program in a specific receiver cell type.

Imaging-based spatial transcriptomics (IST) technologies, such as MERFISH, Xenium and CosMx, now measure gene
expression in hundreds of thousands of single cells while preserving their positions
\cite{chen2015merfish,janesick2023xenium,he2022cosmx}, so that the neighbors a receiver cell can actually communicate with
are observed rather than assumed, in contrast to earlier technologies without spatial single-cell resolution
\cite{stahl2016visium}. However, IST measures a targeted panel of genes instead of full transcriptomics, which often misses the
ligands, receptors, TFs, or even the target gene of interest. To enable the analysis of CCI and other biological questions that require spatial coordinates, single-cell resolution, and full transcriptomics, methods integrating the IST data
with single-cell RNA sequencing (scRNA-seq) of the same tissue 
\cite{biancalani2021tangram,abdelaal2020spage,haviv2025envi,chen2024maxfuse,li2024stdiff,li2025spaim,liu2026vista,yang2026emerge} have been developed. 
However, these imputation methods' accuracy varies across datasets and genes \cite{li2022benchmarking} with different model-derived inductive biases. CCI inference has likewise produced many
methods. Early methods score the co-expression of LR pairs between cell types in dissociated cells using curated LR
catalogs \cite{efremova2020cellphonedb,jin2021cellchat}, or link ligands to their downstream targets through prior
signaling networks \cite{browaeys2020nichenet}. Spatial methods add distance constraints and model how a cell's
neighborhood shapes its state, using collective optimal transport \cite{cang2023commot}, knowledge graphs
\cite{shao2022spatalk} and multiview or graph neural network models of the niche
\cite{tanevski2022misty,fischer2023ncem}. A subset of spatial methods relates the LR signals that a receiver cell
receives to the expression of a target gene in that cell, and so addresses the question above directly: graph
transformers interpreted at the level of LR pairs (GITIII) \cite{xiao2025gitiii}, multi-view graph convolution over
communication events (HoloNet) \cite{li2023holonet}, multilayer LR$\rightarrow$TF$\rightarrow$target networks
(stMLnet) \cite{yan2025stmlnet}, information-theoretic ligand--target activity (Renoir) \cite{rao2026renoir} and
single-cell LR signaling scores (CytoSignal) \cite{liu2024cytosignal}. However, each of them encodes different assumptions,
relies on a different prior-knowledge resource and returns a differently shaped output, and systematic comparisons
have repeatedly found that CCI methods and resources disagree on the same data
\cite{dimitrov2022comparison,liu2022evaluation,dimitrov2024liana}.
Few benchmarks directly measure how perturbing a specific LR interaction alters gene expression in receiver
cells within a multicellular system. Several methods have therefore been evaluated in part using simulations
\cite{yan2025stmlnet,liu2024cytosignal}, making it difficult to determine which model will perform best in a
given tissue.

Answering the question therefore remains laborious, for four reasons. First, the workflow is fragmented and needs
extensive human intervention \cite{wang2025spatialagent}: the methods live in conflicting Python and R environments and
score on incompatible scales, and the analyst must respect the structure of the data---pairing each donor's IST with
that donor's scRNA-seq, withholding the target from integration, never linking cells across sections. Second, without
ground truth no single model can be trusted, and because imputations differ, a robust answer needs several CCI and
integration methods, multiplying the work beyond what is practical by hand. Third, the result is a ranked list that is
hard to evaluate: previous studies typically stop there, whereas narrowing it to the few candidates worth testing
requires curated databases---some of which the methods used as priors, making agreement circular---and the literature
on tens of candidates. Fourth, multi-donor results must be aggregated without hiding their heterogeneity, and
unrecorded decisions hinder reproduction.

Large language model (LLM) agents, which interleave reasoning with calls to external tools \cite{yao2023react}, are a
natural way to remove these barriers. Agents such as Biomni, SpatialAgent and CellAgentChat now plan experiments
\cite{boiko2023coscientist,bran2024chemcrow,qu2025crisprgpt,roohani2025biodiscoveryagent,swanson2025virtuallab},
automate omic and spatial analyses \cite{zhou2024autoba,xiao2024cellagent,huang2025biomni,wang2025spatialagent},
nominate therapeutic targets \cite{zhang2025origene} and mine public profiles for aging interventions
\cite{ying2025clockbase}, and domain-specific tools, planning templates, validated tools, and checks against curated
databases make them more reliable
\cite{wang2025spatialagent,zhang2025origene,miao2026paper2agent,wang2025geneagent,raghavan2025cellagentchat}.
However, no existing agentic system combines several spatial LR--TG link inference and IST-scRNA-seq integration computational methods
with verifiable database and literature evidence for candidates.

Here we present MCRN-agent (Multi-Cellular Regulatory Network agent), a multi-agent AI system built on one intuition:
without ground truth, an LR interaction is a credible regulator only if it survives independent tests---recovery by statistical
models that are built on different assumptions, consistency across imputations, and agreement with knowledge from
outside the databases and literature. MCRN-agent automates each test: Given a specimen-paired IST and scRNA-seq dataset, it imputes the full transcriptome into every spatial cell with
several integration methods, so that every LR pair is analyzed at single-cell resolution; ranks candidates by their
measured consensus over the combinations of five validated spatial CCI methods and these imputations; helps researchers narrow the list
with curated databases and verified literature quotes; reasons where this evidence is silent; and writes a report that carries the evidence from the data together with
database- and literature-based reasoning. It operates in plain language, and every number comes from deterministic code and rigorous LLM reasoning. We applied MCRN-agent to breast cancer and Alzheimer's disease datasets to evaluate its utility and identified both previously reported and potentially novel LR interactions associated with M2 macrophage polarization in breast cancer and microglial immune-response activation in Alzheimer's disease.

\section{Results}

\subsection{MCRN-agent overview}

Given one or more paired IST and scRNA-seq datasets, as well as the question of which LR is causing the biological process described in natural language, or a gene, or a gene list of interest in a receiver cell type, MCRN-agent proceeds as an expert would when no ground truth exists: believe a candidate only if it survives
independent tests---recovery by models that make different assumptions, consistency across imputations of the unmeasured genes and across donors, and support from databases and
papers, with each part given to a specialized agent (Fig.~\ref{fig:overview}a--c). In general, the workflow of MCRN-agent proceeds in five steps.

\paragraph{Step 1, input refinement: from a question to a study.} The question is asked in words, but every method
needs exact inputs. A wrong label column, an unpaired donor, or a target that leaks into its own predictors silently
corrupts every later result. The \emph{study-proposal subagent} reads the user's files, understands the data structures, proposes the study (cell-type, data normalization, section and donor columns, and receiver labels), and checks the donor pairing. To convert the user's natural language question input about the target biological process of interest into codes and configurations that statistical methods require, the
\emph{target-resolution subagent} searches the web for the program's downstream and effector genes, and code keeps only
genes that the receiver specifically expresses in the user's data and that are not
ligands or receptors of the methods.

\paragraph{Step 2, integration: the full transcriptome, under several imputations.} A regulator cannot be found if its
ligand or receptor is not measured, and IST panels measure both partners of very few LR pairs: a panel of a few hundred genes typically covers both partners of only one or two. To get the full LR list, MCRN-agent imputes every gene of the scRNA-seq reference into every IST cell from the donor's own
reference, so that the spatial cells now have full transcriptomic features and full LR genes that enable downstream statistical methods to run. Notably, the target genes are withheld so that they cannot leak into their own LR predictors later. It runs four published integration methods, treating imputation as a source of uncertainty.

\par\endgroup
\clearpage
\begin{figure}[p]
\centering
\includegraphics[width=\linewidth,height=0.915\textheight,keepaspectratio]{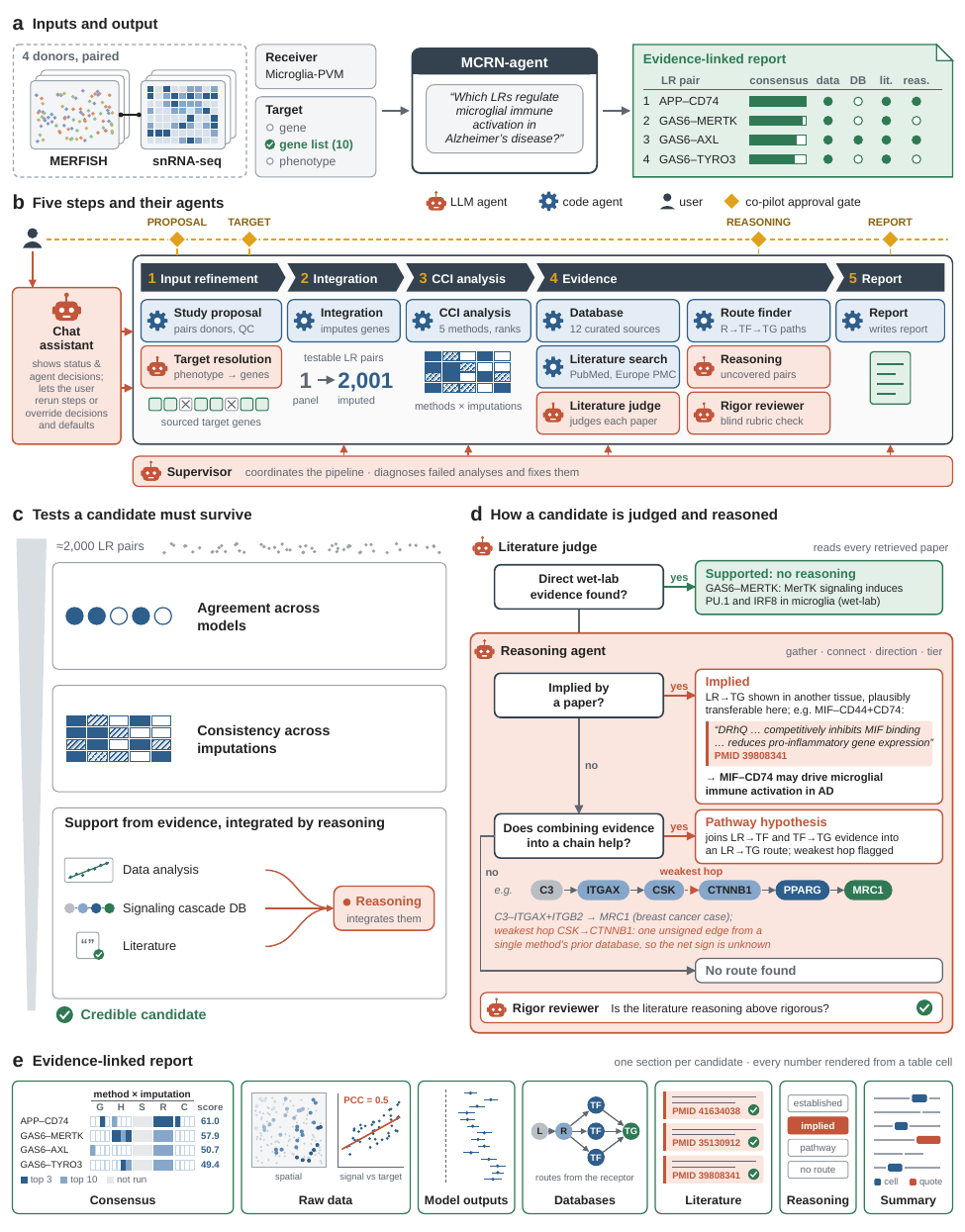}
\caption{\textbf{Overview of MCRN-agent.}}
\label{fig:overview}
\end{figure}

\clearpage
\begingroup
\small
\setlength{\parskip}{3pt}
\phantomsection
\noindent\textbf{Figure~\ref{fig:overview} \textbar{} Workflow and evidence assessment.}
\label{leg:overview}
\par\noindent\textbf{a}, Inputs and output. A study takes the paired IST and scRNA-seq data of one or more donors, a receiver cell
type, and a target given as a gene, a gene list or a phenotype described in words; it returns a report of ranked
LR$\rightarrow$target candidates, each with its consensus score and its evidence from the data, the databases, the
literature and, where it is called for, reasoning. The example shown is the Alzheimer's disease cohort of
Fig.~\ref{fig:ad}.
\par\noindent\textbf{b}, The five steps of a study and the agents that own them: input refinement (study-proposal and
target-resolution agents), integration, CCI analysis, evidence (database and route-finder, literature-search,
literature-judge, reasoning and rigor-reviewer agents) and report, with the four approval gates of co-pilot mode
marked on the timeline (PROPOSAL, TARGET, REASONING, REPORT). Imputing the scRNA-seq reference into the spatial cells
raises the number of testable LR pairs from one on this panel, the only pair whose ligand and receptor are both
measured, to 2,001. A chat assistant reports progress, states the decisions taken in automatic mode and carries out
instructions given in words; a supervisor agent handles the failures that no deterministic rule recovers. Agents that
run a language model are drawn in red and agents that run deterministic code in blue.
\par\noindent\textbf{c}, The tests a candidate must survive. Every tested pair is subject to the first two---agreement across
models that make different assumptions, and consistency across imputations and donors---while the third, support from
the spatial measurements themselves, from curated signaling cascades and from the literature, is assembled for the
reported candidates. The criteria for further biological reasoning are described in Methods.
\par\noindent\textbf{d}, Evaluation of the evidence. The literature judge assesses direct experimental support.
For candidates requiring further interpretation, the reasoning agent asks whether a paper implies the relationship
or whether database and literature records combine into a route
from the receptor through transcription factors to the target, whose weakest hop it must name; a candidate for which
none of these holds is reported as having no route found. A rigor reviewer, which cannot see how the assessment was
written, then scores it. The three worked examples are taken from the case studies.
\par\noindent\textbf{e}, The evidence-linked report, with one section per candidate: the consensus over method $\times$ imputation
combinations, the raw data before any model, each model's own output and figures, the routes that curated databases
record, the papers with their identifiers and quoted sentences, the reasoning tier where reasoning was called for, and
the summary table. Every number is rendered from a cell of a result table.
\par\endgroup
\clearpage

\paragraph{Step 3, CCI analysis: a measured consensus of validated models.} When models disagree, and no ground truth
exists, agreement among models with different assumptions, across imputations, is the best available evidence. The
MCRN-agent runs five validated spatial methods that relate the LR signals a receiver receives to its
target, including GITIII-AG, HoloNet, stMLnet, Renoir and CytoSignal, on every imputation and donor and, for cohorts, at the
multi-sample level, never connecting tissue sections. Because scores produced by different statistical methods are incompatible, MCRN-agent measures consensus using ranks: an LR pair
earns points from each imputation $\times$ method combination whose own top ten holds it, more points for a better
rank (and half credit from a combination whose top ten instead holds a different pair sharing its ligand or a
receptor subunit), so that the consensus states how many combinations,
under how many imputations, support it. Compared to existing computational methods that used only the measured panel or a single
imputation, MCRN-agent analyzes the full repertoire of LR pairs at single-cell spatial resolution
and measures how much each result depends on the imputation.

\paragraph{Step 4, evidence: help users judge LR candidates using literature and database evidence.} A ranked list is a list of
hypotheses; what turns it into an answer is knowledge independent of what the methods already used. For the top $N$
candidates (default 15), MCRN-agent queries twelve curated LR$\rightarrow$target resources---OmniPath \cite{turei2021omnipath},
NicheNet v2 \cite{browaeys2020nichenet}, CollecTRI \cite{mullerdott2023collectri}, DoRothEA
\cite{garciaalonso2019dorothea}, CytoSig \cite{jiang2021cytosig}, exFINDER \cite{he2023exfinder}, LRLoop
\cite{xin2022lrloop}, CellCall \cite{zhang2021cellcall} and the stMLnet prior database \cite{yan2025stmlnet},
together with the CellChatDB \cite{jin2021cellchat}, CellPhoneDB v2 \cite{efremova2020cellphonedb} and GITIII-AG
\cite{gitiiiag} ligand--receptor catalogs (Methods)---and asks whether the candidate LR--TG relationship is recorded in one of them, or whether evidence from several of them combines into a chain that supports it.

The \emph{literature-search} and \emph{literature-judge subagent} then retrieve papers and judge to provide literature-based evidence. For retrieved papers, the literature-judge subagent first identifies if the paper contains direct wet-lab evidence that supports this specific LR--TG relationship in the given tissue. If not, it then extracts related information and lets the \emph{reasoning subagent} judge if the literature implies this relationship may exist. For example, if an inhibitor of this LR induces genes that are known to co-express with the target genes to change, it may indicate that this LR may influence the TG. If such implication also does not hold, the \emph{reasoning subagent} then seeks whether combining evidence from multiple databases and literature may create a reasoning chain that supports the LR--TG evidence. For example, literature A gives the LR--TF link, and database B gives the TF--TG link; combining them may create the LR--TG evidence chain.

To prevent the LLM from hallucinating in the reasoning, an independent \emph{rigor reviewer subagent} is then used to judge whether the evidence chain is scientifically rigorous (Fig.~\ref{fig:overview}d).

\paragraph{Step 5, report: turning analysis into readable artifacts.} To present the above analysis to the user,
MCRN-agent writes a report in Markdown, rendered to HTML and PDF, combining the consensus across methods and imputations, the output and visualization of each statistical method and imputation, database and literature evidence, and a summary (Fig.~\ref{fig:overview}e). In addition, to provide a more intuitive view of the relationship between the estimated strength of the received LR signal and target gene expression, MCRN-agent also provides a visualization of the heuristic correlation between received LR signal strength and target expression. For each receiver cell, ligand expression across its 100 nearest neighbors within the same tissue section is summed with inverse-distance weighting ($1/d$) and multiplied by the receiver cell's own receptor expression to obtain a heuristic measure of received signal strength, which is then plotted against its target gene expression.

Besides the five steps, a \emph{chat assistant subagent} reports the progress of the analysis as the pipeline runs, asks for approval or reports the decisions the MCRN-agent framework makes in copilot or full-auto mode, answers questions users have, and modifies the pipeline's hyperparameters and the LLM's decisions according to the user's requests. A \emph{supervisor agent} handles failures and debugs those that no deterministic rule can recover from to make sure all methods will run correctly.

\paragraph{Comparison with existing approaches.} Table~\ref{tab:compare} compares MCRN-agent with existing
approaches in terms of spatial LR analysis, consensus ranking, evidence retrieval, reasoning, reporting and
operation through a graphical user interface (GUI) and natural-language queries.
A study with MCRN-agent cost about US\$50 in LLM services (Appendix~\ref{app:cost}).
Three experienced master's-level students implemented the five LR--TG link-inference methods and reproduced their
tutorials in an average of 5 hours per method. We estimate that having them carry out the full pipeline would
cost more than US\$600.

\begin{table}[t]
\centering
\footnotesize
\setlength{\tabcolsep}{3pt}
\caption{Capabilities of MCRN-agent compared with the statistical methods it uses and with existing agents.
\emph{Partial} marks a capability that exists but is narrower than MCRN-agent's, as the footnote explains.}
\label{tab:compare}
\begin{tabular}{@{}>{\raggedright}p{2.6cm}*{8}{>{\centering\arraybackslash}p{1.50cm}}@{}}
\toprule
Method & Full tran\-scrip\-tome, single-cell spatial LR analysis & Consensus across methods and imputa\-tions & Built-in tool calling & Database evidence & Litera\-ture review & Reason\-ing & Report & GUI and language-based operation \\
\midrule
\textbf{MCRN-agent} & Yes & Yes & Yes & Yes & Yes & Yes & Yes & Yes \\
GITIII-AG & No & No & No & No & No & No & No & No \\
HoloNet & No & No & No & No & No & No & No & No \\
stMLnet & No & No & No & No & No & No & No & No \\
Renoir & No & No & No & No & No & No & No & No \\
CytoSignal & No & No & No & No & No & No & No & No \\
SpatialAgent & No & No & Partial$^{a}$ & Yes & Yes & Yes & Yes & Yes \\
CellAgentChat & No & No & Partial$^{b}$ & Yes & No & No & No & No \\
Claude Code, Claude Science & No & No & No$^{c}$ & No$^{d}$ & Yes & Yes & Yes & Yes \\
\bottomrule
\end{tabular}
\par\smallskip
\raggedright\footnotesize $^{a}$SpatialAgent's built-in tools cover gene-panel design, cell and niche annotation and
cell-type-level CCI scoring with LIANA+. They do not run spatial LR$\rightarrow$target models, transcriptome
imputation or queries against a pinned curated knowledge base, so its tool layer is neither as comprehensive nor as
sufficient for this question as the one compared here. $^{b}$CellAgentChat likewise provides built-in analysis tools
and curated LR resources, but no language-based operation, literature retrieval, reasoning or report.
$^{c}$General-purpose tools only (shell, files and web); the analysis code is written during the session. $^{d}$Web
resources can be searched, but no curated, versioned knowledge base is built in.
\end{table}

\subsection{MCRN-agent detects LR pairs involved in the regulation of \textit{MRC1} expression in
breast cancer}

\begin{figure}[p]
\centering
\includegraphics[width=\linewidth,height=0.915\textheight,keepaspectratio]{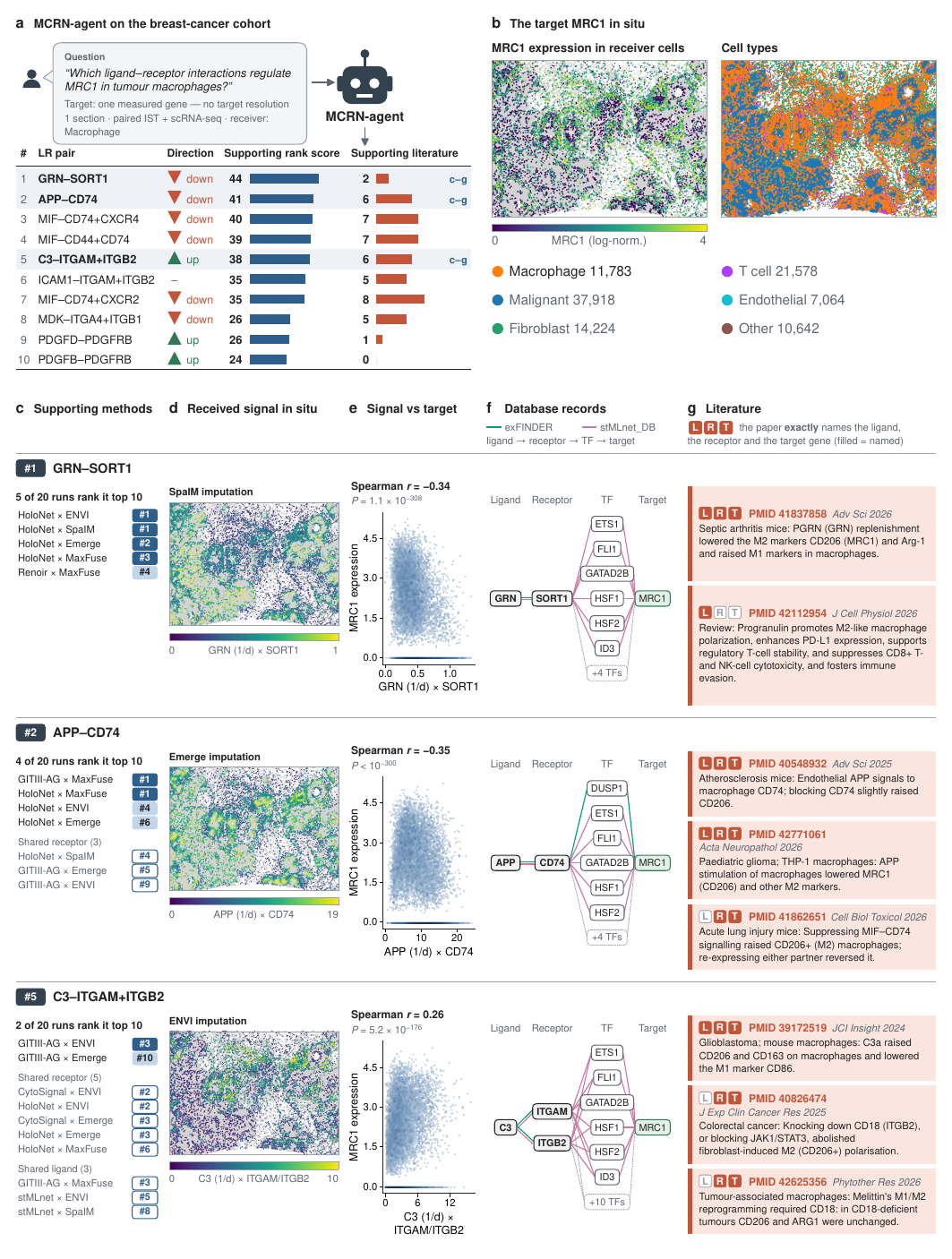}
\caption{\textbf{MCRN-agent nominates ligand--receptor interactions associated with \textit{MRC1} in
breast-tumor macrophages and assembles the evidence for them.}}
\label{fig:mrc1}
\end{figure}

Tumor-associated M2-polarized macrophages suppress cytotoxic T cells, promote angiogenesis and
support metastasis, and across carcinomas their abundance predicts shorter survival
\cite{heng2023cd206,revel2022c1q}. CD206, encoded by \textit{MRC1}, is the canonical marker of that
polarization state \cite{peng2025macrophage}, and repolarizing macrophages away from the M2 program restores
antitumor immunity in preclinical models \cite{peng2025macrophage}. Identifying the ligand--receptor interactions that regulate \textit{MRC1} expression in macrophages would therefore pinpoint drug
targets through which the M2-polarization process could be reversed rather than merely managed. To
address this question, we asked MCRN-agent which LR pairs may regulate \textit{MRC1} in macrophages,
using a human breast-cancer dataset: a Xenium section with 103,209 cells across 18 annotated cell
types, profiled for 313 genes \cite{janesick2023xenium}, together with a specimen-paired scRNA-seq
dataset of 30,365 cells. \textit{MRC1} is on the Xenium panel and is detected mainly, though not
exclusively, in macrophages (Fig.~\ref{fig:mrc1}b). Given the dataset, the target gene name and the
receiver cell type, the agent ran all 20 combinations of five spatial interaction models (GITIII-AG,
HoloNet, Renoir, CytoSignal and stMLnet) with four imputation methods (MaxFuse, ENVI, SpaIM and
Emerge) \cite{chen2024maxfuse,haviv2025envi,li2025spaim,yang2026emerge}. From these it obtained
eleven candidate LR pairs, of which the ten with the highest consensus across the combinations are
shown (Fig.~\ref{fig:mrc1}a). For
demonstration, we describe the three highest-ranked LR pairs with no overlap in their ligand or
receptor genes: GRN--SORT1, APP--CD74 and C3--ITGAM+ITGB2.

\textbf{GRN--SORT1.} This LR pair is estimated to down-regulate \textit{MRC1} expression in macrophages.
Five of the 20 method $\times$ imputation combinations ranked GRN--SORT1 in their
top ten, with no additional support through a shared ligand or receptor (Fig.~\ref{fig:mrc1}c).
Both partners were imputed, whereas \textit{MRC1} was measured on the Xenium panel. As neither HoloNet
nor Renoir provides a direction, MCRN-agent estimated the direction heuristically from the correlation
between received GRN--SORT1 signal strength and \textit{MRC1} expression in macrophages.
The association was negative across all four imputations (Fig.~\ref{fig:mrc1}d,e), with the strongest
correlation under SpaIM (Spearman $r = -0.34$,
$P = 1.1\times10^{-308}$, $n = 11{,}783$ receiver cells, as for the other two pairs).
exFINDER-DB and stMLnet\_DB both record a potential regulatory route from GRN through a transcription
factor to \textit{MRC1} (Fig.~\ref{fig:mrc1}f). The two papers retrieved by MCRN-agent
indicate that GRN may either up- or down-regulate M2 polarization in macrophages, depending on the
condition (Fig.~\ref{fig:mrc1}g). In mice with septic arthritis, replenishing progranulin (PGRN)
lowered the M2 markers CD206 (\textit{MRC1}) and ARG1 on macrophages and raised M1 markers
\cite{lit_pgrn_arthritis2026}; in the tumor microenvironment, by contrast, progranulin has been
reviewed as promoting M2-like polarization, enhancing PD-L1 expression and fostering immune evasion
\cite{lit_pgrn_tme_review2026}.

\textbf{APP--CD74.} This pair is also estimated to down-regulate \textit{MRC1} in macrophages. It is
supported by four combinations, spanning two spatial interaction models, together with three further
combinations that rank a MIF--CD74 pair and so support the receptor (Fig.~\ref{fig:mrc1}c). Both
partners are imputed, and the target is measured. The received-signal strength is again negatively
correlated with \textit{MRC1} expression ($r = -0.35$ under Emerge, $P < 10^{-300}$;
Fig.~\ref{fig:mrc1}d,e), and the correlation stays negative under all four imputations. The same two databases, exFINDER-DB and stMLnet\_DB, record a route to
\textit{MRC1} (Fig.~\ref{fig:mrc1}f). Of the six papers MCRN-agent retrieved, one names the ligand,
the receiver cell type and the target gene together (Fig.~\ref{fig:mrc1}g): in human THP-1-derived
macrophages, studied in pediatric high-grade glioma, stimulation with recombinant APP drove a
proinflammatory shift that lowered CD206 (\textit{MRC1}) and other M2 markers
\cite{lit_app_cd74_dipg2026}. Two further studies act on the receptor. In atherosclerotic mice, where
endothelial APP signals to macrophage CD74, blocking CD74 raised CD206
\cite{lit_app_cd74_athero2025}; and in mice with acute lung injury, suppressing MIF--CD74 signaling
raised the proportion of CD206$^{+}$ macrophages, an increase reversed by re-expressing either
partner \cite{lit_mif_cd74_ali2026}.

\clearpage

\clearpage
\begingroup
\fontsize{10}{11.5}\selectfont
\setlength{\parskip}{3pt}
\phantomsection
\noindent\textbf{Figure~\ref{fig:mrc1} \textbar{} \textit{MRC1} expression in breast tumor macrophages.}
\label{leg:mrc1}
\par\noindent\textbf{a}, The question posed for one breast-cancer section with paired imaging spatial
transcriptomics and scRNA-seq (103,209 cells). Receiver, the two annotated macrophage labels taken
together: 11,783 cells, 11\% of the section's cells, written throughout as Macrophage. The target is
already on the imaging panel, so no target resolution was needed (cf.\ Fig.~\ref{fig:ad}b).
MCRN-agent ran five spatial interaction models under four imputations, that is, 20 method $\times$
imputation combinations (the figure's panel headings call these runs), queried twelve curated databases, searched the literature and reasoned over
the structured outputs; it reported eleven candidates, of which the ten highest-ranked are shown. \textit{Supporting rank
score}, the consensus score that orders the report (Methods, Eq.~\ref{eq:consensus}, with the default preference for GITIII-AG), rounded; \textit{supporting
literature}, the papers retrieved for the pair that the report's literature judge accepted as
supporting it (whether or not they speak to the direction). \textit{Direction} indicates a positive (green
$\blacktriangle$) or negative (red $\blacktriangledown$) association with \textit{MRC1}. For unsigned methods,
the direction is estimated from the correlation between received signal and target expression (Methods).
A dash denotes an unassigned direction, as for ICAM1--ITGAM+ITGB2. Shaded pairs are detailed in
\textbf{c}--\textbf{g}.
\par\noindent\textbf{b}, The target in situ, from the measurement alone; no imputation enters this panel. Left,
\textit{MRC1} in the receiver cells (log-normalized, clipped at the 99.5th percentile); right, every
cell by annotated type, the two macrophage labels drawn as one class. \textit{MRC1} is detected in
91\% of the 4,466 CD163$^{+}$ Macrophage cells and 42\% of the 7,317 Macrophage cells, but also in
92\% of the 208 STAB2$^{+}$ endothelial cells---consistent with CD206 on sinusoidal and lymphatic
endothelium---and in 17\% or fewer of the cells of any other type.
\par\noindent\textbf{c}, Which of the 20 combinations support the pair. Filled chips, the rank that combination
gives \textbf{this pair} in its own top 10 (dark, top 3; light, 4--10); the heading counts these.
Under \textit{shared receptor} / \textit{shared ligand}, combinations whose top 10 holds a
\textbf{different} pair sharing a partner, with that pair's rank in an outlined chip; each
contributes half a term to the supporting rank score of \textbf{a} and is not counted in the
heading.
\par\noindent\textbf{d}, The received signal in situ, defined as ligand concentration times the cell's own
receptor expression---the inverse-distance form stMLnet uses to quantify LR activity
\cite{yan2025stmlnet}. Ligand concentration is summed over the 100 nearest sender cells within the
section, weighted by $1/$distance; receptor expression is the mean of the subunits for ITGAM/ITGB2.
Drawn at each receiver's position under the imputation named above the map, the one of the four with
the strongest $|r|$ for that pair; the remaining 91,426 cells are light gray and color is clipped at
the 99th percentile.
\par\noindent\textbf{e}, The same quantity against the target, before any model: the received signal of \textbf{d}
against that cell's measured \textit{MRC1}. One dot per receiver cell ($n = 11{,}783$ throughout);
color, point density; $r$, Spearman's rank correlation with two-sided $P$; no line fitted. Because
\textbf{d} and \textbf{e} draw the strongest of the four imputations---a choice made on the quantity
shown---the other three are given here. GRN--SORT1 (drawn from SpaIM, $-0.34$): $-0.09$ MaxFuse, $-0.12$
ENVI, $-0.30$ Emerge. APP--CD74 (Emerge, $-0.35$): $-0.32$ MaxFuse, $-0.26$ ENVI, $-0.20$ SpaIM.
C3--ITGAM+ITGB2 (ENVI, $+0.26$): $+0.11$ MaxFuse, $+0.19$ SpaIM, $+0.15$ Emerge.
\par\noindent\textbf{f}, What curated databases record: ligand $\rightarrow$ receptor $\rightarrow$ transcription
factor (TF) $\rightarrow$ \textit{MRC1}, each edge colored by the asserting database. The six TFs
with most edges are drawn, the rest collapsed (dashed). Of the twelve databases queried, only
exFINDER-DB and stMLnet\_DB record a route for any of the three pairs, and both are priors of a
nominating method, so neither is independent validation.
\par\noindent\textbf{g}, Up to three of each pair's supporting papers, with PubMed ID, journal, year, study
context and a one-line summary of the supporting content. Of the papers the report presents, the
three shown are those naming the most of ligand, receptor and target gene, strongest first. L/R/T,
whether the paper names exactly this ligand, receptor and target gene (filled, named); a related
family member does not fill the chip. GRN--SORT1 has only two supporting papers after the judge's
re-reading, and its two blocks are padded so that every row's literature column reaches the same
depth. One of those two fills all three chips and the other, a review (PMID 42112954), names
only the ligand; two of the three fill all three chips for APP--CD74 and one does for
C3--ITGAM+ITGB2. The closest direct evidence is for APP--CD74 (PMID 42771061).
\par\endgroup
\clearpage

\textbf{C3--ITGAM+ITGB2.} In contrast to the first two pairs, this one is estimated to up-regulate
\textit{MRC1} in macrophages. Two combinations rank the pair itself, and eight more rank a
pair sharing one of its partners: five through the CD11b/CD18 integrin and three through complement
C3. Together these ten combinations span all four imputations (Fig.~\ref{fig:mrc1}c). Here one
receptor subunit, ITGAM, is measured on the Xenium panel, while ITGB2 and the ligand C3 are imputed.
The received-signal strength is positively correlated with \textit{MRC1} expression ($r = +0.26$
under ENVI, $P = 5.2\times10^{-176}$; Fig.~\ref{fig:mrc1}d,e), and the correlation remains positive
under all four imputations. exFINDER-DB and
stMLnet\_DB again record a route (Fig.~\ref{fig:mrc1}f). Three of the six papers MCRN-agent retrieved
match the measured direction (Fig.~\ref{fig:mrc1}g). In glioblastoma-bearing mice, C3a raised CD206
and CD163 on macrophages and lowered the M1 marker CD86 \cite{lit_c3_gbm2024}. In colorectal cancer,
knocking down CD18 (ITGB2) abolished fibroblast-induced CD206$^{+}$ polarization
\cite{lit_col10a1_crc2025}. And in tumor-associated macrophages, the M1/M2 reprogramming produced by
melittin required CD18: CD206 and ARG1 were unchanged in CD18-deficient tumors
\cite{lit_melittin_cd18_2026}.

\subsection{MCRN-agent detects LR pairs involved in the regulation of microglial immune activation in
Alzheimer's disease}

In Alzheimer's disease (AD), microglial immune activation fuels neuroinflammation, synapse loss and
the spread of tau pathology \cite{lit_microglia_ad_review2026}. Identifying the LR interactions that
regulate immune activation in microglia would pinpoint drug targets through which these
neuroinflammatory processes could be relieved, which could in turn benefit AD patients. Immune
activation, however, is carried by a program of many genes, so unlike \textit{MRC1} it cannot be
represented by any single gene; and a single tissue section is not sufficient to establish that a
signal holds across patients. We therefore ran MCRN-agent on four donors from the Seattle Alzheimer's
Disease Brain Cell Atlas \cite{gabitto2024seaad}, each profiled by MERFISH on a 140-gene panel with a
donor-level paired snRNA-seq dataset. Instead of specifying the target genes and the receiver cell
type manually, we simply provided the datasets to MCRN-agent and asked, ``Which LR is associated with
AD associated microglia immune activation?''

\begin{figure}[p]
\centering
\includegraphics[width=\linewidth,height=0.915\textheight,keepaspectratio]{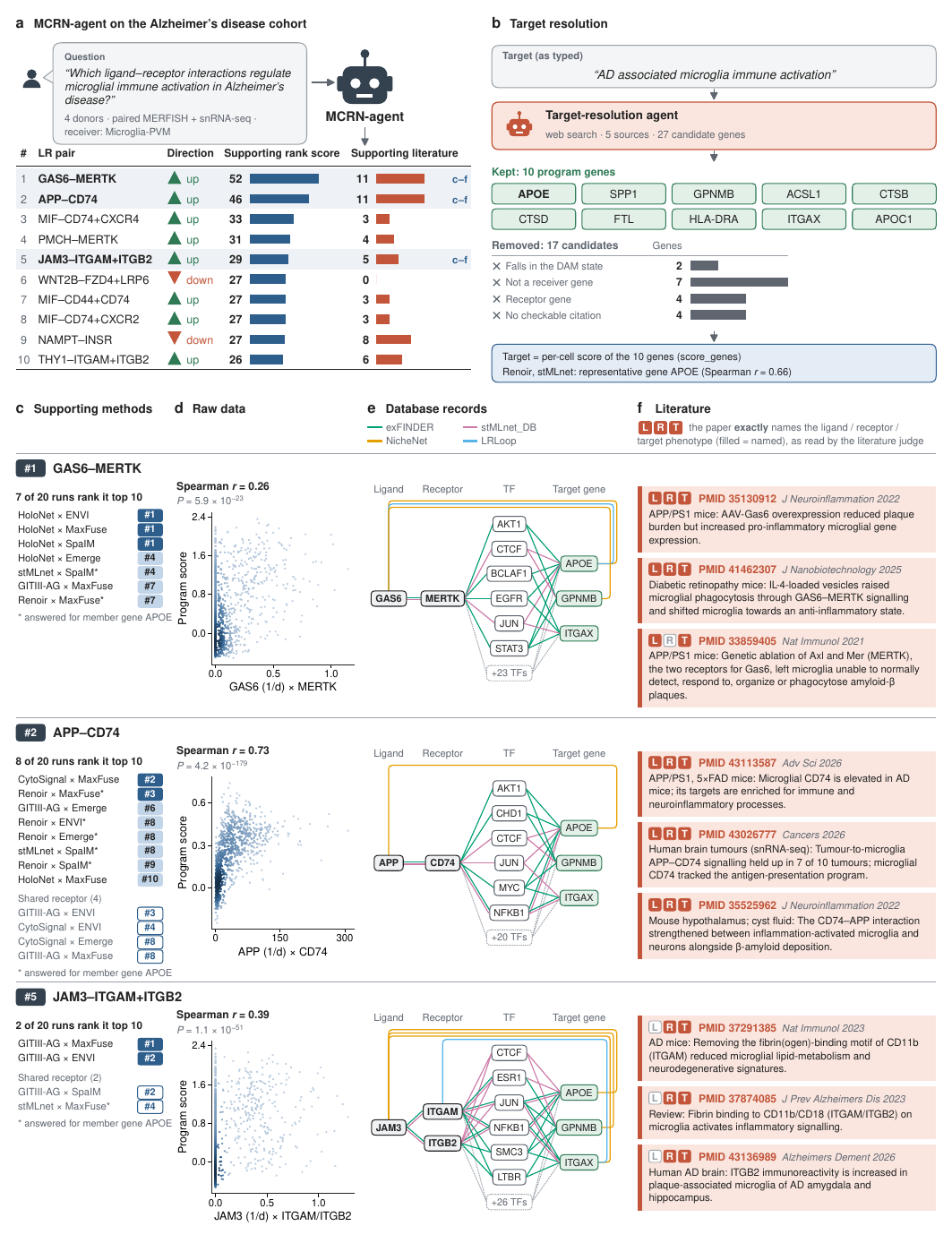}
\caption{\textbf{MCRN-agent nominates ligand--receptor interactions associated with microglial immune
activation in Alzheimer's disease and assembles the evidence for them.}}
\label{fig:ad}
\end{figure}

Turning that phrase into something measurable was the agent's first step (Fig.~\ref{fig:ad}b).
MCRN-agent searched the web, drew 27 candidate genes from five sources, and kept ten of them,
rejecting 17 for four measured reasons: two genes whose expression falls, rather than rises, as
microglia enter the disease-associated microglia (DAM) state; seven that are not receiver genes, being detected in fewer than
10\% of Microglia-PVM cells or enriched in another cell type; four that are receptor genes
of the LR pairs under test, which would have made the test circular; and four for which no checkable
citation could be retrieved. MCRN-agent combined the ten remaining genes into a per-cell
program score and gave that score to GITIII-AG, HoloNet and CytoSignal as their target. Renoir and
stMLnet cannot take a continuous score---Renoir needs an mRNA abundance and stMLnet needs a gene node
of its prior network---so for those two the agent instead selected and supplied the program's most
representative member gene, \textit{APOE}, whose expression tracks the program score most closely
across the receiver's cells (Spearman $r = 0.66$). The agent again ran all 20 combinations and returned the ten
highest-ranked pairs (Fig.~\ref{fig:ad}a). For demonstration, we describe the three highest-ranked
pairs with no overlap in their ligand or receptor genes: GAS6--MERTK, APP--CD74 and
JAM3--ITGAM+ITGB2.

\clearpage

\clearpage
\begingroup
\small
\setlength{\parskip}{3pt}
\phantomsection
\noindent\textbf{Figure~\ref{fig:ad} \textbar{} Microglial immune activation in Alzheimer's disease.}
\label{leg:ad}
\par\noindent\textbf{a}, The question posed for four donors with paired MERFISH and snRNA-seq of the middle
temporal gyrus (receiver, Microglia-PVM). Methods, imputations, databases and columns as in
Fig.~\ref{fig:mrc1}a; the ten highest-ranked pairs are shown, shaded ones detailed in
\textbf{c}--\textbf{f}.
\par\noindent\textbf{b}, Target resolution. The target was given in natural language; the target-resolution agent
searched the web (5 sources) and proposed 27 candidate genes, keeping 10 and removing 17. The table
gives how many fell to each measured reason: expression falls in the disease-associated microglia
state rather than rising with it (2: \textit{P2RY12}, \textit{CX3CR1}); not a receiver gene, i.e.\
detected in $<10\%$ of Microglia-PVM or enriched in another type (7); a receptor gene of
the tested pairs, which would make the test circular (4); no checkable citation (4). The per-cell
program score over the 10 kept genes is the target of GITIII-AG, HoloNet and CytoSignal; Renoir and
stMLnet, which require a single gene, analyze the most representative member, \textit{APOE} (Spearman
$r = 0.66$ with the program score).
\par\noindent\textbf{c}, Supporting combinations, as in Fig.~\ref{fig:mrc1}c. *, the combination analyzed the
representative member gene \textit{APOE} rather than the program score (Renoir and stMLnet).
\par\noindent\textbf{d}, Raw data, before any model, as in Fig.~\ref{fig:mrc1}e, with the program score on the
vertical axis. All three plots are drawn from MaxFuse, each on the section the report draws for that
pair, taken from the donor with the strongest per-donor correlation: GAS6--MERTK and
JAM3--ITGAM+ITGB2 from donor H20.33.004 ($n = 1{,}420$ cells), APP--CD74 from H21.33.028
($n = 1{,}081$). The same test under the
other three imputations gives $r = +0.85$ (ENVI), $+0.31$ (SpaIM) and $+0.52$ (Emerge) for
GAS6--MERTK; $+0.73$, $+0.62$ and $+0.73$ for APP--CD74; and $+0.81$, $+0.42$ and $+0.26$ for
JAM3--ITGAM+ITGB2.
\par\noindent\textbf{e}, Database routes as in Fig.~\ref{fig:mrc1}f, here to the program member genes queried
(\textit{APOE}, \textit{GPNMB}, \textit{ITGAX}); relationships recorded without a TF (ligand
$\rightarrow$ target, NicheNet; receptor $\rightarrow$ target, LRLoop) are drawn as brackets over the
network. GAS6--MERTK and JAM3--ITGAM+ITGB2 are recorded by four databases and APP--CD74 by three. For
GAS6--MERTK and APP--CD74 every supporting database is a prior of a nominating method; for
JAM3--ITGAM+ITGB2, NicheNet and LRLoop are independent of the nominating methods.
\par\noindent\textbf{f}, Literature evidence as in Fig.~\ref{fig:mrc1}g, with 11, 11 and 5 supporting papers for
the three pairs. Here T marks the target phenotype---the receiver's activated state, as matched by
the literature judge (microglial activation, phagocytosis, disease-associated microglia,
neuroinflammation or plaque-associated microglia)---rather than a target gene. The three shown
are those naming the most of ligand, receptor and receiver cell type, except for the third paper of
GAS6--MERTK, chosen instead for its direct genetic evidence in an AD model. All three fill every chip
for APP--CD74, and the first two do for GAS6--MERTK: the third, the TAM-ablation study, names
\textit{Gas6} and microglial phagocytosis but calls its receptors Axl and Mer, which the judge did not
count as naming \textit{MERTK} exactly. For JAM3--ITGAM+ITGB2 the ligand chip is empty in all three,
as no retrieved paper names JAM3---they report fibrin(ogen), or no ligand at all, acting on
CD11b/CD18. The claim is therefore phenotype-level: the judge recorded ``target not established'' for
all nine papers shown, and none manipulates both partners while measuring the program score
itself.
\par\endgroup
\clearpage

\textbf{GAS6--MERTK.} This pair is estimated to up-regulate the microglial activation program, and is
carried by seven of the 20 combinations, six of them analyzing the full pair---more than any other
candidate of either study (Fig.~\ref{fig:ad}c). Both partners are imputed, and the target is the
program score. The received-signal strength is positively correlated with the program score (Spearman
$r = +0.26$ under MaxFuse, $P = 5.9\times10^{-23}$, in the donor with the strongest
per-donor correlation; Fig.~\ref{fig:ad}d), and the correlation is positive under all
four imputations. Three of the four
donors support the pair. Four databases record it: exFINDER-DB, stMLnet\_DB, NicheNet and
LRLoop (Fig.~\ref{fig:ad}e). MERTK is a principal phagocytic receptor of microglia, and three of
the 11 papers MCRN-agent retrieved speak to that function (Fig.~\ref{fig:ad}f). In APP/PS1 mice,
AAV-mediated \textit{Gas6} overexpression reduced plaque burden and increased proinflammatory
microglial gene expression \cite{lit_gas6_appps1_2022}. In diabetic retinopathy mice, interleukin-4
delivered by engineered extracellular vesicles raised microglial phagocytic capacity through
GAS6--MERTK signaling \cite{lit_gas6_mertk_phagocytosis2025}. And in APP/PS1 mice, genetic ablation
of Axl and Mer (MERTK), the two receptors for GAS6, left microglia unable to normally detect, respond
to, organize or phagocytose amyloid-$\beta$ plaques; those same mice nonetheless developed fewer
dense-core plaques, which led the authors to conclude that TAM-driven microglial phagocytosis
promotes rather than inhibits dense-core plaque development \cite{lit_tam_plaque2021}. Taken
together, these place GAS6--MERTK as a genuine regulator of the immune activation of microglia in AD,
and show that the same receptors are what allow microglia to detect and organize amyloid-$\beta$.

\textbf{APP--CD74.} This pair is also estimated to up-regulate the activation program, and gives the
association that holds most consistently across imputations. Eight combinations carry the pair
itself---three at pair resolution, four through Renoir's ligand-level call and one through stMLnet's
analysis of \textit{APOE}---and four further combinations reach it through the shared CD74 receptor
(Fig.~\ref{fig:ad}c). Here \textit{CD74} is measured on the MERFISH panel and only the ligand is
imputed. The received-signal strength is strongly and positively correlated with the program score
($r = +0.73$ under MaxFuse, $P = 4.2\times10^{-179}$; Fig.~\ref{fig:ad}d), and the correlation exceeds $+0.6$ under every imputation. Three of the four
donors support the pair, and three databases record it (Fig.~\ref{fig:ad}e). Three of the 11 papers
MCRN-agent retrieved match the measured direction and name both partners (Fig.~\ref{fig:ad}f). In
APP/PS1 and 5$\times$FAD mice, microglial CD74 is elevated and its targets are enriched for immune
and neuroinflammatory processes \cite{lit_cd74_ferroptosis2026}. In human brain tumors,
tumor-to-microglia APP--CD74 signaling survived multiple-testing correction in seven of ten tumors,
and microglial CD74 tracked the antigen-presentation program \cite{lit_app_cd74_atrt2026}. And in
mouse hypothalamus, the CD74--APP interaction strengthened between inflammation-activated microglia
and neurons alongside $\beta$-amyloid deposition \cite{lit_cd74_app_hypothalamus2022}.

APP--CD74 ranked second in both top-ten rankings, with opposite signs: down with \textit{MRC1} in tumor
macrophages, up with the activation program in microglia. Microglia are the brain's resident
macrophages \cite{lazarov2023resident}, and the two targets sit at opposite ends of one myeloid axis,
CD206 marking its immunosuppressive pole \cite{heng2023cd206,revel2022c1q} and the activation program
of the AD study marking the opposite pole. The agent was never told that the two studies were
related, so the recurrence of APP--CD74 across two diseases and two organs arose from
the measurements themselves.

\textbf{JAM3--ITGAM+ITGB2.} This pair is estimated to up-regulate the activation program as well. Two
combinations rank the pair itself, and two more reach it through the shared CD11b/CD18 receptor
(Fig.~\ref{fig:ad}c). Ligand, receptor and target are all imputed. The received-signal strength is
positively correlated with the program score ($r = +0.39$ under MaxFuse, $P = 1.1\times10^{-51}$;
Fig.~\ref{fig:ad}d), the correlation is positive under all four
imputations, and all four donors support the pair. Four databases record it. Two of them, NicheNet
and LRLoop, are priors of neither nominating method, which makes this the one pair of the three with
independent database support (Fig.~\ref{fig:ad}e). Three of its five retrieved papers match the measured
direction (Fig.~\ref{fig:ad}f). In AD mice, removing the fibrin(ogen)-binding motif of CD11b (ITGAM)
reduced microglial lipid-metabolism and neurodegenerative signatures
\cite{lit_fibrin_cd11b2023}. Fibrin binding to CD11b/CD18 on microglia activates inflammatory
signaling \cite{lit_fibrin_dementia2023}. And in human AD brain, ITGB2 immunoreactivity was increased
in plaque-associated microglia of the amygdala and hippocampus \cite{lit_itgb2_human_ad2026}.

\section{Discussion}
\enlargethispage{\baselineskip}

Understanding how intercellular communication shapes cellular phenotypes is central to deciphering disease
mechanisms and identifying therapeutic targets. Here we developed MCRN-agent, a multi-agent framework that
integrates spatial transcriptomics, single-cell RNA sequencing, statistical modeling and biological knowledge
to prioritize LR interactions associated with downstream transcriptional programs. By automating computationally
intensive analyses and evidence synthesis through a natural-language interface, MCRN-agent makes the exploration
of multicellular regulatory networks accessible to researchers with diverse computational backgrounds.

A central feature of MCRN-agent is its ability to account for methodological uncertainty at multiple stages of
the analysis. Integrating imaging-based spatial transcriptomics with scRNA-seq substantially expands the
repertoire of LR interactions that can be investigated at single-cell spatial resolution. However, both
transcriptome imputation and spatial signaling inference depend on model-specific assumptions. MCRN-agent
systematically evaluates candidates across combinations of these methods, allowing researchers to assess the
consistency of predictions and their sensitivity to methodological choices. Integrating these predictions with
curated databases, published experiments and LLM-based biological reasoning further enables researchers to
distinguish established regulatory relationships from emerging mechanistic hypotheses.

Our applications to breast cancer and Alzheimer's disease illustrate the versatility of this framework across
tissues, spatial transcriptomics platforms and biological questions. MCRN-agent prioritized LR interactions
associated with both the expression of an individual gene in tumor-associated macrophages and a complex
transcriptional program underlying microglial immune activation. The recovery of interactions supported by
published perturbation studies, together with the identification of less characterized candidates, illustrates
its potential to connect spatial transcriptomic observations with experimentally testable mechanisms.

Several limitations remain. First, the accuracy of LR--target inference depends on the quality of transcriptome
imputation, particularly when both signaling partners and downstream target genes are absent from the spatial
panel. Although consensus across methods captures sensitivity to model selection, shared assumptions and
overlapping prior knowledge can introduce correlated errors. Systematic benchmarking against spatially resolved
perturbation datasets will be important for quantifying predictive accuracy and assessing the added value of
consensus-based prioritization. Second, the coverage of curated databases and published literature varies
substantially across signaling pathways, cell types and disease contexts. Indirect evidence assembled through
LLM reasoning therefore requires careful interpretation, particularly for poorly characterized interactions.
Finally, spatial associations alone cannot establish causal regulation. Experimental perturbation of prioritized
interactions will be essential to determine their functional contributions to downstream cellular phenotypes.

The modular architecture of MCRN-agent facilitates the incorporation of emerging spatial technologies,
computational methods and biological knowledge resources. As spatial transcriptomics expands in molecular
coverage and cohort size, this framework could enable systematic comparisons of multicellular regulatory
networks across patients, disease stages and therapeutic interventions. Ultimately, MCRN-agent provides a
scalable approach to translating spatial transcriptomic data into mechanistic hypotheses and prioritizing
intercellular signaling pathways for experimental investigation.

\clearpage

\section{Methods}

\subsection{Input refinement and target definition}\label{sec:input}

From the user's files, MCRN-agent proposes the cohort, the query and the run options for approval, so that the user
writes no configuration file. The approval gates, the automatic mode and the handling of failures are described in
Appendix~\ref{app:arch}. Before any method runs, quality control checks that each IST
sample is paired with the scRNA-seq of its own donor. It also
checks the coordinates, sections, cell-type labels, value types and coverage of LR pairs
(Appendix~\ref{app:input}).

A gene list is summarized into a per-cell \emph{program score} with \texttt{scanpy.tl.score\_genes}
\cite{wolf2018scanpy,tirosh2016dissecting}, computed per sample. Every program gene is excluded from the LR features
of every method. Two of the CCI methods (Section~\ref{sec:cci}) cannot take a score: Renoir needs the abundance of one
gene, and stMLnet needs a node of its prior network. These two methods analyze instead the program's
\emph{representative member gene}, the gene whose expression correlates best with the score in the receiver cells.
The report states that they answer this narrower question.

A phenotype is resolved by a target-resolution agent, an LLM agent
(Appendix~\ref{app:prompts}) that searches the web for 25--30 candidate genes with their
sources, preferring the program's downstream and effector genes. Code checks each proposed gene against three rules
and keeps at most ten that pass (if fewer than five pass, the best-detected genes complete the program to five):
\begin{itemize}
  \item a gene whose expression falls in the phenotype is removed, because the score averages expression and a
  falling gene would work against it;
  \item a gene must be named by a source that was actually read, and must be expressed specifically by the receiver
  cells in the user's own data;
  \item a gene that is a receptor in any LR table used by the methods is withheld, because excluding it from the LR
  features would remove the very signaling being tested. It is kept only if the sources call it a defining marker
  and two articles name it.
\end{itemize}
The program is shown for approval together with every removed gene and the reason for its removal.

\subsection{Integration of IST and scRNA-seq}\label{sec:integration}

IST panels measure a few hundred genes, so most ligands, receptors and TFs, and often the
target, are not measured. MCRN-agent therefore imputes every gene of the scRNA-seq reference into every IST cell, one
section at a time and always from the sample's own scRNA-seq. Target and program genes are never used as anchors of
the integration, so that they cannot leak into their own predictors. A program gene that the panel does not measure,
but that every paired scRNA-seq dataset contains, is imputed only as an output, so that the program score can be
computed on the imputed expression.

In this work we used four published integration methods: MaxFuse \cite{chen2024maxfuse} (the default), ENVI
\cite{haviv2025envi}, SpaIM \cite{li2025spaim} and Emerge \cite{yang2026emerge}. Their settings and validation are
given in Appendix~\ref{app:integration}. Imputation can also be switched off, in which case every method analyzes the
measured panel alone. We call the expression produced by one integration method an \emph{imputation}. Imputed values
differ between methods, so a study may run several imputations. Every CCI method then runs on every imputation, giving
one \emph{method $\times$ imputation combination} each, for example GITIII-AG $\times$ MaxFuse.

\subsection{Spatial CCI inference}\label{sec:cci}

Five spatial CCI methods relate the LR signals around a receiver cell to its target: GITIII-AG
\cite{gitiiiag}, HoloNet \cite{li2023holonet}, stMLnet \cite{yan2025stmlnet}, Renoir
\cite{rao2026renoir} and CytoSignal \cite{liu2024cytosignal}. For a program target, GITIII-AG uses the program score
directly, HoloNet a min--max scaled score and CytoSignal the score as a cell-level covariate, while Renoir and stMLnet
analyze the representative member gene. Each method was validated against its own tutorial; stMLnet's tutorial
publishes no output, so it was validated by the tutorial's stated assertions. The settings adapted to single-cell IST
are given in Appendix~\ref{app:methods}. Two adaptations matter for interpretation:
\begin{itemize}
  \item HoloNet is fitted in a receiver-only form, in which every cell sends signals but only receiver cells are used
  to train the prediction of the target.
  \item Renoir resolves interactions only at the level of the ligand and returns no sign. It therefore serves as a
  corroborator, which can add points to a candidate but cannot nominate one.
\end{itemize}

Every method is run on each sample separately. A sample is a donor, whose sections are analyzed together, but no
spatial neighborhood spans two sections. For a cohort of several samples, a method's ranking orders the LR
pairs by their mean percentile over the samples that tested them, and every per-sample result is kept, so that
heterogeneity between donors remains visible. The outputs of all methods are converted to one candidate format. For
every reported candidate, MCRN-agent also draws a model-free view of the raw data: the target, the receptor, and the
inverse-distance-weighted ($1/d$) ligand concentration around each receiver cell.

\subsection{LR prioritization}\label{sec:rank}

The methods score LR pairs on scales that cannot be compared, so MCRN-agent combines their rankings rather than their
scores. Each method $\times$ imputation combination is a \emph{voter} $v$, and it casts a \emph{ballot}: its own
$B_v=\min(10,n_v)$ best-ranked LR pairs, where $n_v$ is the number of pairs it ranked. Let $\pi_v(p)$ be the rank of
pair $p$ in voter $v$'s list.

The candidates are the LR pairs tested by GITIII-AG. A pair $p$ \emph{matches} candidate $c$ when it is the same pair,
or when the subunits of one contain those of the other (for example MIF--CD74 and MIF--CD74+CXCR4); for Renoir, $p$
matches when it has the ligand of $c$. Then $r_v(c)$ is the smallest $\pi_v(p)$ over matching pairs, or $\infty$ if
none matches. A \emph{near miss} of $c$ is a pair in $v$'s ballot that does not match $c$ but shares its ligand or at
least one of its receptor subunits; $c^{*}_v$ is the best-ranked one. A candidate is \emph{nominated} when a voter
other than Renoir has $r_v(c)\le B_v$; a candidate that is not nominated scores $S(c)=0$. For a nominated candidate,
\begin{equation}\label{eq:consensus}
S(c)=\sum_{v} s_v(c),\qquad
s_v(c)=\begin{cases}
B_v+1-r_v(c), & \text{if } r_v(c)\le B_v,\\[2pt]
\tfrac{1}{2}\bigl(B_v+1-\pi_v(c^{*}_v)\bigr), & \text{otherwise, if } c^{*}_v \text{ exists and } d(c)\,d(c^{*}_v)\ge 0,\\[4pt]
0, & \text{otherwise.}
\end{cases}
\end{equation}
Renoir, which only corroborates, earns no near-miss points. The \emph{ranking sign} $d(\cdot)\in\{+1,-1,0\}$, with 0
for unknown or disputed, is the sign on which a candidate's GITIII-AG coefficients across samples and its signed
supporting methods agree. It is used only inside the score, so that a near miss associated with the target in the
opposite direction earns nothing.

With a full ballot, first place earns 10 points and tenth place 1, and a near miss earns half. Two fifth places
($2\times6=12$) therefore outrank one first place (10). With four imputations and five methods, a study has up to 20
voters. A candidate ranked first by GITIII-AG $\times$ MaxFuse (10 points) and third by HoloNet $\times$ ENVI (8
points), and held by no other voter, scores 18. A user may also name a \emph{preferred method} whose votes are
weighted (Appendix~\ref{app:rank}); under the default preference for GITIII-AG, a factor of 1.1, which both case
studies used, the same candidate scores 19. Points are summed, not averaged, over imputations, so support under
several imputations raises the score. The ballot length does not change with the number of reported candidates.

The first $N$ candidates in score order, with $N=15$ by default, are the \emph{reported candidates}: the database,
literature and reasoning steps examine each of them, and the report is built from them. Database and literature
evidence never change the order.

The \emph{reported direction} describes the association between received LR signal strength and target
expression in receiver cells. When none of the supporting methods provides a direction, MCRN-agent
estimates it heuristically from the sign of this correlation. A positive correlation indicates higher
target expression with stronger estimated signaling, and a negative correlation indicates lower expression.
Appendix~\ref{app:rank} describes how votes are combined across imputations and how ties are handled.

\subsection{Database and literature evidence}\label{sec:evidence}

\paragraph{Databases} MCRN-agent queries a bundled knowledge base of twelve curated resources, each pinned to a
release and mapped to the symbols of the HUGO Gene Nomenclature Committee (HGNC) \cite{seal2023hgnc}. Three of them
are catalogs of LR pairs. From the other nine, eight evidence profiles are built: NicheNet v2
\cite{browaeys2020nichenet}, LRLoop \cite{xin2022lrloop}, CytoSig \cite{jiang2021cytosig}, exFINDER
\cite{he2023exfinder}, CellCall \cite{zhang2021cellcall}, OmniPath \cite{turei2021omnipath} with CollecTRI
\cite{mullerdott2023collectri}, OmniPath with DoRothEA \cite{garciaalonso2019dorothea}, and the stMLnet prior database
\cite{yan2025stmlnet}. Each profile distinguishes explicit records of an LR$\rightarrow$target relationship
(\emph{direct}) from routes assembled through signaling intermediates (\emph{mechanistic}) and partial
links (\emph{indirect}). Regulatory-potential scores provide either \emph{high-confidence computational support}
or \emph{indirect support}, depending on their percentile (Appendix~\ref{app:db}).
Two rules govern the assessment of these records:
\begin{itemize}
  \item a route through a TF counts only if the receiver cells express that TF in the user's data;
  \item a database that a method used to make its prediction cannot confirm that prediction independently.
  MCRN-agent therefore records every method's priors and the lineage of the resources, and marks as not independent
  any support that shares a source with them.
\end{itemize}
For a program target, the databases and the literature are queried for three member genes, the \emph{queried member
genes}. These are chosen by their sources, or by a reproducible draw for a typed list, and need not include the
representative member gene (Appendix~\ref{app:db}).

\paragraph{Literature} Every reported candidate is searched in Europe PMC \cite{ferguson2021europepmc} and PubMed
\cite{sayers2022ncbi}, even when a database already records it, because a database entry and a published experiment
answer different questions. Queries are built from fourteen fixed templates over the synonyms of the ligand, receptor
and target. They are not restricted to the study's disease, tissue or species; instead, each paper is labeled with the
context it studied.

A literature-judge agent reads each paper's abstract, together with the passages of its open-access full text that
name the genes. It returns the paper's stance, the direction of the link, the kind of evidence and verbatim quotes;
code accepts a quote only if it occurs in the text. Each supporting paper is then graded from its own sentences. It is
\emph{Level 1} when it experimentally manipulates the ligand and the receptor and measures the target as the readout of
signaling between cells; \emph{implied} when it reports the relationship from observation, or from an experiment that
does not show its dependence on the receptor; and \emph{indirect} when it matches only part of the relationship. Where
no paper links the pair to the target, a \emph{bridge} may join two papers: one links the pair, or one of its
partners, to a state of the receiver, and another describes the target as a marker of that same state.
Such a bridge provides indirect evidence for the proposed relationship.

Each candidate receives one literature verdict, the highest its papers reach: \emph{direct experimental support} (at
least one Level 1 paper), \emph{implied support} (at least one implied paper), \emph{indicates this may happen} (an
indirect paper or a two-paper bridge), \emph{indicated indirectly} (a three-paper chain) or \emph{no related
literature} (the searches ran and found nothing). Papers whose direction opposes the reported one are described
separately and do not count toward the verdict, and a search that could not run is never reported as an absence of
literature (Appendix~\ref{app:lit}).

\subsection{Biological reasoning}\label{sec:reason}

The reasoning agent interprets every reported candidate that lacks both of the two strongest kinds of support: a
direct record in an independent database, and a Level 1 paper. A candidate whose databases or literature search did
not run is also reasoned. The agent works on one candidate per session, through fourteen read-only tools. It argues
from database records, papers and known biology. It may not cite the study's own computation (methods, ranks or
statistics), so that the interpretation rests on prior knowledge alone and cannot appear to corroborate the
computation it interprets.

The agent returns a tier of plausibility: \emph{established} (directly reported by independent evidence),
\emph{implied} (implied by the literature), \emph{pathway hypothesis} (a hypothesized route through curated pathways)
or \emph{no route}. It adds a mechanistic interpretation, the agreement of the evidence with the reported direction,
alternative explanations and a suggested experiment. Code caps the tier at what the evidence supports and computes a
confidence of high, medium or low from the number and independence of the supporting items; flags of possible
technical artifact, such as a rare receptor, imputed expression or support from a single method, cap it at low. Code
also rejects any number that the agent types: a number in an evidence-linked claim is a placeholder that code fills
from a cell of a result table. An independent rigor-reviewer agent then scores each assessment against a ten-item
rubric (Appendix~\ref{app:reason}).

\subsection{Report generation}\label{sec:report}

MCRN-agent writes a results report and a supplementary document in Markdown, rendered to HTML and PDF. The report
opens with the study, its configuration and the dataset. A summary table follows, with one row per reported
candidate: the voters whose ballot holds it, the supporting databases, the literature verdict, a brief summary of any
reasoning, and the reported direction. Then comes one section per candidate, with its raw data, the figures and values
of every combination, and its database, literature and reasoning evidence. The prose reports two-sided $P$ values,
effect sizes with standard errors, proportions as counts and percentages, and percentiles. The supplementary document
holds the details needed to reproduce the study, including its cost, and an appendix that links every claim to its
evidence. Rendering is deterministic: the same study yields identical files (Appendix~\ref{app:report}).

\subsection{Datasets and case studies}\label{sec:data}

\paragraph{Breast cancer} The breast cancer data are the 10x Genomics Xenium section of Janesick et al.
\cite{janesick2023xenium}, measured with a 313-gene panel. The section was segmented with the deep-learning method
BIDCell \cite{fu2024bidcell} into 103,209 cells, annotated into 18 cell types, and paired with scRNA-seq of 30,365
cells from the same publication. In the breast cancer case study (BC-MRC1), the receiver cells were the macrophages
(11,783 cells) and the target was the gene \textit{MRC1}, which the panel measures.

\paragraph{Alzheimer's disease} The AD case study used data from the Seattle Alzheimer's Disease
Brain Cell Atlas (SEA-AD) \cite{gabitto2024seaad}: multiplexed error-robust fluorescence in situ hybridization
(MERFISH) sections of the middle temporal gyrus, measured with a 140-gene panel, paired with single-nucleus RNA-seq of
the same donors, which serves as the scRNA-seq modality. We analyzed one section from each of four donors, chosen for
the largest numbers of microglia and perivascular macrophages (the Microglia-PVM subclass, 4,873 receiver cells in
all). The target was the phenotype ``AD associated microglia immune activation''. It was resolved into ten genes, none
of which is on the panel: \textit{ACSL1}, \textit{APOC1}, \textit{APOE}, \textit{CTSB}, \textit{CTSD}, \textit{FTL},
\textit{GPNMB}, \textit{HLA-DRA}, \textit{ITGAX} and \textit{SPP1}.

\paragraph{Analysis settings} Both case studies ran in automatic mode with four integration methods (MaxFuse, ENVI,
SpaIM and Emerge), all five CCI methods and a reporting limit of $N=15$ candidates. Appendix~\ref{app:data}
describes data processing, section and donor selection and target resolution.

\section*{Data availability}

The MERFISH and single-nucleus RNA sequencing data used in the Alzheimer's disease analysis are available
from the Seattle Alzheimer's Disease Brain Cell Atlas (SEA-AD) at
\url{https://brain-map.org/consortia/sea-ad/our-data}.
The Xenium and single-cell RNA sequencing data used in the breast cancer analysis are available
from 10x Genomics at \url{https://www.10xgenomics.com/products/xenium-in-situ/human-breast-dataset-explorer}.

\section*{Code availability}

The source code for MCRN-agent is available at \url{https://github.com/lugia-xiao/MCRN_agent}.

\section*{Acknowledgements}

\noindent\textbf{Author Contributions and Version Statement}

\noindent
All intellectual and scientific contributions to the work presented in this version, including
conceptualization, methodological development, software implementation, experimental design and execution,
data analysis, interpretation, and manuscript preparation, were made by the listed authors. All
project-specific computational and experimental resources were independently secured by the listed authors.
The authorship and contribution statements reflect the contributions made as of the initial public release
of this work. All listed authors have reviewed and approved this version for public dissemination.
Subsequent changes to authorship and contributor roles, if any, will reflect actual contributions and follow
applicable institutional and publication ethics guidelines.

\clearpage
\begingroup
\small
\bibliographystyle{unsrt}
\bibliography{references}

@article{abdelaal2020spage,
  author  = {Abdelaal, Tamim and Mourragui, Soufiane and Mahfouz, Ahmed and Reinders, Marcel J. T.},
  title   = {{SpaGE}: Spatial Gene Enhancement using {scRNA-seq}},
  journal = {Nucleic Acids Research},
  volume  = {48},
  number  = {18},
  pages   = {e107},
  year    = {2020},
  doi     = {10.1093/nar/gkaa740}
}

@misc{anthropic2024mcp,
  author       = {{Anthropic}},
  title        = {Introducing the {Model Context Protocol}},
  year         = {2024},
  howpublished = {\url{https://www.anthropic.com/news/model-context-protocol}}
}

@misc{anthropic2025agentsdk,
  author       = {{Anthropic}},
  title        = {{Claude Agent SDK}},
  year         = {2025},
  howpublished = {\url{https://github.com/anthropics/claude-agent-sdk-python}}
}

@article{armingol2021deciphering,
  author  = {Armingol, Erick and Officer, Adam and Harismendy, Olivier and Lewis, Nathan E.},
  title   = {Deciphering cell--cell interactions and communication from gene expression},
  journal = {Nature Reviews Genetics},
  volume  = {22},
  pages   = {71--88},
  year    = {2021},
  doi     = {10.1038/s41576-020-00292-x}
}

@article{armingol2024diversification,
  author  = {Armingol, Erick and Baghdassarian, Hratch M. and Lewis, Nathan E.},
  title   = {The diversification of methods for studying cell--cell interactions and communication},
  journal = {Nature Reviews Genetics},
  volume  = {25},
  pages   = {381--400},
  year    = {2024},
  doi     = {10.1038/s41576-023-00685-8}
}

@article{benjamini1995fdr,
  author  = {Benjamini, Yoav and Hochberg, Yosef},
  title   = {Controlling the false discovery rate: a practical and powerful approach to multiple testing},
  journal = {Journal of the Royal Statistical Society: Series B},
  volume  = {57},
  pages   = {289--300},
  year    = {1995},
  doi     = {10.1111/j.2517-6161.1995.tb02031.x}
}

@article{biancalani2021tangram,
  author  = {Biancalani, Tommaso and Scalia, Gabriele and Buffoni, Lorenzo and others},
  title   = {Deep learning and alignment of spatially resolved single-cell transcriptomes with {Tangram}},
  journal = {Nature Methods},
  volume  = {18},
  pages   = {1352--1362},
  year    = {2021},
  doi     = {10.1038/s41592-021-01264-7}
}

@article{boiko2023coscientist,
  author  = {Boiko, Daniil A. and MacKnight, Robert and Kline, Ben and Gomes, Gabe},
  title   = {Autonomous chemical research with large language models},
  journal = {Nature},
  volume  = {624},
  pages   = {570--578},
  year    = {2023},
  doi     = {10.1038/s41586-023-06792-0}
}

@article{bran2024chemcrow,
  author  = {Bran, Andres M. and Cox, Sam and Schilter, Oliver and Baldassari, Carlo and White, Andrew D. and Schwaller, Philippe},
  title   = {Augmenting large language models with chemistry tools},
  journal = {Nature Machine Intelligence},
  year    = {2024},
  doi     = {10.1038/s42256-024-00832-8},
  volume  = {6},
  pages   = {525--535}
}

@article{breiman2001rf,
  author  = {Breiman, Leo},
  title   = {Random forests},
  journal = {Machine Learning},
  volume  = {45},
  pages   = {5--32},
  year    = {2001},
  doi     = {10.1023/A:1010933404324}
}

@article{browaeys2020nichenet,
  author  = {Browaeys, Robin and Saelens, Wouter and Saeys, Yvan},
  title   = {{NicheNet}: modeling intercellular communication by linking ligands to target genes},
  journal = {Nature Methods},
  volume  = {17},
  pages   = {159--162},
  year    = {2020},
  doi     = {10.1038/s41592-019-0667-5}
}

@article{cang2023commot,
  author  = {Cang, Zixuan and Zhao, Yanxiang and Almet, Axel A. and Stabell, Adam and Ramos, Raul and Plikus, Maksim V. and Atwood, Scott X. and Nie, Qing},
  title   = {Screening cell--cell communication in spatial transcriptomics via collective optimal transport},
  journal = {Nature Methods},
  volume  = {20},
  pages   = {218--228},
  year    = {2023},
  doi     = {10.1038/s41592-022-01728-4}
}

@article{chen2015merfish,
  author  = {Chen, Kok Hao and Boettiger, Alistair N. and Moffitt, Jeffrey R. and Wang, Siyuan and Zhuang, Xiaowei},
  title   = {Spatially resolved, highly multiplexed {RNA} profiling in single cells},
  journal = {Science},
  volume  = {348},
  pages   = {aaa6090},
  year    = {2015},
  doi     = {10.1126/science.aaa6090}
}

@article{chen2024maxfuse,
  author  = {Chen, Shuxiao and Zhu, Bokai and Huang, Sijia and others},
  title   = {Integration of spatial and single-cell data across modalities with weakly linked features},
  journal = {Nature Biotechnology},
  volume  = {42},
  pages   = {1096--1106},
  year    = {2024},
  doi     = {10.1038/s41587-023-01935-0}
}

@article{dimitrov2022comparison,
  author  = {Dimitrov, Daniel and T{\"u}rei, D{\'e}nes and Garrido-Rodriguez, Martin and others},
  title   = {Comparison of methods and resources for cell-cell communication inference from single-cell {RNA-Seq} data},
  journal = {Nature Communications},
  volume  = {13},
  pages   = {3224},
  year    = {2022},
  doi     = {10.1038/s41467-022-30755-0}
}

@article{dimitrov2024liana,
  author  = {Dimitrov, Daniel and Sch{\"a}fer, Philipp Sven Lars and Farr, Elias and others},
  title   = {{LIANA+} provides an all-in-one framework for cell--cell communication inference},
  journal = {Nature Cell Biology},
  volume  = {26},
  pages   = {1613--1622},
  year    = {2024},
  doi     = {10.1038/s41556-024-01469-w}
}

@article{efremova2020cellphonedb,
  author  = {Efremova, Mirjana and Vento-Tormo, Miquel and Teichmann, Sarah A. and Vento-Tormo, Roser},
  title   = {{CellPhoneDB}: inferring cell--cell communication from combined expression of multi-subunit ligand--receptor complexes},
  journal = {Nature Protocols},
  volume  = {15},
  pages   = {1484--1506},
  year    = {2020},
  doi     = {10.1038/s41596-020-0292-x}
}

@article{ferguson2021europepmc,
  author  = {Ferguson, Christine and Ara{\'u}jo, Dayane and Faulk, Lynne and others},
  title   = {{Europe PMC} in 2020},
  journal = {Nucleic Acids Research},
  volume  = {49},
  pages   = {D1507--D1514},
  year    = {2021},
  doi     = {10.1093/nar/gkaa994}
}

@article{fischer2023ncem,
  author  = {Fischer, David S. and Schaar, Anna C. and Theis, Fabian J.},
  title   = {Modeling intercellular communication in tissues using spatial graphs of cells},
  journal = {Nature Biotechnology},
  volume  = {41},
  pages   = {332--336},
  year    = {2023},
  doi     = {10.1038/s41587-022-01467-z}
}

@article{fu2024bidcell,
  author  = {Fu, Xiaohang and Lin, Yingxin and Lin, David M. and others},
  title   = {{BIDCell}: Biologically-informed self-supervised learning for segmentation of subcellular spatial transcriptomics data},
  journal = {Nature Communications},
  volume  = {15},
  pages   = {509},
  year    = {2024},
  doi     = {10.1038/s41467-023-44560-w}
}

@article{gabitto2024seaad,
  author  = {Gabitto, Mariano I. and Travaglini, Kyle J. and Rachleff, Victoria M. and others},
  title   = {Integrated multimodal cell atlas of {Alzheimer's} disease},
  journal = {Nature Neuroscience},
  volume  = {27},
  pages   = {2366--2383},
  year    = {2024},
  doi     = {10.1038/s41593-024-01774-5}
}

@article{garciaalonso2019dorothea,
  author  = {Garcia-Alonso, Luz and Holland, Christian H. and Ibrahim, Mahmoud M. and Turei, Denes and Saez-Rodriguez, Julio},
  title   = {Benchmark and integration of resources for the estimation of human transcription factor activities},
  journal = {Genome Research},
  volume  = {29},
  pages   = {1363--1375},
  year    = {2019},
  doi     = {10.1101/gr.240663.118}
}

@misc{gitiiiag,
  author       = {Xiao, Xiao},
  title        = {{GITIII-AG}},
  year         = {2026},
  howpublished = {GitHub repository, \url{https://github.com/lugia-xiao/GITIII_AG}}
}

@article{haviv2025envi,
  author  = {Haviv, Doron and others},
  title   = {The covariance environment defines cellular niches for spatial inference},
  journal = {Nature Biotechnology},
  volume  = {43},
  number  = {2},
  pages   = {269--280},
  year    = {2025},
  doi     = {10.1038/s41587-024-02193-4}
}

@article{he2022cosmx,
  author  = {He, Shanshan and Bhatt, Ruchir and Brown, Carl and others},
  title   = {High-plex imaging of {RNA} and proteins at subcellular resolution in fixed tissue by spatial molecular imaging},
  journal = {Nature Biotechnology},
  volume  = {40},
  pages   = {1794--1806},
  year    = {2022},
  doi     = {10.1038/s41587-022-01483-z}
}

@article{he2023exfinder,
  author  = {He, Changhan and Zhou, Peijie and Nie, Qing},
  title   = {{exFINDER}: identify external communication signals using single-cell transcriptomics data},
  journal = {Nucleic Acids Research},
  volume  = {51},
  number  = {10},
  pages   = {e58},
  year    = {2023},
  doi     = {10.1093/nar/gkad262}
}

@article{heng2023cd206,
  author  = {Yu Heng and Xiaoke Zhu and Hanqing Lin and Ma Jingyu and Xuping Ding and Lei Tao and Liming Lu},
  title   = {{CD206$^{+}$} tumor-associated macrophages interact with {CD4$^{+}$} tumor-infiltrating lymphocytes and predict adverse patient outcome in human laryngeal squamous cell carcinoma},
  journal = {Journal of Translational Medicine},
  volume  = {21},
  number  = {1},
  pages   = {167},
  year    = {2023},
  note    = {PMID: 36864443}
}

@article{hodi2010ipilimumab,
  author  = {Hodi, F. Stephen and O'Day, Steven J. and McDermott, David F. and others},
  title   = {Improved survival with ipilimumab in patients with metastatic melanoma},
  journal = {New England Journal of Medicine},
  volume  = {363},
  number  = {8},
  pages   = {711--723},
  year    = {2010},
  doi     = {10.1056/NEJMoa1003466}
}

@article{hou2020natmi,
  title={Predicting cell-to-cell communication networks using {NATMI}},
  author={Hou, Rui and Denisenko, Elena and Ong, Huan Ting and Ramilowski, Jordan A. and Forrest, Alistair R. R.},
  journal={Nature Communications},
  volume={11},
  pages={5011},
  year={2020},
  doi     = {10.1038/s41467-020-18873-z}
}

@article{huang2025biomni,
  author  = {Huang, Kexin and Zhang, Serena and Wang, Hanchen and others},
  title   = {{Biomni}: A General-Purpose Biomedical {AI} Agent},
  journal = {bioRxiv},
  year    = {2025},
  doi     = {10.1101/2025.05.30.656746}
}

@article{janesick2023xenium,
  author  = {Janesick, Amanda and Shelansky, Robert and Gottscho, Andrew D. and others},
  title   = {High resolution mapping of the tumor microenvironment using integrated single-cell, spatial and in situ analysis},
  journal = {Nature Communications},
  volume  = {14},
  pages   = {8353},
  year    = {2023},
  doi     = {10.1038/s41467-023-43458-x}
}

@article{jiang2021cytosig,
  author  = {Jiang, Peng and Zhang, Yu and Ru, Beibei and others},
  title   = {Systematic investigation of cytokine signaling activity at the tissue and single-cell levels},
  journal = {Nature Methods},
  volume  = {18},
  pages   = {1181--1191},
  year    = {2021},
  doi     = {10.1038/s41592-021-01274-5}
}

@article{jin2021cellchat,
  author  = {Jin, Suoqin and Guerrero-Juarez, Christian F. and Zhang, Lihua and others},
  title   = {Inference and analysis of cell-cell communication using {CellChat}},
  journal = {Nature Communications},
  volume  = {12},
  pages   = {1088},
  year    = {2021},
  doi     = {10.1038/s41467-021-21246-9}
}

@article{kuhn2008caret,
  title={Building predictive models in {R} using the caret package},
  author={Kuhn, Max},
  journal={Journal of Statistical Software},
  volume={28},
  number={5},
  pages={1--26},
  year={2008},
  doi     = {10.18637/jss.v028.i05}
}

@article{lazarov2023resident,
  author  = {Tomi Lazarov and Sergio Juarez-Carre{\~n}o and Nehemiah Cox and Frederic Geissmann},
  title   = {Physiology and diseases of tissue-resident macrophages},
  journal = {Nature},
  volume  = {618},
  number  = {7966},
  pages   = {698--707},
  year    = {2023},
  note    = {PMID: 37344646}
}

@article{leach1996ctla4,
  author  = {Leach, Dana R. and Krummel, Matthew F. and Allison, James P.},
  title   = {Enhancement of antitumor immunity by {CTLA-4} blockade},
  journal = {Science},
  volume  = {271},
  number  = {5256},
  pages   = {1734--1736},
  year    = {1996},
  doi     = {10.1126/science.271.5256.1734}
}

@article{li2022benchmarking,
  author  = {Li, Bin and others},
  title   = {Benchmarking spatial and single-cell transcriptomics integration methods for transcript distribution prediction and cell type deconvolution},
  journal = {Nature Methods},
  year    = {2022},
  doi     = {10.1038/s41592-022-01480-9},
  volume  = {19},
  pages   = {662--670}
}

@article{li2023holonet,
  author  = {Li, Haochen and Ma, Tianxing and Hao, Minsheng and others},
  title   = {Decoding functional cell--cell communication events by multi-view graph learning on spatial transcriptomics},
  journal = {Briefings in Bioinformatics},
  volume  = {24},
  number  = {6},
  pages   = {bbad359},
  year    = {2023},
  doi     = {10.1093/bib/bbad359}
}

@article{li2024stdiff,
  author  = {Li, Kongming and Li, Jiahao and Tao, Yuhao and Wang, Fei},
  title   = {{stDiff}: a diffusion model for imputing spatial transcriptomics through single-cell transcriptomics},
  journal = {Briefings in Bioinformatics},
  volume  = {25},
  number  = {3},
  pages   = {bbae171},
  year    = {2024},
  doi     = {10.1093/bib/bbae171}
}

@article{li2025spaim,
  author  = {Li, Bo and Tang, Ziyang and Budhkar, Aishwarya and Liu, Xiang and Zhang, Tonglin and Yang, Baijian and Su, Jing and Song, Qianqian},
  title   = {{SpaIM}: single-cell spatial transcriptomics imputation via style transfer},
  journal = {Nature Communications},
  volume  = {16},
  pages   = {7861},
  year    = {2025},
  doi     = {10.1038/s41467-025-63185-9}
}

@article{li2026ccimethods,
  author  = {Li, Haochen and Zhou, Xiaoxiang and Sun, Xiaoqiang and Nie, Qing and Gao, Yibo and He, Jie},
  title   = {Computational methods for cell--cell communication via single cells},
  journal = {Nature Methods},
  year    = {2026},
  doi     = {10.1038/s41592-026-03287-4}
}

@article{lit_app_cd74_athero2025,
  author  = {Zhang, Kangnan and Chen, Jiong and Zhu, Zhenhua and Hu, Hong and Zhang, Qinghui and Jia, Rongrong and others},
  title   = {{{CD74}} Blockade Disrupts Endothelial Migrasome Signaling to Prevent Inflammatory Macrophage Differentiation and Inhibit Atherosclerotic Progression},
  journal = {Adv Sci (Weinh)},
  year    = {2025},
  volume  = {12},
  number  = {35},
  pages   = {e02838},
  doi     = {10.1002/advs.202502838},
  note    = {PMID: 40548932}
}

@article{lit_app_cd74_atrt2026,
  author  = {Yu Xue and Uvindu Thilanka and Drishty Badhon Sarker and Md Al Azad and Qing-Xiang Amy Sang},
  title   = {Astrocyte and microglial transcriptional programs in the atypical teratoid/rhabdoid tumor microenvironment},
  journal = {Cancers},
  volume  = {18},
  number  = {21},
  pages   = {3455},
  year    = {2026},
  note    = {PMID: 43026777}
}

@article{lit_app_cd74_dipg2026,
  author  = {Zhuang Wang and Ambuj Kumar and Banlanjo Umaru and Archana Mahadevan Iyer and Komal Khan and Hao-Han Pang and Maryam Fouladi and Rachid Drissi},
  title   = {Integrated multi-omics identifies lineage-dependent myeloid cells recruitment and the {APP--CD74} axis as an immunoregulatory target in pediatric high-grade glioma},
  journal = {Acta Neuropathologica},
  volume  = {152},
  number  = {1},
  year    = {2026},
  note    = {PMID: 42771061}
}

@article{lit_c3_gbm2024,
  author  = {Rosberg, Rebecca and Smolag, Karolina I. and Sj{\"o}lund, Jonas and Johansson, Elinn and Bergelin, Christina and Wahld{\'e}n, Julia and others},
  title   = {Hypoxia-induced complement component 3 promotes aggressive tumor growth in the glioblastoma microenvironment},
  journal = {JCI Insight},
  year    = {2024},
  volume  = {9},
  number  = {19},
  doi     = {10.1172/jci.insight.179854},
  note    = {PMID: 39172519},
  pages   = {e179854}
}

@article{lit_cd74_app_hypothalamus2022,
  author  = {Yilamujiang Ainiwan and Yiguang Chen and Chaofu Mao and Junxiang Peng and Siyuan Chen and Songtao Wei and Songtao Qi and Jun Pan},
  title   = {Adamantinomatous craniopharyngioma cyst fluid can trigger inflammatory activation of microglia to damage the hypothalamic neurons by inducing the production of {$\beta$}-amyloid},
  journal = {Journal of Neuroinflammation},
  volume  = {19},
  number  = {1},
  pages   = {108},
  year    = {2022},
  note    = {PMID: 35525962}
}

@article{lit_cd74_ferroptosis2026,
  author  = {Chen, Kang and Xu, Longfei and Wei, Aili and Li, Mengfan and Wei, Zilin and Chen, Congfei and others},
  title   = {Microglial {{CD74}} Modulates Ferroptosis-Associated Vulnerability in {A}lzheimer's Disease Models},
  journal = {Adv Sci (Weinh)},
  year    = {2026},
  doi     = {10.1002/advs.79026},
  note    = {PMID: 43113587},
  pages   = {e79026}
}

@article{lit_col10a1_crc2025,
  author  = {Hu, Shangshang and Ding, Muzi and Lou, Jinwei and Qin, Jian and Chen, Yuhan and Liu, Zixuan and others},
  title   = {{{COL10A1}}$^{+}$ fibroblasts promote colorectal cancer metastasis and {{M2}} macrophage polarization with pan-cancer relevance},
  journal = {J Exp Clin Cancer Res},
  year    = {2025},
  volume  = {44},
  number  = {1},
  pages   = {243},
  doi     = {10.1186/s13046-025-03510-8},
  note    = {PMID: 40826474}
}

@article{lit_fibrin_cd11b2023,
  author  = {Mendiola, Andrew S. and Yan, Zhaoqi and Dixit, Karuna and Johnson, Jeffrey R. and Bouhaddou, Mehdi and Meyer-Franke, Anke and others},
  title   = {Defining blood-induced microglia functions in neurodegeneration through multiomic profiling},
  journal = {Nat Immunol},
  year    = {2023},
  volume  = {24},
  number  = {7},
  pages   = {1173--1187},
  doi     = {10.1038/s41590-023-01522-0},
  note    = {PMID: 37291385}
}

@article{lit_fibrin_dementia2023,
  author  = {Kantor, A. B. and Akassoglou, K. and Stavenhagen, J. B.},
  title   = {Fibrin-Targeting Immunotherapy for Dementia},
  journal = {J Prev Alzheimers Dis},
  year    = {2023},
  volume  = {10},
  number  = {4},
  pages   = {647--660},
  doi     = {10.14283/jpad.2023.105},
  note    = {PMID: 37874085}
}

@article{lit_gas6_appps1_2022,
  author  = {Owlett, Laura D. and Karaahmet, Berke and Le, Linh and Belcher, Elizabeth K. and Dionisio-Santos, Dawling and Olschowka, John A. and Elliott, Michael R. and O'Banion, M. Kerry},
  title   = {{{Gas6}} induces inflammation and reduces plaque burden but worsens behavior in a sex-dependent manner in the {{APP}}/{{PS1}} model of {A}lzheimer's disease},
  journal = {J Neuroinflammation},
  year    = {2022},
  volume  = {19},
  number  = {1},
  pages   = {38},
  doi     = {10.1186/s12974-022-02397-y},
  note    = {PMID: 35130912}
}

@article{lit_gas6_mertk_phagocytosis2025,
  author  = {Yuanyuan Fan and Pengfei Ge and Xingxing Wang and Jingyi Xu and Jingfan Wang and Hongying Li and Qinyuan Gu and Haiyue Xie and Yifan Lin and Yangyang Lu and Chengkun Wang and Ping Xie and Zizhong Hu},
  title   = {Microglia-specific interleukin-4 delivery by engineered extracellular vesicles restores inner blood-retinal barrier in diabetic retinopathy via {GAS6--MERTK} pathway},
  journal = {Journal of Nanobiotechnology},
  volume  = {24},
  number  = {1},
  pages   = {101},
  year    = {2025},
  note    = {PMID: 41462307}
}

@article{lit_itgb2_human_ad2026,
  author  = {Charbonnier-Renaud, Denis and Jeannelle, F{\'e}licia and Budinger, Dimitri and Hammer, Ga{\"e}l P. and Darricau, Morgane and Heneka, Michael and Bouvier, David},
  title   = {Noradrenergic modulation of microglial inflammatory pathways highlights {ITGB2} in {Alzheimer's} disease},
  journal = {Alzheimers Dement},
  year    = {2026},
  volume  = {22},
  number  = {Suppl 1},
  doi     = {10.1002/alz71965_004686},
  note    = {Alzheimer's Association International Conference meeting abstract. PMID: 43136989},
  pages   = {e004686}
}

@article{lit_melittin_cd18_2026,
  author  = {Han, Ik-Hwan and Lee, Hyunju and Ko, Eunbin and Choi, Ilseob and Kim, Soyoung and Hwang, Deok-Sang and Bae, Hyunsu},
  title   = {Melittin Reprograms Tumor-Associated Macrophages Through {{CD18}}-Mediated Immunomodulation},
  journal = {Phytother Res},
  year    = {2026},
  volume  = {40},
  number  = {11},
  pages   = {6201--6215},
  doi     = {10.1002/ptr.70431},
  note    = {PMID: 42625356}
}

@article{lit_microglia_ad_review2026,
  author  = {Ma, Lizhen and Zhao, Yan and Cai, Chaochan and Liu, Qing and Hu, Xiangjun and Wang, Lifeng},
  title   = {Microglia in {A}lzheimer's Disease: From Homeostatic Guardians to Multifaceted Drivers of Neuropathology},
  journal = {Cells},
  year    = {2026},
  volume  = {15},
  number  = {14},
  doi     = {10.3390/cells15141291},
  note    = {PMID: 42505400},
  pages   = {1291}
}

@article{lit_mif_cd74_ali2026,
  author  = {Wang, Gui Na and Liu, Si and Xu, Wei},
  title   = {{{Meis1}}-driven suppression of {{MIF}}/{{CD74}} signaling promotes {{M2}} macrophage polarization and protects against inflammatory damage in experimental acute lung injury},
  journal = {Cell Biol Toxicol},
  year    = {2026},
  volume  = {42},
  number  = {1},
  doi     = {10.1007/s10565-026-10166-3},
  note    = {PMID: 41862651},
  pages   = {65}
}

@article{lit_pgrn_arthritis2026,
  author  = {Li, Congsun and Fan, Jiaqi and Sun, Tao and Cui, Wushi and Zou, Jiaxuan and Yang, Weinan and others},
  title   = {Targeting the {{PGRN}}-{{BMP}} Lysosomal Axis With {{NPs@PGRN}} Reverses Immunometabolic Dysfunction in Chronic Septic Arthritis},
  journal = {Adv Sci (Weinh)},
  year    = {2026},
  volume  = {13},
  number  = {28},
  pages   = {e12133},
  doi     = {10.1002/advs.202512133},
  note    = {PMID: 41837858}
}

@article{lit_pgrn_tme_review2026,
  author  = {Gaia Insinga and Caterina Tomassetti and Vrunda Satasiya and Francesca Gimigliano and Antonio Giordano and Emanuele Giurisato and Andrea Morrione},
  title   = {Progranulin and inflammation-induced cancer: an important player in the tumor microenvironment?},
  journal = {Journal of Cellular Physiology},
  volume  = {241},
  number  = {5},
  pages   = {e70188},
  year    = {2026},
  note    = {PMID: 42112954}
}

@article{lit_tam_plaque2021,
  author  = {Youtong Huang and Kaisa E. Happonen and Patrick G. Burrola and Carolyn O'Connor and Nasun Hah and Ling Huang and Axel Nimmerjahn and Greg Lemke},
  title   = {Microglia use {TAM} receptors to detect and engulf amyloid {$\beta$} plaques},
  journal = {Nature Immunology},
  volume  = {22},
  number  = {5},
  pages   = {586--594},
  year    = {2021},
  note    = {PMID: 33859405}
}

@article{liu2022evaluation,
  author  = {Liu, Zhaoyang and Sun, Dongqing and Wang, Chenfei},
  title   = {Evaluation of cell-cell interaction methods by integrating single-cell {RNA} sequencing data with spatial information},
  journal = {Genome Biology},
  volume  = {23},
  pages   = {218},
  year    = {2022},
  doi     = {10.1186/s13059-022-02783-y}
}

@article{liu2024cytosignal,
  author  = {Liu, Jialin and Manabe, Hiroaki and Qian, Weizhou and Orikasa, S. and Ghaemmaghami, J. and Wang, Yichen and Gu, Yichen and Chu, Angel Ka Yan and Gadhvi, Gaurav and Song, Yuxuan and McClinden, P. and Lama, V. N. and Ono, Noriaki and Welch, Joshua D.},
  title   = {{CytoSignal} detects locations and dynamics of ligand-receptor signaling at cellular resolution from spatial transcriptomic data},
  journal = {Nature Genetics},
  volume  = {58},
  number  = {6},
  pages   = {1396--1408},
  year    = {2026},
  doi     = {10.1038/s41588-026-02624-9},
  note    = {Preprint: bioRxiv 10.1101/2024.03.08.584153}
}

@article{liu2026vista,
  author  = {Liu, Tianyu and Lin, Yingxin and Luo, Xiao and Sun, Yizhou and Zhao, Hongyu},
  title   = {{VISTA} uncovers missing gene expression and spatial-induced information for spatial transcriptomic data analysis},
  journal = {Communications Biology},
  volume  = {9},
  pages   = {203},
  year    = {2026},
  doi     = {10.1038/s42003-025-09479-6}
}

@article{miao2026paper2agent,
  author  = {Miao, Jiacheng and Davis, Joe R. and Zhang, Yaohui and Pritchard, Jonathan K. and Zou, James},
  title   = {Reimagining research papers as interactive and reliable {AI} agents},
  journal = {Nature},
  year    = {2026},
  doi     = {10.1038/s41586-026-11044-y},
  volume  = {658},
  pages   = {1272--1280}
}

@article{mullerdott2023collectri,
  author  = {M{\"u}ller-Dott, Sophia and Tsirvouli, Eirini and Vazquez, Miguel and others},
  title   = {Expanding the coverage of regulons from high-confidence prior knowledge for accurate estimation of transcription factor activities},
  journal = {Nucleic Acids Research},
  volume  = {51},
  pages   = {10934--10949},
  year    = {2023},
  doi     = {10.1093/nar/gkad841}
}

@misc{nichenetv2zenodo,
  author       = {Browaeys, Robin},
  title        = {{NicheNet-v2}: final networks and ligand-target matrices},
  year         = {2022},
  howpublished = {Zenodo},
  doi          = {10.5281/zenodo.7074291}
}

@article{oleary2016refseq,
  title={Reference sequence ({RefSeq}) database at {NCBI}: current status, taxonomic expansion, and functional annotation},
  author={O'Leary, Nuala A. and Wright, Mathew W. and Brister, J. Rodney and others},
  journal={Nucleic Acids Research},
  volume={44},
  number={D1},
  pages={D733--D745},
  year={2016},
  doi     = {10.1093/nar/gkv1189}
}

@article{peng2025macrophage,
  author  = {Mengyuan Peng and Niannian Li and Hongbo Wang and Yaxu Li and Hui Liu and Yanhua Luo and Bao Lang and Weihang Zhang and Shilong Li and Liujun Tian and Bin Liu},
  title   = {Macrophages: subtypes, distribution, polarization, immunomodulatory functions, and therapeutics},
  journal = {MedComm},
  volume  = {6},
  number  = {8},
  pages   = {e70304},
  year    = {2025},
  note    = {PMID: 40717900}
}

@article{qu2025crisprgpt,
  author  = {Qu, Yuanhao and others},
  title   = {{CRISPR-GPT} for agentic automation of gene-editing experiments},
  journal = {Nature Biomedical Engineering},
  volume  = {10},
  pages   = {245--258},
  year    = {2025},
  doi     = {10.1038/s41551-025-01463-z}
}

@article{raghavan2025cellagentchat,
  author  = {Raghavan, Vishvak and Zheng, Yumin and Li, Yue and Ding, Jun},
  title   = {Harnessing agent-based frameworks in {CellAgentChat} to unravel cell--cell interactions from
             single-cell and spatial transcriptomics},
  journal = {Genome Research},
  volume  = {35},
  number  = {7},
  pages   = {1646--1663},
  year    = {2025},
  doi     = {10.1101/gr.279771.124}
}

@article{rao2026renoir,
  author  = {Rao, Narein and Kumar, Tanush and Kazemi, Dina and others},
  title   = {Charting spatial ligand-target activity using {Renoir}},
  journal = {Nature Communications},
  volume  = {17},
  pages   = {3983},
  year    = {2026},
  doi     = {10.1038/s41467-026-72388-7}
}

@article{revel2022c1q,
  author  = {Margot Revel and Catherine Saut{\`e}s-Fridman and Wolf-Herman Fridman and Lubka T. Roumenina},
  title   = {{C1q$^{+}$} macrophages: passengers or drivers of cancer progression},
  journal = {Trends in Cancer},
  volume  = {8},
  number  = {7},
  pages   = {517--526},
  year    = {2022},
  note    = {PMID: 35288093}
}

@inproceedings{roohani2025biodiscoveryagent,
  author    = {Roohani, Yusuf and others},
  title     = {{BioDiscoveryAgent}: An {AI} agent for designing genetic perturbation experiments},
  booktitle = {International Conference on Learning Representations (ICLR)},
  year      = {2025}
}

@article{sangaram2024nichenet,
  author  = {Sang-aram, Chananchida and Browaeys, Robin and Seurinck, Ruth and Saeys, Yvan},
  title   = {Unraveling cell-cell communication with {NicheNet} by inferring active ligands from transcriptomics data},
  journal = {Nature Protocols},
  volume  = {20},
  number  = {6},
  pages   = {1439--1467},
  year    = {2025},
  doi     = {10.1038/s41596-024-01121-9}
}

@article{sayers2022ncbi,
  author  = {Sayers, Eric W. and Bolton, Evan E. and Brister, J. Rodney and others},
  title   = {Database resources of the {National Center for Biotechnology Information}},
  journal = {Nucleic Acids Research},
  volume  = {50},
  pages   = {D20--D26},
  year    = {2022},
  doi     = {10.1093/nar/gkab1112}
}

@article{seal2023hgnc,
  author  = {Seal, Ruth L. and Braschi, Bryony and Gray, Kristian and others},
  title   = {Genenames.org: the {HGNC} resources in 2023},
  journal = {Nucleic Acids Research},
  volume  = {51},
  pages   = {D1003--D1009},
  year    = {2023},
  doi     = {10.1093/nar/gkac888}
}

@article{shao2022spatalk,
  author  = {Shao, Xin and Li, Chengyu and Yang, Haihong and others},
  title   = {Knowledge-graph-based cell-cell communication inference for spatially resolved transcriptomic data with {SpaTalk}},
  journal = {Nature Communications},
  volume  = {13},
  pages   = {4429},
  year    = {2022},
  doi     = {10.1038/s41467-022-32111-8}
}

@article{stahl2016visium,
  author  = {St{\aa}hl, Patrik L. and Salm{\'e}n, Fredrik and Vickovic, Sanja and Lundmark, Anna and
             Navarro, Jos{\'e} Fern{\'a}ndez and Magnusson, Jens and Giacomello, Stefania and Asp, Michaela and
             Westholm, Jakub O. and Huss, Mikael and others},
  title   = {Visualization and analysis of gene expression in tissue sections by spatial transcriptomics},
  journal = {Science},
  volume  = {353},
  number  = {6294},
  pages   = {78--82},
  year    = {2016},
  doi     = {10.1126/science.aaf2403}
}

@article{swanson2025virtuallab,
  author  = {Swanson, Kyle and Wu, Wesley and Bulaong, Nash L. and Pak, John E. and Zou, James},
  title   = {The {Virtual Lab} of {AI} agents designs new {SARS-CoV-2} nanobodies},
  journal = {Nature},
  year    = {2025},
  doi     = {10.1038/s41586-025-09442-9},
  volume  = {646},
  pages   = {716--723}
}

@article{tanevski2022misty,
  author  = {Tanevski, Jovan and Ramirez Flores, Ricardo Omar and Gabor, Attila and Schapiro, Denis and Saez-Rodriguez, Julio},
  title   = {Explainable multiview framework for dissecting spatial relationships from highly multiplexed data},
  journal = {Genome Biology},
  volume  = {23},
  pages   = {97},
  year    = {2022},
  doi     = {10.1186/s13059-022-02663-5}
}

@article{tibshirani1996lasso,
  author  = {Tibshirani, Robert},
  title   = {Regression shrinkage and selection via the lasso},
  journal = {Journal of the Royal Statistical Society: Series B},
  volume  = {58},
  pages   = {267--288},
  year    = {1996},
  doi     = {10.1111/j.2517-6161.1996.tb02080.x}
}

@article{tirosh2016dissecting,
  author  = {Tirosh, Itay and Izar, Benjamin and Prakadan, Sanjay M. and others},
  title   = {Dissecting the multicellular ecosystem of metastatic melanoma by single-cell {RNA-seq}},
  journal = {Science},
  volume  = {352},
  pages   = {189--196},
  year    = {2016},
  doi     = {10.1126/science.aad0501}
}

@article{turei2021omnipath,
  author  = {T{\"u}rei, D{\'e}nes and Valdeolivas, Alberto and Gul, Lejla and others},
  title   = {Integrated intra- and intercellular signaling knowledge for multicellular omics analysis},
  journal = {Molecular Systems Biology},
  volume  = {17},
  pages   = {e9923},
  year    = {2021},
  doi     = {10.15252/msb.20209923}
}

@article{uniprot2023,
  title={{UniProt}: the Universal Protein Knowledgebase in 2023},
  author={{The UniProt Consortium}},
  journal={Nucleic Acids Research},
  volume={51},
  number={D1},
  pages={D523--D531},
  year={2023},
  doi     = {10.1093/nar/gkac1052}
}

@article{wang2025geneagent,
  author  = {Wang, Zhizheng and Jin, Qiao and Wei, Chih-Hsuan and Tian, Shubo and Lai, Po-Ting and Zhu, Qingqing and Day, Chi-Ping and Ross, Christina and Leaman, Robert and Lu, Zhiyong},
  title   = {{GeneAgent}: self-verification language agent for gene-set analysis using domain databases},
  journal = {Nature Methods},
  year    = {2025},
  doi     = {10.1038/s41592-025-02748-6},
  volume  = {22},
  pages   = {1677--1685}
}

@article{wang2025spatialagent,
  author  = {Wang, Hanchen and He, Yichun and Coelho, Paula P. and Bucci, Matthew and others},
  title   = {{SpatialAgent}: An autonomous {AI} agent for spatial biology},
  journal = {bioRxiv},
  year    = {2025},
  doi     = {10.1101/2025.04.03.646459}
}

@article{wolf2018scanpy,
  author  = {Wolf, F. Alexander and Angerer, Philipp and Theis, Fabian J.},
  title   = {{SCANPY}: large-scale single-cell gene expression data analysis},
  journal = {Genome Biology},
  volume  = {19},
  pages   = {15},
  year    = {2018},
  doi     = {10.1186/s13059-017-1382-0}
}

@article{wright2017ranger,
  author  = {Wright, Marvin N. and Ziegler, Andreas},
  title   = {ranger: A Fast Implementation of Random Forests for High Dimensional Data in {C++} and {R}},
  journal = {Journal of Statistical Software},
  volume  = {77},
  number  = {1},
  pages   = {1--17},
  year    = {2017},
  doi     = {10.18637/jss.v077.i01}
}

@article{xiao2024cellagent,
  author  = {Xiao, Yihang and others},
  title   = {{CellAgent}: An {LLM}-driven multi-agent framework for automated single-cell data analysis},
  journal = {arXiv},
  note    = {arXiv:2407.09811},
  year    = {2024}
}

@article{xiao2025gitiii,
  author  = {Xiao, Xiao and Zhang, Le and Zhao, Hongyu and Wang, Zuoheng},
  title   = {Inferring spatial single-cell-level interactions through interpreting cell state and niche correlations learned by self-supervised graph transformer},
  journal = {Nature Machine Intelligence},
  volume  = {8},
  number  = {1},
  pages   = {42--58},
  year    = {2026},
  doi     = {10.1038/s42256-025-01161-0},
  note    = {Preprint: bioRxiv 10.1101/2024.08.21.608964}
}

@article{xin2016mygene,
  title={High-performance web services for querying gene and variant annotation},
  author={Xin, Jiwen and Mark, Adam and Afrasiabi, Cyrus and Tsueng, Ginger and Juchler, Moritz and Gopal, Nikhil and Stupp, Gregory S. and Putman, Timothy E. and Ainscough, Benjamin J. and Griffith, Obi L. and Torkamani, Ali and Whetzel, Patricia L. and Mungall, Christopher J. and Mooney, Sean D. and Su, Andrew I. and Wu, Chunlei},
  journal={Genome Biology},
  volume={17},
  pages={91},
  year={2016},
  doi     = {10.1186/s13059-016-0953-9}
}

@article{xin2022lrloop,
  author  = {Xin, Ying and Lyu, Pin and Jiang, Junyao and Zhou, Fengquan and Wang, Jie and Blackshaw, Seth and Qian, Jiang},
  title   = {{LRLoop}: a method to predict feedback loops in cell-cell communication},
  journal = {Bioinformatics},
  volume  = {38},
  number  = {17},
  pages   = {4117--4126},
  year    = {2022},
  doi     = {10.1093/bioinformatics/btac447}
}

@article{yan2025stmlnet,
  author  = {Yan, Lulu and Cheng, Jinyu and Nie, Qing and Sun, Xiaoqiang},
  title   = {Dissecting multilayer cell--cell communications with signaling feedback loops from spatial transcriptomics data},
  journal = {Genome Research},
  volume  = {35},
  number  = {6},
  pages   = {1400--1414},
  year    = {2025},
  doi     = {10.1101/gr.279857.124}
}

@article{yang2026emerge,
  author  = {Yang, S.-T. and Peng, P. and He, H.-F. and Wang, M.-G. and Si, B.-H. and Zhang, X.-F. and Chen, L.},
  title   = {Microenvironment-aware transcriptome reconstruction in spatial transcriptomics},
  journal = {Nature Communications},
  volume  = {17},
  pages   = {10514},
  year    = {2026},
  doi     = {10.1038/s41467-026-77349-8}
}

@inproceedings{yao2023react,
  author    = {Yao, Shunyu and Zhao, Jeffrey and Yu, Dian and Du, Nan and Shafran, Izhak and Narasimhan, Karthik and Cao, Yuan},
  title     = {{ReAct}: Synergizing reasoning and acting in language models},
  booktitle = {International Conference on Learning Representations (ICLR)},
  year      = {2023}
}

@article{ying2025clockbase,
  author  = {Ying, Kejun and Tyshkovskiy, Alexander and Moldakozhayev, Alibek and Wang, Hanchen and others},
  title   = {Autonomous {AI} Agents Discover Aging Interventions from Millions of Molecular Profiles},
  journal = {bioRxiv},
  year    = {2025},
  doi     = {10.1101/2023.02.28.530532}
}

@article{zhang2021cellcall,
  author  = {Zhang, Yang and Liu, Tianyuan and Hu, Xuesong and others},
  title   = {{CellCall}: integrating paired ligand-receptor and transcription factor activities for cell-cell communication},
  journal = {Nucleic Acids Research},
  volume  = {49},
  number  = {15},
  pages   = {8520--8534},
  year    = {2021},
  doi     = {10.1093/nar/gkab638}
}

@article{zhang2025origene,
  author  = {Zhang, Zhongyue and Qiu, Zijie and Wu, Yingcheng and others},
  title   = {{OriGene}: A Self-Evolving Virtual Disease Biologist Automating Therapeutic Target Discovery},
  journal = {bioRxiv},
  year    = {2025},
  doi     = {10.1101/2025.06.03.657658}
}

@article{zhao2023neuronchat,
  author  = {Zhao, Wei and Johnston, Kevin G. and Ren, Honglei and Xu, Xiangmin and Nie, Qing},
  title   = {Inferring neuron-neuron communications from single-cell transcriptomics through {NeuronChat}},
  journal = {Nature Communications},
  volume  = {14},
  pages   = {1128},
  year    = {2023},
  doi     = {10.1038/s41467-023-36800-w}
}

@article{zhou2024autoba,
  author  = {Zhou, Juexiao and Zhang, Bin and others},
  title   = {An {AI} agent for fully automated multi-omic analyses},
  journal = {Advanced Science},
  volume  = {11},
  number  = {44},
  year    = {2024},
  doi     = {10.1002/advs.202407094},
  pages   = {2407094}
}

@article{zhu2021sparkx,
  author  = {Zhu, Jiaqiang and Sun, Shiquan and Zhou, Xiang},
  title   = {{SPARK-X}: non-parametric modeling enables scalable and robust detection of spatial expression patterns for large spatial transcriptomic studies},
  journal = {Genome Biology},
  volume  = {22},
  pages   = {184},
  year    = {2021},
  doi     = {10.1186/s13059-021-02404-0}
}
\endgroup

\clearpage
\appendix

\section{Detailed methods}

\subsection{Architecture, modes and failure handling}\label{app:arch}

\paragraph{Layers} MCRN-agent is organized in three layers.
\begin{itemize}
  \item The \emph{interaction layer} is a web application with five sections: Assistant (the chat, live progress and run
  controls), Progress (the step table, approval gates and downloads), Report (the rendered documents), Advanced, and
  Help. Help explains every step, approval gate and option and is shared with the command \texttt{mcrn explain}. An
  equivalent command-line interface is provided.
  \item The \emph{orchestration layer} is an explicit state machine of thirteen steps with declared dependencies,
  from data validation and integration through the CCI methods, harmonization and ranking to database evidence,
  literature evidence, visualization, reasoning and the report. They run on a local machine or as jobs on a SLURM cluster. Ranking precedes the
  evidence steps, so that the databases, the literature search and the reasoning all work on the same reported
  candidates.
  \item The \emph{tool layer} holds the deterministic components: data validation and conversion, integration of IST
  with scRNA-seq, the five CCI methods, ranking, a locally cached knowledge base of twelve
  curated resources, literature retrieval, figure generation and report assembly.
\end{itemize}

\paragraph{Reproducibility} A step is reused only when the hash of its declared inputs and parameters matches. A
parameter that can change an output is therefore part of the hash, whereas a resource request is not, so that
enlarging a job never discards finished work. Every result carries a provenance record. Every run also records the revision of the code it ran.

\paragraph{Agents} Every step is owned by an agent. The deterministic agents run the code of the layers above. On top of them,
MCRN-agent uses specialized LLM agents, each restricted to an explicit list of tools:
\begin{itemize}
  \item a \emph{target-resolution agent}, which turns a phenotype into a sourced gene list by web search;
  \item a \emph{literature-judge agent}, which reads each retrieved paper and returns its stance with verbatim
  supporting quotes;
  \item a \emph{reasoning agent}, checked by an independent \emph{rigor-reviewer agent}, which interprets candidates
  according to the evidence criteria in Appendix~\ref{app:reason};
  \item a \emph{chat assistant}, which answers questions about the running study;
  \item a \emph{supervisor agent} and a \emph{repair proposer}, which are consulted only for failures that the
  deterministic recovery rules cannot resolve.
\end{itemize}
The reasoning, reviewer and chat agents read the study through an in-process Model Context Protocol (MCP) server \cite{anthropic2024mcp} with
read-only tools. Examples are the candidate table, a candidate's per-method results, its database and literature
evidence, the figure index and a pathway-route finder. These agents return results only through structured
submission tools, whose content code checks. Appendix~\ref{app:prompts} describes the roles, tools, limits
and key rules of each agent.

\paragraph{Modes and approval gates} A study carries one of two modes, \texttt{human} (shown in the interface as
human-in-the-loop, the default) or \texttt{auto}. In human mode four approval gates pause the study:
\begin{itemize}
  \item PROPOSAL, before any computation, where the user can edit the proposed cohort, query and run options;
  \item TARGET, only for a program resolved from a phenotype (a gene list that the user typed needs no approval),
  where the user can edit the proposed genes;
  \item REASONING, after the reasoning step, where the user can request changes with written reviewer notes, which
  reset the reasoning and report steps and are passed to the new reasoning pass as guidance;
  \item REPORT.
\end{itemize}
A gate never times out, and each gate states what it decided, for example the genes of the program and their
sources. In auto mode every gate is approved automatically, but each decision is recorded and announced in the chat
with what was decided.

\paragraph{Commands given in the chat} In both modes the chat continues to accept instructions. Commands given in
words are carried out by code rather than by the model, at no LLM cost:
\begin{itemize}
  \item pausing, resuming or stopping the study;
  \item approving a gate;
  \item cancelling one method's running jobs, after which that method's finished runs are kept and later steps
  continue on what has finished;
  \item changing a run option, such as the number of reported candidates or the model.
\end{itemize}
A change that would re-run finished steps is named and carried out only after the user confirms it. A change that
would alter the identity of the study, such as the set of methods, the integration methods or the run levels, is
refused with its reason.

\paragraph{Failure handling} In both modes failures are handled by a bounded supervisor, which climbs the following
ladder:
\begin{enumerate}
  \item A deterministic remedy is applied only when it cannot change a result.
  \item A job that ran out of memory or time is resubmitted with a doubled request, up to the largest node that the
  step can reach; a job that needs more time is moved to the long queue.
  \item A transient hardware fault, such as a failing GPU, is retried at most twice per stage, avoiding the faulty
  node.
  \item Only when no rule explains a failure is the supervisor agent consulted. It has no tools and is limited to one
  of nine enumerated actions.
\end{enumerate}
After a run has failed, the supervisor may stop escalating it once the next attempt would need more than 600~GB of
memory or more than three days; GITIII-AG and stMLnet are exempt from this ceiling. A run that cannot be completed is
excluded with its measured reason, the study continues on what remains, and the report states what is missing. The
user can also leave one imputation $\times$ method combination out of a running study (\texttt{mcrn skip-run}). Its
finished runs are kept, its unfinished runs are not planned, and the report's limitations name it as stopped at the
user's request.

A fix that would change the science, such as dropping a method, narrowing the imputed gene set or changing a
parameter, is never applied automatically. When a failure is a defect in the pipeline's plumbing that no rule covers,
a model without tools may propose a small patch. The patch is applied only if it meets all of these conditions:
\begin{itemize}
  \item it touches at most three files and 40 lines;
  \item it passes a whitelist of files and configuration keys;
  \item it changes no scientific parameter, threshold, seed or step;
  \item it passes the project's tests in an isolated copy of the source.
\end{itemize}
One patch is proposed per step and per distinct defect; a defect that returns after a repair goes to a person. Every
applied patch is recorded as a code revision with a reverse patch, can be switched off, and is described in the
report.

\paragraph{Deployment} MCRN-agent runs on the user's own machine or cluster with the user's own Claude credential. A
portable copy of the software (\texttt{mcrn package}) carries the knowledge base, including NicheNet's full
ligand--target matrix and OmniPath's annotations, so that the databases can be queried without network access and
answer exactly as in the original installation. Every software environment can be rebuilt from pinned lock files.
The web interface listens only on the local machine unless network access is requested, which then requires an
access token.

\subsection{Input refinement and target definition}\label{app:input}

\paragraph{Target forms} A gene list is accepted either as a Python list literal of quoted symbols, such as
\texttt{['CD274', 'IDO1', 'IL10']}, or as symbols separated by commas, semicolons or spaces, such as
\texttt{CD274, IDO1, IL10}. A list literal is read with Python's \texttt{ast.literal\_eval}, so that no
user-supplied code is ever executed. Symbols are matched case-insensitively to the spelling used in the IST panel and
the paired scRNA-seq.

\paragraph{Gene-program score} A gene list, whether supplied by the user or resolved from a description, is
summarized into one per-cell score with \texttt{scanpy.tl.score\_genes} \cite{wolf2018scanpy}. The score of a cell is
the average expression of the program genes minus that of a reference set of control genes drawn from the same
expression bins \cite{tirosh2016dissecting}, with \texttt{ctrl\_size}~=~50, \texttt{n\_bins}~=~25,
\texttt{random\_state}~=~0 and \texttt{use\_raw}~=~False.

The score is computed once per biological sample over all of its sections, on log-normalized expression. Count data
are normalized to $10^{4}$ counts per cell and $\log(1+x)$-transformed on a copy, so that the user's matrix is never
modified. When program genes are absent from the panel, each method $\times$ imputation run computes the score on that
imputation's integrated expression: the log-normalized panel together with the imputed non-panel genes, with control
genes drawn from both. The target therefore differs slightly between imputations.

The program score is the target of every method that can faithfully take a continuous score. All program genes, and the score itself, are excluded from the LR features of every method.

\paragraph{Resolution of a described phenotype} A target-resolution agent (Claude Opus 5.5, run through the Claude
Agent SDK \cite{anthropic2025agentsdk}) has web search and web fetch as its only tools. Its fetches are restricted to
public web addresses, and its turns and cost are capped (Table~\ref{tab:agents}). It is instructed to:
\begin{itemize}
  \item use sources that explicitly list the genes of the program: curated gene-set collections (MSigDB, Gene
  Ontology, Reactome, KEGG), published signatures and reviews;
  \item build the program from its downstream and effector genes (TFs, enzymes, metabolic and intracellular
  signaling genes, intracellular markers and secreted products of the state) rather than from the cell-surface
  receptors at the top of the pathway;
  \item return at least 25, and at most 30, official HGNC symbols from at least four different queries;
  \item cite for every gene at least one of the sources it returns, and record each gene's role, whether the sources
  present it as a defining marker, and whether its expression rises or falls in the state;
  \item answer in a fixed schema that also records the queries it ran.
\end{itemize}
The proposal is then checked by code, in this order.
\begin{enumerate}
  \item Genes that cite none of the returned sources, and duplicates, are removed.
  \item Genes that the sources describe as falling in the state are removed, because the program score adds the
  expression of its genes.
  \item Symbols are normalized to HGNC \cite{seal2023hgnc}, and invalid or ambiguous symbols are removed. A gene that is off the IST panel and missing from at least one paired scRNA-seq dataset is removed; off-panel genes present in the scRNA-seq are kept and read from the
  integrated expression.
  \item \emph{Citation check.} A gene is kept only if a source that was actually read names it.
  \begin{itemize}
    \item The source may be any source of the same search, not only the one cited for the gene.
    \item A page that refuses the fetch is replaced by the open-access copy of the same article. That copy is
    identified by PMCID, PMID, DOI or exact title and read through Europe PMC \cite{ferguson2021europepmc} or the NCBI
    E-utilities \cite{sayers2022ncbi}.
    \item A redirect or bot-check page with less than 1,000 characters of visible text, or a PDF, is not taken as the
    article. A landing page that does not name the gene is followed by a search of the article's open full text.
    \item A gene is recognized however the article writes it: in mouse case, with Greek letters spelled out or as
    symbols, with any punctuation, or under an HGNC alias or previous symbol. A gene-family name (for example AKT,
    VEGF, NF-$\kappa$B or TGF-$\beta$) is not a mention of one member.
    \item A page is read once per search. A lookup that timed out is retried after 2 and 6~s.
    \item A gene whose sources could not be read at all is removed as \emph{not checked}, never as absent.
  \end{itemize}
  \item \emph{Receiver check.} Because a program is meant to describe the receiver, every remaining gene must be a
  gene of the receiver cell type in the user's own data. It must be detected in at least 10\% of the receiver cells
  (median across samples), and at a rate of at least 0.25 times the highest rate among the other cell types with at
  least 100 cells. Detection is measured on the IST panel where the gene is on it, and otherwise on each sample's own
  scRNA-seq, under that dataset's own label for the receiver as given by the approved label map. A gene that cannot
  be measured is kept with this caveat and ordered after every measured gene.
  \item \emph{Receptor check.} A gene that is the receptor of any pair in an LR table from which the methods build
  their features (those of GITIII-AG, CellChatDB, CellPhoneDB v2, the stMLnet prior database and the
  connectomeDB2020 table of Renoir) is withheld. Excluding it from the LR features would remove every pair it is the
  receptor of. A gene that is both ligand and receptor counts as a receptor.
  \begin{itemize}
    \item A receptor is kept only if the search flags it as a defining marker and at least two independent articles
    that were read name it; a publisher page and its open copy count once.
    \item Ligands are kept, and the proposal lists the LR pairs that each removes from the features.
  \end{itemize}
  \item If fewer than five genes pass, the five most frequently detected genes of the remaining pool are taken. A
  withheld receptor is never re-admitted, and resolution fails with a stated error if no pool gene is detected at all.
\end{enumerate}
The list is then limited to ten genes. When the cited sources were read, genes are ordered by the following keys,
each breaking ties left by the one before:
\begin{enumerate}
  \item genes that are neither ligand nor receptor first;
  
  \item measured before unmeasured;
  \item defining markers first;
  \item more articles naming the gene first;
  \item the search's own order;
  \item specificity to the receiver, then detection rate.
\end{enumerate}
Without read sources, specificity to the receiver orders the list. If fewer than ten genes remain, the agent is asked
once more for candidates that it has not yet proposed, excluding receptors, and the merged list is checked again
against all sources.

Every removed gene is reported with its reason and its measured value. The program, its sources and its genes are
presented at the TARGET gate, where the user may edit the list before any analysis starts.
A gene list that the user types goes through the receiver and receptor checks, whose
findings are reported beside each gene, but the list is kept as given, except that genes measured in neither modality are removed.

\paragraph{Representative member gene} Renoir needs the abundance of one gene, and stMLnet needs a gene that is a
node of its prior network, so neither can take a program score. For a program target, both analyze instead the
member gene that best represents the program. This is the member gene whose expression across the receiver cells
correlates best with the program score: Spearman $\rho$ is computed per sample and averaged with weights proportional
to the number of cells, and ties are broken by detection rate, mean expression and name.

The measurement basis depends on the panel. When every member gene is on the IST panel, the study's own IST score is
used. Otherwise, the program is re-scored on each sample's paired scRNA-seq (log-normalized to $10^{4}$ counts) and
correlated within its receiver cells.

A member gene is eligible when it is detected in at least 10\% of the receiver cells and is usable by the method. For
Renoir, it must have non-zero abundance in the receiver cells of every paired scRNA-seq dataset. For stMLnet, it must
be a target node of its prior network that is reached from a receptor through a TF. Where the program itself was
completed by the five-gene fallback above, the detection requirement is relaxed to detection in any receiver cell,
and the report says so.

The report names the gene and states that these methods answer a narrower question. Where no member gene is eligible,
they are reported as not applicable with the measured reason. The candidates they nominate keep the study's target,
so they vote in the consensus, and their votes are labeled with the gene.

\paragraph{Quality control} Before any method runs, MCRN-agent checks the following.
\begin{enumerate}
  \item[(i)] \emph{Pairing.} Every IST sample must be paired with exactly one scRNA-seq dataset of the same donor, no
  file may be shared between samples, and the content hash of every input file is recorded and re-checked by every
  downstream worker. Donor-level metadata that disagree between the two files or between sections, such as sex or
  neuropathological stage, are reported as a warning.
  \item[(ii)] \emph{Files.} The files must be readable AnnData objects, or a CSV file for the IST data, with per-cell
  sample, section, cell-type and cell identifiers, and with unique cell identifiers and gene names.
  \item[(iii)] \emph{Spatial coordinates.} Coordinates must be finite and two-dimensional. Duplicated positions are
  flagged when they exceed 1\% of cells. The coordinate scale is checked, with a warning when more than 20\% of
  nearest-neighbor distances are at least 80~\textmu m, and the overlap between sections is checked.
  \item[(iv)] \emph{Sections and cell types.} Each section must hold more than 50 cells, the receiver labels must be
  present (with a warning for any section with fewer than 100 receiver cells), and there may be at most 40 cell
  types.
  \item[(v)] \emph{Genes.} The checks cover the fraction of panel genes found in the scRNA-seq, whether the target is
  measured on the panel, and how many complete LR pairs the panel and the scRNA-seq cover once the target genes are
  excluded.
\end{enumerate}
The value type of every matrix is inferred from the data rather than assumed:
\begin{itemize}
  \item integer values with a maximum above 20 are counts;
  \item non-negative, non-integer values with a maximum of at most 30 are log-normalized;
  \item larger non-integer values are normalized.
\end{itemize}
A type the user declares is checked against the data. Where only log-normalized values are provided, counts are
recovered by exact inversion when this is possible. The breast cancer IST data, for example, invert as
$X=\log_2(1+\text{counts}/\text{library}\times 219.84)$, where 219.84 is the dataset's own scaling constant, with
a maximal deviation of $7.4\times10^{-13}$. If exact recovery is impossible, count-based methods other than
CytoSignal are reported as inapplicable unless the user explicitly enables labeled pseudo-counts.
The procedure for CytoSignal is described in Appendix~\ref{app:methods}.
Cells with zero total counts are removed before library-size normalization.

The cell-type column of each modality is chosen by the overlap of its labels with the other modality rather than by
its name, unless the user names the column, in which case it is used exactly as given. The labels provided with the
IST data are used as they are; label transfer from the paired scRNA-seq is available only as a concordance check. When
the two vocabularies differ, MCRN-agent proposes a label map, drafted deterministically by name matching, for approval
at the PROPOSAL gate. An IST dataset without a cell-type annotation is refused. The species is inferred from the case
of the panel symbols, and a stated species that contradicts it is reported as a warning.

Every finding is recorded as an error, a warning or a note, and a study cannot start while an error remains.

\subsection{Integration of IST and scRNA-seq}\label{app:integration}

MCRN-agent integrates the two modalities by imputation, in one job per section of each sample and always against that
sample's own paired scRNA-seq, so that the cells of one donor are never imputed from another donor's reference. Before
integration, the target gene and every program gene are removed from both matrices, so that they can neither be
imputed into measured cells nor act as anchors that align the two modalities, which would leak the target into its
own predictors. A program gene that the panel does not measure but every paired scRNA-seq dataset does is imputed as
an output gene only, so that the program score can be computed; such a target is labeled as imputed throughout the
report. A single target gene that the panel does not measure is refused unless imputed targets are allowed. The
study proposal allows them automatically when every paired scRNA-seq dataset contains the gene and an integration
method is selected.

The remaining genes shared by the two modalities serve as anchors. By default every gene of the scRNA-seq reference is
imputed, which restores the TFs that the TF-dependent methods and evidence sources require. Two smaller gene sets can
be selected instead: the LR genes together with the TFs of the curated TF$\rightarrow$target resources, or the LR genes
alone. The study proposal checks the chosen set against the memory available. The imputed matrix is stored in sparse
form, with a per-cell uncertainty where the method defines one, and the user's original IST matrix is never modified.

Four published integration methods were used in this work: MaxFuse (the default), ENVI, SpaIM and Emerge. Each is
called through its own implementation, pinned to a fixed version and run in its own environment, with the parameters
of its authors' tutorial or benchmark scripts and with every random seed that the package exposes. Each was validated
against its own tutorial or published results; a validation could show that the method reproduced its published
result, that MCRN-agent's code diverges from the package (the only outcome that would indicate an error in
MCRN-agent), or that MCRN-agent is faithful to the package but the package itself does not reproduce its publication.
\begin{itemize}
  \item \textbf{MaxFuse} (the default) \cite{chen2024maxfuse} matches each IST cell to a scRNA-seq cell through
  iterative fuzzy-smoothed co-embedding and matching on the shared genes, using the cell-type labels of both
  modalities. It assigns each IST cell the log-normalized expression of its matched scRNA-seq cell, with an
  uncertainty of one minus the matching score. MCRN-agent calls the MaxFuse integration used by GITIII-AG with the
  parameters of its tutorial: metacell size 2, initialization and refinement weights 0.3, propagation weights 0.4 and
  refinement filter 0.1. Run through MCRN-agent's own workers on the tutorial's recorded gene set, it met all seven
  reproduction criteria. MaxFuse splits cells into batches without a seed, so two of its runs with the same seed
  share only 7.9\% of their matches; its validation was therefore judged against its own run-to-run variation.
  \item \textbf{ENVI} \cite{haviv2025envi} trains a conditional variational autoencoder jointly on the IST counts and
  the scRNA-seq counts of the shared genes. Its spatial branch also reconstructs each cell's covariance environment
  (COVET: 64 genes over the 8 nearest neighbors within the section), and it imputes through the single-cell decoder,
  with the defaults of the pinned package version (10{,}000 steps and a learning rate of $3\times10^{-4}$). ENVI
  matched its tutorial's gene selection and covariance genes.
  \item \textbf{SpaIM} \cite{li2025spaim} learns, gene by gene, a style transfer from the cell-type mean profile of a
  gene in the scRNA-seq to its spatial profile. It imputes every reference gene through the scRNA-seq encoder and the
  spatial decoder, with the defaults of the authors' scripts (300 epochs), and requires a GPU. Its published inference
  script does not run as released, so six documented fixes are applied to a copy of the pinned script; none of them
  touches the model, the losses or the training. Run against its paper's source data, SpaIM fell short of its
  published accuracy: mean Pearson correlation 0.648 through MCRN-agent and 0.652 for the unmodified upstream code,
  against 0.741 published. The difference between MCRN-agent and the upstream code (0.004) is within tolerance, so
  the shortfall lies in the upstream code. SpaIM reports no per-cell uncertainty.
  \item \textbf{Emerge} \cite{yang2026emerge} annotates IST cells with an ensemble $k$-nearest-neighbor classifier
  and describes each cell's microenvironment by the cell-type composition of its 50 nearest spatial neighbors. It
  reconstructs each cell's transcriptome by cell-type-constrained fused Gromov--Wasserstein optimal transport to the
  scRNA-seq cells, with the authors' default parameters and one minus the annotation confidence as uncertainty. Emerge
  reproduced the cell-level Pearson correlation of its paper's source data (0.493 against 0.494). Under MCRN-agent's
  own protocol, which withholds the target genes and so cannot follow the paper's, its workers matched the package in
  all 22 checks.
\end{itemize}
The outputs of all methods are converted to the same scale, $\log(1+x)$ of expression normalized to $10^{4}$ counts
per cell. How the integrated expression is used depends on the method.
\begin{itemize}
  \item When every target gene is measured on the IST panel, GITIII-AG trains its model on the measured panel and uses
  the integrated expression only for its LR analysis (the \emph{model-first} mode).
  \item When any target gene is absent from the panel, GITIII-AG integrates first and trains on the integrated
  expression (the \emph{impute-first} mode).
  \item The other four methods always run on the integrated expression.
\end{itemize}
In both modes, the LR genes on the panel take their integrated values, as in GITIII-AG's own MaxFuse analysis.

\paragraph{Analysis without imputation} Integration can also be switched off. Every method then analyzes the measured
panel alone, so that no imputed value enters the analysis; this suits panels that already measure the ligands,
receptors and target of interest. The same analysis can be run alongside an imputed one, as a leakage-free
\emph{panel-only control}.

\subsection{Spatial CCI inference}\label{app:methods}

MCRN-agent runs five spatial CCI methods that relate LR signaling to the target of a receiver cell type in
complementary ways. Each is called through its own published implementation, pinned to a fixed version, in its own
software environment. The pinned versions are GITIII-AG at commit 2072643, HoloNet 0.1.0, stMLnet 0.1.2 (commit
bfffc8f) with SPARK at commit a8b4bf2, Renoir at commit 2ea1c98, and CytoSignal at commit b2c1a3c. No installed
package is edited; the settings that MCRN-agent adapts for single-cell IST are stated below for each method.

Each implementation was validated against its own tutorial before being included; the result is given with each
method below. stMLnet's tutorial publishes no output to compare against, so it was validated by the tutorial's stated
assertions and by self-consistency checks. The receiver-only form of HoloNet was validated by showing that it is
numerically identical to the package when every cell is a receiver.

\paragraph{Samples} All methods exclude the target and program genes from their LR features.
Section~\ref{sec:cci} describes how tissue sections are grouped by donor, and Appendix~\ref{app:rank}
details how rankings are pooled.

\paragraph{Common candidate format} The output of every method is converted to a common format: ligand and receptor
(with complex subunits), sender cell types, rank and percentile, and direction, selection and effect size where the
method defines them.
\begin{itemize}
  \item \emph{Ranks and percentiles.} In every run, a pair's percentile is $p=1-(r-1)/n$, where $r$ is its mid-rank
  among the $n$ pairs the run tested; pairs that the method does not select share the mid-rank below the selected
  ones. Only the rank, percentile, direction and selection are compared across methods, never the raw scores.
  \item \emph{Orientation.} The ligand$\rightarrow$receptor orientation is checked against an index of 13{,}118
  directed LR edges from seven role-annotated resources (CellCall, CellChatDB, the LR database of GITIII-AG, LRLoop,
  NicheNet v2, OmniPath and the stMLnet prior database). A pair is re-oriented only when no resource records the
  emitted order and at least one records the reverse. A pair recorded both ways is flagged and never changed. The sender attribution of a re-oriented pair is not
  reused, because it was computed for the opposite orientation. The two orientations of one interaction are
  thus merged into a single candidate, and the orientation is re-checked wherever a result table is read back.
  \item \emph{Matching.} Pairs are compared as sets of harmonized subunits, after a small gene-alias map. A method's
  values and figures for a candidate are found by the same subunit-containment rule that the ranking uses, and the
  report says which pair they belong to when its genes differ from the candidate's.
\end{itemize}

\paragraph{Raw-data figure} In addition to each method's own figures, MCRN-agent draws for every reported candidate a
model-free view of the raw data, with five panels:
\begin{enumerate}
  \item[(a)] the target in the receiver cells;
  \item[(b)] the receptor in the receiver cells;
  \item[(c)] the concentration of ligand around each receiver cell, computed over its 100 nearest neighbors within
  the same section as $\sum_j \ell_j\, K(d_j)$, where $\ell_j$ is the ligand expression of neighbor $j$ and $d_j$ its
  distance, floored at 1~\textmu m. Three kernels are used: $K(d)=1/d$, $K(d)=1/d^{3}$, and contact, in which $K=1$ for
  a neighbor that shares an edge of the section's Delaunay triangulation and $K=0$ otherwise;
  \item[(d)] the product of (c) with the receiver's own receptor expression, that is, the signal available multiplied
  by the capacity to receive it;
  \item[(e)] the scatter of (d) against (a) over the receiver cells, annotated with Spearman's $\rho$, the two-sided
  $P$ of the Spearman test and $n$.
\end{enumerate}
Complex subunits are combined by their arithmetic mean, and cells with zero expression are kept, because a zero is a
measurement. A program target is shown as its score. Panels whose genes are all measured are drawn once; panels that
involve imputed genes are drawn under every imputation.

The spatial panels of one candidate are drawn on one section, chosen deterministically. The section comes from the
sample whose own effect for the candidate is the strongest in the reported direction, and within that sample it is
the section that holds the most receiver cells. All HoloNet maps of one study are drawn on the same section and tile.

\paragraph{GITIII-AG}
GITIII-AG \cite{gitiiiag} builds on GITIII
\cite{xiao2025gitiii}, a self-supervised graph transformer that predicts the state of every cell, its expression
relative to the mean of its cell type, from its 50 nearest spatial neighbors (distance threshold 80~\textmu m).
GITIII-AG then interprets the trained model at the level of LR interactions.

The influence of each neighbor is read from the model; influences below 2\% are treated as noise and set to zero.
Influence is related to distance by a smooth, monotone-decreasing, non-negative spline fitted for the receiver cell
type and target, or over all cells when fewer than 100 receivers are available. The signal that a receiver cell
receives through an LR pair is the sum, over its neighbors, of this distance weight multiplied by the ligand
expression in the neighbor and the receptor expression in the receiver. Each partner is the geometric mean of its
subunits. A receiver cell is analyzed only if it has a matched scRNA-seq profile itself and neighbors with a matched profile
carry more than 70\% of its distance weight.

A weighted LASSO \cite{tibshirani1996lasso} then regresses the target of the receiver cells on all received signals.
It down-weights the cells that the transformer predicts poorly, with weight $\exp(-|y-\hat{y}|/\max|y-\hat{y}|)$,
where $\hat{y}$ is the transformer's prediction. The penalty is chosen by five-fold cross-validation over 50 values
between $10^{-4}$ and 1. Its output is a signed coefficient for every LR pair:
\begin{itemize}
  \item MCRN-agent ranks the selected pairs (non-zero coefficient) by the magnitude of their coefficient;
  \item the weighted Pearson correlation between received signal and target is also computed; this marginal
  correlation is the quantity that votes on the direction of a candidate (Appendix~\ref{app:rank});
  \item up to three sender cell types are attributed by their share of the received signal.
\end{itemize}
A gene-program score is used directly as its target. Model hyperparameters follow the GITIII-AG
defaults: 50 epochs, learning rate $10^{-4}$, node dimension 256 and two attention heads.

GITIII-AG's own figures are exported for every run: the LASSO cross-validation curve, coefficient paths and largest
coefficients, scatters of the received signal against the target over all cells annotated with Pearson's and
Spearman's correlations, spatial maps of the measured and predicted target, and box plots of sender contributions. The
fitted distance spline is placed in the supplementary document. For every reported candidate, MCRN-agent adds a
three-panel figure on the chosen section:
\begin{itemize}
  \item (left) the received signal in the receiver cells;
  \item (middle) the target in the receiver cells;
  \item (right) their scatter, annotated with the weighted Pearson correlation computed by the pipeline itself,
  Spearman's $\rho$ and $n$.
\end{itemize}
It also adds one sender panel pooled over all analyzed cells. \emph{Validation.} Re-running GITIII-AG's analysis from the tutorial's trained model reproduced the tutorial's coefficients exactly (maximal absolute difference 0), and retraining the model
reproduced the tutorial's leading LR pairs and top sender cell type.

\paragraph{HoloNet}
HoloNet \cite{li2023holonet} represents the communication events (CEs) among cells as a multi-view network, with one
view per LR pair, in which an edge weights a sender's ligand expression by a receiver's receptor expression and by
their distance. It trains a multi-view graph convolutional network with attention to predict the target from these
views. The attention given to each view ranks the LR pairs, and the trained model is decomposed into functional
communication events (FCEs) between cell types. MCRN-agent calls the package's own functions with settings adapted to
single-cell IST:
\begin{itemize}
  \item a Gaussian distance kernel $\exp(-(d/100~\text{\textmu m})^2)$ for secreted ligands, by HoloNet's own rule, which sets the kernel's scale to twice its width parameter
  $w=50~\mu$m;
  \item for contact-dependent and extracellular-matrix pairs, the kernel $\exp(-(d/50~\text{\textmu m})^2)$ within
  20~\textmu m, which replaces the package's rule for spot-based data;
  \item LR pairs whose ligand and receptor are both expressed in more than 15\% of cells, with the detection rate of
  imputed genes taken from the paired scRNA-seq;
  \item filtering of CE edges against 200 expression-matched random LR pairs, and removal of edges between cells of
  the same type;
  \item 50 training repeats of 300 epochs, on tiles of at most 2{,}500 cells within each section. A tile with fewer
  than 50 receiver cells, or fewer than 10 receivers that express the target, is skipped.
\end{itemize}
Because the question concerns the receiver, HoloNet is fitted by default in a receiver-only form. The CE network and
the message passing still include every cell, but only receiver cells are used to train and evaluate the prediction
of the target, and the training/validation split (85/15) is drawn from them. The original form, which predicts the
target of every cell, is retained as an option.

LR pairs are ranked by their attention, scaled within each repeat and averaged over repeats and over tiles, weighted by
each tile's number of receiver cells. The score is unsigned, and up to three senders are attributed by the FCE
strength from each cell type to the receiver. A gene-program score is min--max scaled to $[0,1]$ before it is used as
the target.

HoloNet's own figures are the ranking of LR pairs by attention, the FCE cell-type network (placed in the supplementary
document) and the CE hotspot map. After ranking, MCRN-agent redraws them for every reported candidate from the saved
models, without retraining, and checks the redraw against the original outputs (maximal differences
$7.7\times10^{-17}$ for the CE network and $6.2\times10^{-8}$ for the FCEs). From HoloNet's own per-cell CE centrality,
MCRN-agent further draws a composite figure:
\begin{itemize}
  \item (top left) HoloNet's CE hotspot map;
  \item (top right) the target over the same cells;
  \item (bottom) the scatter of CE centrality against the target in the receiver cells, annotated with Pearson's $r$,
  Spearman's $\rho$, the two-sided $P$ of the Spearman test and $n$.
\end{itemize}
For demonstration, the hotspot map of one section is recomputed with HoloNet's own CE tensor over all of the section's
cells, where memory allows, so that one color means the same thing across the whole section. This map is computed
without the random-pair filter, whose memory cost on a whole section is prohibitive. The per-cell centrality it gives
agrees with the filtered one (Spearman 0.93--0.9998), and the ranking itself is unaffected.

\emph{Validation.} Run as the package's tutorial, HoloNet's original form reproduced the tutorial's expressed LR
table (325 pairs), the correlation between predicted and observed target (0.568 against 0.568) and the ordering of
the top LR pairs (14 of the top 15). Run through MCRN-agent's own workers, which replace the tutorial's continuous
cell-type input by discrete labels, it reproduced the prediction accuracy (0.571 against 0.568) but shared only 7 of
the top 15 LR pairs, because their order depends on that input.

\paragraph{stMLnet}
stMLnet \cite{yan2025stmlnet} models intercellular and intracellular signaling as a multilayer network. For each
sender cell type, it builds an LR$\rightarrow$TF$\rightarrow$target network from its prior database. The network is
restricted to:
\begin{itemize}
  \item ligands differentially expressed in the senders (adjusted $P\leq0.05$);
  \item receptors expressed in the receivers (mean $\geq0.1$ and detected in at least 5\% of cells);
  \item targets differentially expressed in the receivers ($|\log_2\mathrm{FC}|\geq1$), together with the query
  target.
\end{itemize}
Receptor$\rightarrow$TF links are taken above the 98th percentile of the prior's scores. stMLnet quantifies the
activity of each LR pair in each receiver cell as the receptor's expression multiplied by the distance-weighted ligand
expression of the surrounding senders ($R\sum L/d$, distances computed within each section). It explains the target's
expression in the receivers by random-forest regression \cite{breiman2001rf,wright2017ranger} on these signal
activities.

MCRN-agent fits one model with all non-receiver cells as senders and one model per sender cell type with at least ten
cells. Each model uses 500 trees, with hyperparameters tuned by random search with five-fold cross-validation
\cite{kuhn2008caret}. A model is fitted only with at least two informative features and at least ten receivers that
express the target. LR pairs are ranked by their permutation importance. A direction is assigned only where the
partial dependence of the target on the signal, computed on a ten-point grid between the 5th and 95th percentiles, is
clearly monotone: $|\rho|\geq 0.5$ between the grid and the partial dependence, and a range of at least 0.05 standard
deviations of the target.

On a targeted panel, the package's default enrichment test for linking receptors to TFs and TFs to targets has no
informative gene background, so MCRN-agent uses the package's alternative search mode for both links. Because its
target must be a gene node of the prior network, stMLnet analyzes the most representative member gene of a
gene-program target (Appendix~\ref{app:input}).

Its own figures are exported for every run: the alluvial plot of the 30 leading LR$\rightarrow$TF$\rightarrow$target
paths, the network of sender and receiver cell types weighted by summed LR importance, and the multilayer signaling
network of the three most important receptors. \emph{Validation.} Because stMLnet's tutorial publishes no output, it was validated
against the tutorial's seven stated assertions (run time, cell types, sender pairs, depth of the multilayer network,
number of output files, the activity of \textit{COL1A2} and the signals of \textit{COL9A2} and \textit{CCL5}), by a
separate check of the size of its prior database against the preprint, and by self-consistency checks. For example, the per-sender signal activities sum to the package's total activity (maximal
difference $1.1\times10^{-15}$).

\paragraph{Renoir}
Renoir \cite{rao2026renoir} scores the activity between a ligand and a target gene in each spatial neighborhood from
information-theoretic quantities estimated with the paired scRNA-seq reference. The activity is the product of a
point-wise enrichment of ligand and target abundance and an entropy-based measure of their cell-type specificity,
counted only where a receptor of the ligand is expressed (threshold 0.1).

MCRN-agent computes Renoir's per-cell activity between every ligand of its LR table and the target, separately for
each section, in a 30~\textmu m radius neighborhood, and pools the sections of each donor. The LR table is
connectomeDB2020 \cite{hou2020natmi}, with 1{,}804 pairs and 644 ligands. Each ligand is scored, and ranked, by its
mean activity in the receiver cells. A ligand is selected when this activity is significantly higher in receivers than
in other cells (one-sided Welch $t$-test, Benjamini--Hochberg $q\leq 0.05$ \cite{benjamini1995fdr}), and its effect
size is the $\log_2$ ratio of the two means.

Because Renoir resolves interactions at the level of the ligand and returns no sign, it acts as a corroborator in the
ranking: it can add support to an LR pair that another method has nominated, but it cannot nominate a candidate on its
own. Because Renoir requires the mRNA abundance of the target, it analyzes the most representative member gene of a
gene-program target. Its only plotting function draws several ligand--target pairs together, so Renoir is visualized
at the level of the run, by a bar chart of the 25 ligands with the highest mean activity in the receiver cells, rather
than per candidate. \emph{Validation.} Renoir reproduced its tutorial's activity scores, ligand--target counts (157 and 62) and pathway
clusters (25). Of its communication domains, five of the seven that could be matched were recovered, and the sizes
of the IL34, PGF and largest domains agreed within about 1\%; the number of domains was not reproduced (27 against
14). Run through MCRN-agent's own workers in the tutorial's neighborhood mode, it
reproduced the tutorial's scores; the 30~\textmu m radius used by the application gives scores on a different
scale.

\paragraph{CytoSignal}
CytoSignal \cite{liu2024cytosignal} infers LR signaling at single-cell resolution. It imputes ligand and receptor
expression over each cell's spatial niche: a Gaussian-weighted neighborhood (here of 200~\textmu m) for diffusible
interactions, and the Delaunay neighbors for contact-dependent ones. It then:
\begin{itemize}
  \item computes for every cell an interaction score located at the receiving cell;
  \item identifies the cells with significant signaling by a permutation test (100{,}000 permutations) with spatial
  false-discovery-rate control;
  \item ranks interactions by their spatial variability with SPARK-X \cite{zhu2021sparkx}.
\end{itemize}
Interactions are taken from CellPhoneDB v2 \cite{efremova2020cellphonedb}, whose partner order MCRN-agent converts to
ligand and receptor roles. The package's per-cell quality filters are disabled, because IST cells hold far fewer counts
than the filters assume.

CytoSignal requires count-scale expression. MCRN-agent used original counts when available and
recovered counts when the original transformation could be inverted exactly. For imputed expression
normalized to $10^4$ counts per cell and log-transformed, expected counts were reconstructed as
\[
\widehat C_{ig} = \bigl[\exp(X_{ig})-1\bigr]\frac{L_i}{10^4},
\]
where $X_{ig}$ denotes log-normalized expression of gene $g$ in cell $i$ and $L_i$ denotes the measured
library size of the corresponding spatial cell on the imaging panel. When library sizes were unavailable,
$L_i=10^4$ was assumed. CytoSignal was supplied with the corresponding library sizes to preserve the
original normalized expression. Reconstructed counts and any library-size assumptions were recorded in
the analysis provenance.

In each sample, interactions are ranked by the fraction of receiver cells with significant signaling. They are
selected when at least five receiver cells, and at least 5\% of all receivers, signal significantly and signaling is
enriched in receivers over other cells (Fisher's exact test, Benjamini--Hochberg $q\leq 0.05$). The association with
the target is the Spearman correlation between interaction score and target in the receiver cells, computed per
section and combined as the Fisher $z$
\[
z=\frac{\sum_s (n_s-3)\,z_s}{\sum_s (n_s-3)},\qquad \mathrm{SE}=\Bigl(\sum_s (n_s-3)\Bigr)^{-1/2}.
\]
Its sign gives the direction when the interaction is selected and the association has $q\leq0.05$.

CytoSignal's own figures are included in the report: the maps of ligand, receptor and interaction scores with
their significant cells, which the package draws for its three leading interactions per section; and the circos plots of
interactions. For every candidate and section, MCRN-agent
assembles a five-panel figure:
\begin{itemize}
  \item (top) CytoSignal's own maps of the ligand and receptor scores;
  \item (bottom) its map of the interaction score, followed by the scatters of the ligand score and of the
  interaction score against the target, computed from the per-cell values that CytoSignal saved.
\end{itemize}
Where the package drew no map for the candidate, the ligand and receptor maps are drawn from CytoSignal's saved
per-cell ligand and receptor factors, after checking that their product reproduces the saved interaction score. \emph{Validation.} Run as its tutorial, CytoSignal reproduced the cell and gene counts (4,623 cells and 15,343
genes), the neighborhood scale parameters, the ranking of interactions and the signaling-associated genes. Run through
MCRN-agent's own workers, it reproduced the neighborhood scales and leading interactions, but not the list of
signaling-associated genes, which comes from a seed-dependent LASSO selection.

\subsection{LR prioritization and pooling across imputations}\label{app:rank}

\paragraph{Each method's own ranking} Within a run, every tested pair has a percentile (Appendix~\ref{app:methods}).
For a single sample, a method's ranking is that of its run. For a cohort of several samples, pairs are ordered by their
mean percentile over the samples that tested them. Tied percentiles share the best rank. The rank covers all pairs of
the method, whether or not the method selected them.

\paragraph{Consensus ranking} Each voter contributes the best rank among pairs that match a candidate
under the rules in Section~\ref{sec:rank}. Equation~\ref{eq:consensus} defines a Borda count over
each voter's ballot. The ballot is the voter's first
$B_v=\min(10,n_v)$ pairs in order of its own rank. A voter that returned fewer than ten pairs therefore votes on the
list it actually produced, and the ballot does not change with the number of reported candidates. Each term is
rounded to two decimals before summation.

A voter whose ballot does not hold the candidate contributes nothing, with one exception. If its ballot holds a
different pair that shares the ligand or a receptor subunit and is not nested with the candidate, it contributes half
the points of its best-ranked such near miss. Five rules apply to near misses:
\begin{itemize}
  \item only one near-miss term is counted per voter, and never in addition to an exact match;
  \item no near-miss term is counted from Renoir;
  \item no near-miss term is counted for a candidate that no voter other than Renoir nominated;
  \item the term is zero when the near miss has the opposite ranking sign to the candidate, and the report shows the
  zero term as such;
  \item every near miss is labeled in the report with what it shares.
\end{itemize}
The \emph{ranking sign} $d(c)$ of a candidate is the sign on which three summaries agree: the majority sign of
GITIII-AG's coefficients among the samples that detect it, its single-sample direction, and its direction across the
signed methods that support it. A pair that is not a candidate takes the sign of its signed voters when they all
agree. A sign that is unknown or disputed never counts as opposite.

Renoir enters at the level of ligands: an LR pair whose ligand is in Renoir's own ballot receives Renoir's points,
but only if a voter other than Renoir nominated the pair. HoloNet enters as a single voter, in its receiver-only form.

\paragraph{Preferred method} A user may trust one CCI method more than the others, for example because it suits the
data or the question best, or because the user has validated it on similar data. MCRN-agent therefore lets the user
name a \emph{preferred method} $m^{*}$, whose votes count slightly more, and a \emph{preferred increase}
$\delta\ge0$. With $m(v)$ the method of voter $v$, the score of a nominated candidate becomes
\begin{equation}\label{eq:preferred}
S(c)=\sum_{v} w_v\,s_v(c),\qquad
w_v=\begin{cases}
1+\delta, & \text{if } m(v)=m^{*},\\[2pt]
1, & \text{otherwise,}
\end{cases}
\end{equation}
with $s_v(c)$ as in Eq.~\ref{eq:consensus}. The weight applies to every voter of the preferred method, under
whichever imputation, and to its near-miss half credit as well. It does not change which candidates are nominated.
By default the preferred method is GITIII-AG with $\delta=0.10$: a first place by GITIII-AG earns 11 points instead
of 10, and the candidate of the worked example in Section~\ref{sec:rank} scores $11+8=19$. The preference is mild by
design. It separates candidates with similar support in favor of the preferred method's ranking, but it cannot
override agreement among the other methods: one first place by the preferred method (11 points) still ranks below
two fifth places by voters of other methods (12 points). Setting the preferred method to none, or $\delta=0$, gives
Eq.~\ref{eq:consensus} exactly. The report states the factor applied and marks every weighted term, so that each
score can be checked against its votes. Both case studies used the default (Appendix~\ref{app:data}).

\paragraph{Reported candidates} The reported candidates are the first $N$ candidates of the consensus in score order
($N=15$ by default; the interface offers 10, 15, 20, 30 and 40). The database, literature and reasoning steps examine
this set, and the report is built from it. No candidate is added outside the score order, and database and literature
evidence never change the order.

\paragraph{Reported direction} The sign used for ranking and the direction reported to the reader are
computed separately. To estimate the reported direction, MCRN-agent combines the following correlation votes:
\begin{itemize}
  \item GITIII-AG casts one vote under each imputation: the sign of its marginal correlation between the received
  signal and the target in the receiver cells (for a cohort, combined over the samples).
  \item The raw data cast one vote per raw-data figure: the sign of the correlation, over the receiver cells, between
  the target and the inverse-distance ($1/d$) ligand concentration multiplied by the receptor expression.
\end{itemize}
Votes with an absolute correlation below 0.10 are excluded. The majority sign determines the
reported direction. If no supporting method provides a signed effect, the direction is a heuristic
estimate based on the correlation between received signal strength and target expression in receiver
cells, as for GRN--SORT1 in breast cancer (Fig.~\ref{fig:mrc1}).

If no vote qualifies or the vote is tied, the supporting methods can supply a direction through the
GITIII-AG regression coefficient, the CytoSignal association between interaction score and target, or the
stMLnet partial dependence. HoloNet and Renoir supply no signed effects. Disagreement among signed
methods is reported as mixed. If neither the correlation votes nor the supporting methods resolve the
direction, it remains unassigned. The summary table leaves tied votes blank, and individual votes are
retained in the result tables. These directions describe associations and do not establish causality.

\paragraph{Pooling across imputations} When a study runs several integration methods, every CCI method is run on every
imputation. Each method $\times$ imputation combination is ranked exactly as in a study with one imputation, and the
combinations then vote together (Eq.~\ref{eq:consensus}). Each combination $v=(m,i)$ of method $m$ and imputation $i$
contributes $s_v(c)$ (weighted by $w_v$ when a preferred method is set, Eq.~\ref{eq:preferred}), with its own
ranking, ballot length $B_v$ and matching. Renoir remains a corroborator under every
imputation. The candidates are the union of GITIII-AG's candidates over the imputations.

For every candidate, the pooled table records:
\begin{itemize}
  \item the combinations that support it, each with its own rank and points, which sum to the score;
  \item the number of combinations with an exact match;
  \item the integration methods under which the candidate is supported.
\end{itemize}
The report names each voter as a method $\times$ imputation combination (for example GITIII-AG $\times$ MaxFuse), and
states the support as $k$ of $K$, where $K$ is the number of combinations that cast a ballot.

Every planned combination is accounted for, as one of three kinds: one that ran; one that was refused, with its reason
(it casts no ballot); or one that the user left out. A combination whose results are no longer available is reported
as refused, with that cause, and is never dropped silently. A study with one imputation is unchanged by this
procedure. The panel-only control, when it is run, is never pooled and remains a separate leakage-free analysis.

\subsection{Database evidence}\label{app:db}

MCRN-agent assembles a local knowledge base from twelve curated resources. Each resource is downloaded once and
pinned to a fixed release, commit or retrieval date together with its checksum. Its symbols are mapped to approved
HGNC symbols \cite{seal2023hgnc}, and multi-subunit complexes are split into their member genes so that any subunit
can carry an interaction. The knowledge base is bundled with the software, so that it can be queried without network
access.

Eight evidence profiles built from these resources return a verdict on whether an LR pair is linked to a target gene.
The remaining resources are LR catalogs that record LR pairs only. They are used to confirm that an LR pair exists, to
fix its ligand$\rightarrow$receptor orientation, and as the first step of a signaling route.

\paragraph{OmniPath} OmniPath \cite{turei2021omnipath} is an integrated knowledge base of intercellular and
intracellular signaling. It combines more than 100 resources, most of them literature-curated, through a common
processing pipeline that records, for every interaction, the resources that support it and, where they state one,
whether the interaction is stimulatory or inhibitory. MCRN-agent uses its ligand--receptor network (12{,}508
interactions) and its directed, signed intracellular signaling network (64{,}576 interactions), retrieved through the
OmniPath Python client (version 1.0.12). These are combined with the CollecTRI regulons and with the DoRothEA regulons
in two layered evidence profiles.

\paragraph{NicheNet v2} NicheNet \cite{browaeys2020nichenet,sangaram2024nichenet} links ligands to the genes they
regulate. It integrates ligand--receptor, intracellular signaling and gene-regulatory interactions from many public
resources into one weighted prior network. The weights of the resources are optimized so that the network predicts the
transcriptional responses measured in ligand-treatment experiments, and the regulatory potential of a ligand for a
target is obtained by propagating the ligand's signal through this network. MCRN-agent uses version 2 of the human
networks and ligand--target matrix \cite{nichenetv2zenodo}: 4{,}986 LR pairs, the signaling and gene-regulatory
networks, and the regulatory potential of 1{,}226 ligands for 33{,}354 targets.

\paragraph{CollecTRI} CollecTRI \cite{mullerdott2023collectri} is a collection of signed TF--target interactions
compiled from twelve resources, including a large resource of interactions text-mined from the literature and several
manually curated databases. Each interaction is labeled as activating or repressing. MCRN-agent uses its 49{,}009
interactions between 1{,}176 TFs and 6{,}629 targets.

\paragraph{DoRothEA} DoRothEA \cite{garciaalonso2019dorothea} is a collection of TF regulons in which every
interaction carries a confidence level from A to E. The level reflects the number and kind of supporting evidence:
manual curation, ChIP-seq binding, TF-binding motifs in promoters, and inference from gene co-expression across
tissue samples. MCRN-agent uses the interactions of confidence levels A to C (32{,}286 interactions of 429 TFs).

\paragraph{CytoSig} CytoSig \cite{jiang2021cytosig} records the signed transcriptional response signatures of
cytokines, chemokines and growth factors. Each signature is derived from a large compendium of public transcriptomic
profiles of cells treated with that signal, so the resource records directly whether a signal increases or decreases
each response gene. MCRN-agent uses its signature matrix: 43 signals, of which all except nitric oxide map to ligand
genes (50 in all), and 4{,}881 response genes. As the only signed ligand--target resource, CytoSig is also the only
source that can contradict a candidate.

\paragraph{exFINDER} exFINDER \cite{he2023exfinder} was designed to identify signals that reach a cell population
from cells outside the profiled sample. Its prior knowledge is a three-layer network of ligand--receptor,
receptor--TF and TF--target interactions, assembled from the NicheNet v2 networks and several LR databases
(including OmniPath, SingleCellSignalR, CellChat and ICELLNET). MCRN-agent uses the three layers of its human network.

\paragraph{LRLoop} LRLoop \cite{xin2022lrloop} identifies feedback loops formed by pairs of LR interactions between
two cell types. Its prior knowledge consists of LR pairs, collected mainly from the NATMI connectome and curated
pathway resources, together with ligand--target and receptor--target regulatory-potential matrices built with the
NicheNet framework and binary ``bona fide'' regulatory links at an error rate of 0.1. MCRN-agent uses its default
human networks: 4{,}266 LR pairs, and 859 ligands and 724 receptors against 25{,}288 targets.

\paragraph{CellCall} CellCall \cite{zhang2021cellcall} infers communication by combining the expression of LR pairs
with the activity of the TFs downstream of each receptor. Its knowledge model links ligands, receptors and TFs through
KEGG signaling pathways and links each TF to its target genes. MCRN-agent uses its LR--TF table (2{,}218 LR pairs and
3{,}847 receptor--TF links) and its TF--target table (590{,}947 interactions of 199 TFs).

\paragraph{stMLnet prior database} The prior database of stMLnet \cite{yan2025stmlnet} combines LR pairs from
CellChat, connectomeDB2020, iTALK and NicheNet; TF--target interactions from TRRUST, HTRIdb, RegNetwork and GTRD; and
receptor--TF links obtained by a random walk with restart over curated signaling pathways. MCRN-agent uses its three
layers: 3{,}664 LR pairs, 872{,}490 receptor--TF links and 576{,}007 TF--target interactions.

\paragraph{LR catalogs} CellChatDB \cite{jin2021cellchat} (version 1; 1{,}981 interactions after expansion of
complexes) and CellPhoneDB v2 \cite{efremova2020cellphonedb} (1{,}106 interactions, as distributed with CytoSignal)
are manually curated catalogs of LR interactions that represent multi-subunit complexes and cofactors explicitly. The
LR database of GITIII-AG combines CellChatDB and NeuronChat \cite{zhao2023neuronchat} interactions with the ligands of
NicheNet v2. These catalogs record LR pairs only, so they return no LR$\rightarrow$target verdict. They are also the
resources that several of the methods use for inference.

\paragraph{Querying the databases} Every reported candidate is evaluated separately against each evidence profile.
A candidate consists of a ligand $L$, a receptor $R$ with its subunits, a target $T$ and a receiver cell type. Each
profile returns a stance: supports, contradicts, context-dependent, not found or not applicable. For a supporting or
contradicting verdict, the grade describes the basis of the evidence. The categories are
\begin{itemize}
  \item \emph{direct}: the resource states the relationship between the signal and the target itself;
  \item \emph{mechanistic}: the relationship is assembled from the resource's own layers;
  \item \emph{high-confidence computational support}: a regulatory potential in the highest percentile
  of the corresponding target distribution;
  \item \emph{indirect}: a lower qualifying regulatory potential or a regulatory path whose LR pair
  the resource does not record.
\end{itemize}
Three kinds of profile are evaluated differently.
\begin{itemize}
  \item For \emph{regulatory-potential matrices}, including NicheNet v2
  and LRLoop, we ranked each target gene among all potential targets of the corresponding ligand or receptor.
  Regulatory potentials at or above the 99th percentile were classified as high-confidence computational
  support, whereas those at or above the 95th percentile but below the 99th percentile were classified
  as indirect support. These classifications reflect the strength of computational evidence and do not
  establish receptor dependence or experimental causality. LRLoop's binary links were assessed
  separately from its continuous regulatory potentials.
  \item \emph{Signed signatures} (CytoSig): a strong response of $T$, that is an absolute coefficient in the top 5\%
  of the signal's response genes, supports the candidate when its sign agrees with the direction observed in the
  data. It contradicts the candidate when the sign is opposite, and is context-dependent when the signatures
  disagree.
  \item \emph{Layered profiles} (OmniPath with CollecTRI, OmniPath with DoRothEA, exFINDER, CellCall and the
  stMLnet prior database): MCRN-agent collects the TFs that regulate $T$ in the profile's TF--target layer and asks
  whether $R$ reaches one of them. $R$ reaches a TF when it is itself that TF, through the profile's recorded receptor--TF
  link, or, in the two OmniPath profiles only, through at most two steps of OmniPath signaling; a receptor subunit counts as a node. A candidate whose receptor
  reaches such a TF is supported mechanistically when the profile also records the LR pair, and indirectly when it
  does not.
\end{itemize}
A profile that cannot speak to the candidate returns \emph{not applicable}: $T$ is outside its target universe, or
none of the ligand or receptor subunits is one of its nodes. This verdict is reported separately from \emph{not
found}, which means asked and not recorded. A profile that was never queried is reported as such. Neither is read as
evidence against the candidate.

For a gene-program target, the databases are queried individually for three member genes, the \emph{queried
member genes}. For a
program resolved from a description, these are the genes cited by the most sources, then those whose citation was
verified. For a typed list, they are a reproducible draw seeded by the SHA-256 checksum of the sorted list. The
direction observed for the program score is not transferred to the member genes. The report names the queried genes
and states that the others were not queried.

The same evaluation is available outside a study as one call, \texttt{lr\_in\_databases(ligand, receptor, target,
receiver)} or \texttt{mcrn lr-lookup}. It reports, per source, whether a database records the LR$\rightarrow$target
relationship, and accepts the common alternative names of the genes (for example progranulin, sortilin or CD206).

\paragraph{Expression of the TFs} A route through a TF is evidence only if the receiver cells express the TF. This
\emph{TF-expression criterion} requires the TF to be detected in more than 10\% of the receiver cells.
\begin{itemize}
  \item A TF on the IST panel is read from the measurement, which decides alone.
  \item An off-panel TF must meet the criterion under at least two imputations. An imputation is uninformative when
  its fractions of expressing cells vary by no more than two percentage points across at least five of the TFs in
  question, as happens for an imputation that predicts every TF in every cell. Such an imputation is not used, and
  when fewer than two informative imputations remain, one suffices.
  \item When no imputation is informative, the criterion is reported as not evaluated and the route counts.
  \item When no route of a profile meets the criterion, the profile records the candidate as not found, and its
  routes through unexpressed TFs are not counted.
\end{itemize}
The standalone lookup has no receiver data and does not apply the criterion.

\paragraph{Direction} Where a database states a direction, it is compared with the direction measured in the data
and classed as concordant, discordant or unsigned.

\paragraph{Independence from the methods' priors} A database that a method used to make its prediction cannot
independently confirm that prediction. MCRN-agent therefore records the prior resources of every method:
\begin{itemize}
  \item GITIII-AG: CellChatDB, NeuronChat and the NicheNet v2 ligands;
  \item HoloNet: CellChatDB;
  \item Renoir: connectomeDB2020 and the NicheNet v2 ligand--target model;
  \item CytoSignal: CellPhoneDB v2;
  \item stMLnet: its own prior database.
\end{itemize}
It also records the lineage of the resources, since several are built on others; exFINDER and LRLoop, for example,
are built on the NicheNet networks. An evidence item is not independent for a candidate when its resource is,
contains, or shares an upstream source with, a prior that any method with a result for the candidate used for the same layer
of evidence. Evidence that merely records the existence of an LR pair never counts as independent. In the report, every
supporting resource is listed with its grade, and a resource that is not independent for the candidate is marked as a
prior. Only an independent record of the LR$\rightarrow$target link itself (grade \emph{direct}) can exempt a
candidate from biological reasoning.

\paragraph{Visualization of the database evidence} Each candidate's database-evidence block holds one curated
figure.
\begin{itemize}
  \item Where at least one profile supports the candidate, the figure is the \emph{recorded database network}, which
  shows what the resources already contain. Its nodes are the ligand, the receptor, every TF that a supporting
  resource links to the target (up to twelve), every intermediate signaling step that a record passes through, and
  the target. Each arrow is labeled with the resource that asserts that particular step: the
  ligand$\rightarrow$receptor$\rightarrow$TF steps of one record can come from OmniPath, for example, and its
  TF$\rightarrow$target step from CollecTRI. Matrix and signature records are drawn as a single arrow from the ligand
  or receptor to the target, with no TF invented. Resources that are not independent for the candidate are named as
  such, and for a gene-program target the network ends at the three member genes queried.
  \item Otherwise, the figure is the \emph{routes diagram}, the result of a deterministic search for plausible
  signaling routes. A breadth-first search runs from the receptor through the sparse intracellular layers (OmniPath
  signaling, excluding interactions recorded only by LR catalogs, and the CellCall receptor--TF links), with at most
  two intermediate steps, to the TFs that regulate the target in CollecTRI, DoRothEA or CellCall. Routes are ordered
  by length, and then by the number of independent resources that support their weakest step, and the three best are
  drawn in five columns: ligand, receptor, intermediate, TF and target. Each link is labeled with the databases that
  assert it, and a link asserted only by a method's prior is drawn dashed. The caption calls the routes curated
  hypotheses rather than measured pathway activity.
\end{itemize}

\paragraph{Biological context} Each candidate's section describes the ligand and the receptor in a few sentences.
These are taken from the NCBI Gene RefSeq summary \cite{oleary2016refseq}, retrieved through MyGene.info
\cite{xin2016mygene}, and from the UniProt annotations of tissue specificity and disease \cite{uniprot2023} that
concern the study's tissue or disease, each cited with its address and retrieval date. Up to four alternative names
of each gene, from the HGNC table, are listed for readers who know the gene under another name.

\subsection{Literature evidence}\label{app:lit}

MCRN-agent searches the literature for every reported candidate, including those that a database already records,
because a database entry and a published experiment answer different questions. Searches are run against Europe PMC
\cite{ferguson2021europepmc} and PubMed \cite{sayers2022ncbi}, at no more than three requests per second per service
with automatic retries. Every response is cached with its retrieval time, so that a study can be re-run offline and a
search that was not run is never confused with one that found nothing.

\paragraph{Query construction} Queries are built deterministically from templates and are restricted to titles and
abstracts. Each template is a conjunction of gene groups. Each group is the disjunction of the synonyms of one gene:
its HGNC symbol and approved name, curated synonyms, up to two HGNC alias names of at least six characters, its
aliases and previous symbols, hyphenated forms and spelled-out forms of Greek letters, up to 14 terms. For a complex, the group is the disjunction of its subunits.
Aliases that are common words or ambiguous abbreviations are excluded by a fixed list of 25 terms. A symbol that is
also an unrelated abbreviation carries an exclusion; for example, \textit{GRN} excludes ``gene regulatory network''.

The fourteen templates are listed in Table~\ref{tab:queries}. Every query names both the ligand and the receptor,
except the six templates that ask about one molecule by design and the two direct templates that pair one partner
with the target. Those two become the same query, which leaves at most 13 searches per service. The templates that use
pathway or phenotype terms run only when such vocabularies are configured: pathway terms for the target, and
phenotype terms for the receiver.

\begin{table}[h]
\centering
\small
\caption{Literature query templates. Each term is the disjunction of a gene's synonyms, or of a vocabulary of terms.
Templates marked * name one molecule by design.}
\label{tab:queries}
\begin{tabular}{@{}>{\raggedright}p{2.4cm}>{\raggedright}p{3.4cm}>{\raggedright\arraybackslash}p{9.0cm}@{}}
\toprule
Level & Template & Terms combined (AND) \\
\midrule
Direct & LR--target & ligand, receptor, target \\
Direct & ligand--target & ligand, target, receiver cell type \\
Direct & receptor--target & receptor, target, receiver cell type \\
Mechanistic & LR--pathway & ligand, receptor, pathway or TF terms \\
Mechanistic & LR--phenotype & ligand, receptor, receiver cell type, phenotype \\
Mechanistic & partner--phenotype* & ligand or receptor, receiver cell type, phenotype (first half of a bridge) \\
Context & LR--context & ligand, receptor, receiver cell type, disease \\
Context & receptor--cell* & receptor, receiver cell type \\
Context & ligand--cell* & ligand, receiver cell type \\
Contradiction & contradiction & ligand, receptor, target, terms for inhibition or absence of an effect \\
Function & target function* & target, function terms \\
Function & LR function & ligand, receptor, function terms \\
Function & ligand function* & ligand, function terms \\
Function & receptor function* & receptor, function terms \\
\bottomrule
\end{tabular}
\end{table}

No query is restricted to the study's disease, tissue or species. The context template names the disease as one
view among the others, and papers on the study's disease are preferred within the document cap. Each query returns at
most ten documents per service. Documents are de-duplicated by PMID or DOI, ordered by the level of the query that
retrieved them, and limited to 40 per candidate. For a gene-program target, one such search is run for each of the
three queried member genes, giving up to 120 documents.

\paragraph{Reading of each document} For a paper with an open-access full text in Europe PMC, the body is retrieved.
The judge then reads the abstract, up to 8{,}000 characters, together with the passages of the body that name the
ligand, receptor or target, up to 24{,}000 characters. A paper without an open-access body is judged on its abstract
alone.

The literature-judge agent is called once per document. Its only tool submits a structured judgment with these
fields:
\begin{itemize}
  \item the document's stance towards the candidate: supports, contradicts, context-dependent or unrelated;
  \item the strength of the link: direct, mechanistic or indirect;
  \item a verbatim quote that carries the claim, and up to three further verbatim sentences from the same paper,
  each labeled with the part of the relationship that it carries (the ligand, the receptor, the target, the
  relation between cells, or the experiment);
  \item the species, tissue, cell type and disease studied;
  \item the direction in which the ligand or receptor regulates the target: increases, decreases, both or not stated;
  \item the regulator that the quote names;
  \item the kind of evidence: experimental, observational, computational or review.
\end{itemize}
A paper from another disease, tissue or species is judged exactly as one from the study's own context, and its
context is labeled beside every quotation.

\paragraph{Checks by code} Every judgment is then checked by code, and the checks can only weaken it.
\begin{itemize}
  \item A quote must occur verbatim in the abstract or the body, after Unicode (NFKC) normalization of whitespace and
  typography, and must have at least 12 characters; otherwise the document is marked \emph{unreviewed}, meaning that it was
  retrieved but carries no judgment and never counts as evidence.
  \item A sentence that merely names an interacting pair, such as ``APP--CD74 signaling'' when \textit{CD74} is the target, is
  not evidence that the ligand regulates the target, unless the target's expression is stated to change. A
  perturbation of the ligand or receptor whose readout includes the target is evidence, even when the target is one
  of several readouts. Genes that are only listed together cannot support a candidate.
  \item A contradiction must name the ligand or receptor and the target.
  \item A signed direction requires words of increase or decrease in the quote.
  \item The experimental label is kept only when the quote describes an experiment.
\end{itemize}
A regulatory direction is compared with the sign that the study measured, and classed as concordant, discordant or
unsigned. A sign is assigned only when the cue of increase or decrease governs the target and is attributable to the
ligand or the receptor. A loss-of-function readout inverts the sign. Negations, actions of a third molecule, and
statements of effects in both directions leave the statement unsigned. A judgment is stored with the text, model and reasoning effort that produced it, and is reused for the identical
combination, for example when an interrupted step resumes.

\paragraph{Evidence levels} Each paper that supports the candidate is graded from its own sentences, never from
sentences of two papers combined.
\begin{itemize}
  \item \emph{Level 1, direct experimental support}: in experimental sentences, the paper manipulates the ligand,
  manipulates the receptor and measures the target as the readout, and the relationship is between cells. A ligand
  that CellChatDB annotates as secreted counts as acting between cells, even within one cell type.
  \item \emph{Implied}: the paper names the ligand, the receptor and the target together in a reported relationship,
  but from observation.
  \item \emph{Indirect}: only part of the relationship is matched.
\end{itemize}
Sentences from methods sections never count. A relationship stated only in the introduction or the discussion is
graded as implied at most.

\paragraph{Bridges} When no paper links the pair to the target, the literature may still connect them through a state
of the receiver, by a two-step bridge:
\begin{itemize}
  \item in one paper, the LR pair, its ligand or its receptor drives a state of the receiver (for example M2
  polarization or disease-associated microglia);
  \item in another paper, the target is described as a marker of that same state.
\end{itemize}
The two verbatim statements together are recorded as a bridge, which indicates, but never establishes, that the pair
may regulate the target. The second half is read from the documents retrieved for every candidate with the same
receiver and target.

A state is matched as a class of spellings configured for the receiver cell type, extended by composed terms (the
receiver's name with a generic state noun). A short upper-case abbreviation counts only when the same sentence spells
the state out. A sentence that describes methods, lists the gene among others, or states what the authors set out to
do is not a statement about the gene. Up to three complete bridges are printed with their two quoted, cited
statements.

Only when no two-step bridge is complete may a three-step chain through two configured states, drawn from three
papers, be reported. The precision of these bridges has not been established. Because evidence for either
partner can satisfy the first step, a bridge provides indirect support for a candidate without establishing
that the ligand acts through the specified receptor.

\paragraph{Reporting rule} Each candidate receives one literature verdict, the highest that its papers reach:
\begin{itemize}
  \item \emph{direct experimental support}, with the number of Level 1 papers;
  \item \emph{implied support}, where the exact LR$\rightarrow$target relationship is reported, with the number of
  papers;
  \item \emph{indicates this may happen}, for indirect support or a relationship bridged through a state of the
  receiver;
  \item \emph{indicated indirectly}, when only a three-step chain is complete;
  \item \emph{no related literature}, when the searches ran and nothing relevant was found.
\end{itemize}
A search that could not run is reported with its reason, and the step stops with an error unless the user accepts a report without that verdict. A candidate whose documents could not all be judged within the budget is reported as a
shortfall, never as an absence of evidence.

The literature block of a candidate holds, from verified quotes only:
\begin{itemize}
  \item a table of the relevant papers with what each matches (ligand, receptor, target, cell type and disease);
  \item the best supporting papers, up to ten, each with its verbatim quotes, its kind of evidence, its context and
  its citation;
  \item an \emph{Opposite evidence} paragraph, within the candidate's interpretation, for each paper whose stated
  direction is opposite to the reported one; such papers are not counted in the table, the counts or the verdict;
  \item the bridges towards the target, or the half that is missing, under ``Relation to the target''.
\end{itemize}
A candidate with no related literature receives a single sentence that says so.

\subsection{Biological reasoning}\label{app:reason}

Biological reasoning is the fallback for candidates without strong curated support, rather than a restatement of
evidence that already exists. The reasoning agent is therefore invoked for every reported candidate
except those with one of two kinds of support:
\begin{itemize}
  \item an independent database that records the LR$\rightarrow$target relationship itself (grade \emph{direct});
  \item a retrieved paper that gives Level 1 direct experimental support.
\end{itemize}
A mechanistic route, a resource used as a model prior, or implied, indirect or bridged literature evidence
does not exempt a candidate from reasoning. The agent also evaluates candidates for which databases were never queried or
the literature search did not run or failed.

\paragraph{Agent and tools} The reasoning agent works on one candidate per session. It reads the study only through an
in-process MCP server that exposes fourteen read-only tools:
\begin{itemize}
  \item the study overview and the target definition;
  \item the candidate table and a candidate's details;
  \item the per-method assessments;
  \item the database evidence and its paths;
  \item the literature, and the four literature views around the candidate: ligand$\rightarrow$target,
  receptor$\rightarrow$target, the function of the target and the function of the LR pair;
  \item the figure index;
  \item the pathway-route finder;
  \item the evidence for any set of genes;
  \item the diagnosis of a failed step.
\end{itemize}
It has three submission tools: a plausibility assessment, evidence-linked claims and a novelty assessment. A session
has no wall-clock limit and is bounded by its number of turns and its cost. Every built-in tool (shell, file access
and web access) is disabled, and any call to a tool outside this list empties the session's claims and novelty assessment. The
study's tables are hashed before and after each session, to confirm that they were not changed. The alternative names
of the genes are given to the agent as context only.

\paragraph{What the reasoning argues from} Reasoning is the argument from curated knowledge and published findings:
what the databases record, what the papers state, what the receptor is known to do, and which route could carry the
signal. The computation that raised the candidate is reported elsewhere in the report, in full. The agent may
therefore not name a method or an imputation $\times$ method combination, nor give a rank, percentile, detection
count, coefficient, effect size, $P$ value or any other number that the study computed. It may state the observed
direction only as an association. A submission that breaks this rule is returned to the agent with the offending
sentence quoted. Every sentence must be complete: no ellipses, and no quotation cut short.

\paragraph{Assessment} For each candidate the agent submits a tiered assessment of biological plausibility:
\emph{established}, \emph{implied}, \emph{pathway hypothesis} or \emph{no route}. The assessment includes:
\begin{itemize}
  \item a mechanistic interpretation that states whether the literature views connect, for example a ligand known to
  drive the target, a receptor known to signal to it, or a target whose function the pair plausibly changes;
  \item the agreement of the observed direction with each evidence item and each route;
  \item alternative explanations;
  \item a suggested experiment;
  \item an assessment of novelty, submitted through its own tool and requested for one candidate per pass by
  default; its list of searched sources is filled in by code.
\end{itemize}
The tier is verified by code and can only be lowered: it is capped at the tier that the evidence supports.
\emph{Established} requires an independent direct item, together with either direct literature or support from at
least two independent families of database sources. The NicheNet-derived resources (NicheNet, exFINDER, LRLoop and the
stMLnet prior database) count as one family, and a single database row is never sufficient. Three rules of direction
are checked:
\begin{itemize}
  \item an item that points in the opposite direction must be described as opposing;
  \item an \emph{established} tier that rests on unsigned evidence must state that the direction is not established;
  \item independent opposing evidence caps the confidence at medium.
\end{itemize}

The confidence is computed by code, never chosen by the agent:
\begin{itemize}
  \item \emph{established}: \emph{high} with at least two direct items, or with direct literature and at least two
  supporting items; \emph{medium} with one direct item and at least two supporting items, or with two independent
  source families; \emph{low} otherwise;
  \item \emph{implied}: \emph{medium} with at least two literature items and three supporting items, and \emph{low}
  otherwise;
  \item \emph{pathway hypothesis}: \emph{medium} when every intracellular step of the route is recorded by at least two
  independent sources,
  and \emph{low} otherwise;
  \item \emph{no route}: \emph{low}.
\end{itemize}
Artifact flags, such as a low prevalence of the receptor, dependence on imputed expression or support from a single
method, cap the confidence at \emph{low} without lowering the tier. Every claim of evidence must cite the item it rests on; a claim marked as inferred needs no citation.
Every number in a claim is a placeholder bound to a cell of a result table and rendered from that cell, so that a
claim containing a number typed by the model is rejected.

\paragraph{Rigor review} Each assessment is reviewed against a ten-item rubric (Appendix~\ref{app:prompts}), partly
by deterministic checks and partly by an independent reviewer agent with read-only tools.
\begin{itemize}
  \item Code scores items R1--R6 and R8, and the sign part of R7. Items R9 and R10 are scored by the reviewer alone.
  For items scored by both, the worse score is kept.
  \item The reviewer must score every item, and must quote verbatim, for every problem it raises, a sentence of what it
  was shown: the assessment, its caveats, or the sources it searched.
  \item An assessment with a major issue is revised once, by a new author session that receives every major and minor
  issue, and the revision is reviewed again.
\end{itemize}

\paragraph{Failures} A session that ends without a submission is recorded for that candidate, and the report says so.
A session that raises an error fails the step rather than producing a templated report, unless the user allows it.
A session that the model provider's safety check stops is reported as stopped, never as a missing submission. A
rejected credential stops the step at the first candidate. In human mode the user reviews the result at the REASONING
gate, where written reviewer notes are passed to a new reasoning pass as guidance. The chat assistant can request such
a pass at any time.

\paragraph{What the reader sees} The reader-facing interpretation of a candidate is drawn from the summary, the
opposite evidence, the direction, the suggested validation, the alternative explanations, the sources cited but not
independent, and the sources searched. The tier and its rule, the individual steps, the weakest link, the route, the
caveats and the rigor review are kept in the result tables and in the reasoning document of the study.

\subsection{Report generation}\label{app:report}

MCRN-agent writes two documents for every study: the results report, which is the main deliverable, and a
supplementary document. Both are written in Markdown and rendered to HTML and PDF. Each opens with a linked table of
contents that reaches every candidate's evidence blocks.
\begin{itemize}
  \item The HTML keeps the figures at full resolution and is sanitized before display.
  \item Two PDFs are written, a full one and a compressed one. In the compressed PDF, figures are converted to JPEG
  on a fixed ladder (at most 1{,}800, 1{,}400, 1{,}000 and 700 pixels on the longest side, at qualities 80, 72, 65 and
  55) until the document fits within 0.6 times the rendering engine's limit.
\end{itemize}
Both documents are shown in the Report section of the interface. Machine-readable records (JSON) are kept only as
internal state and in the result tables.

Reports are deterministic: each document depends only on the state of the study, and its time stamp is the start
time of the report step, so rendering a study twice yields identical files.

\paragraph{Structure of the results report} The report is written as the results section of a paper, in this order.
\begin{enumerate}
  \item \emph{Study overview}: the question.
  \item \emph{Analysis configuration and assumptions}: the decisions taken on the user's behalf, such as the
  annotation columns, the resolved gene program with its sources and the reason for every gene removed, and the
  applicability of each method.
  \item \emph{Dataset}: cell counts, cell types, spatial maps and, for a program target, maps of the program score.
  \item \emph{Summary of the reported candidates}: the summary table.
  \item \emph{Methods and evidence interpretation}: a definition, given once, of the quantities and evidence levels
  used throughout.
  \item One section per reported candidate.
  \item \emph{Limitations}.
  \item \emph{Provenance}, with a section on software debugging when a repair was applied.
\end{enumerate}
The summary table has one row per LR$\rightarrow$target candidate and six columns:
\begin{itemize}
  \item the relationship, marked when the target is imputed or only partly measured;
  \item the imputation $\times$ method combinations that rank the candidate in their own top ten, each with its rank,
  with near misses labeled by what they share and the votes of Renoir and stMLnet labeled with the member gene they
  analyzed;
  \item the databases that support it, each with its grade and marked when it is a method's prior;
  \item the literature verdict;
  \item where reasoning was called for, a brief summary of the assessment;
  \item the potential direction.
\end{itemize}

Each candidate's section holds, in order:
\begin{enumerate}
  \item an identity table (ligand, receptor, sender cell types, receiver and target, with its supporting methods);
  \item whether its genes are measured or imputed, and their alternative names;
  \item an evidence summary;
  \item the biological context of its genes and its direction;
  \item the spatial measurements before modeling, under every imputation where they involve imputed genes;
  \item the evidence from each imputation $\times$ method combination, with its key values and figures;
  \item the database evidence;
  \item the literature;
  \item where reasoning was called for, the interpretation; otherwise a short evidence assessment.
\end{enumerate}
When fewer than two methods illustrate a candidate with figures of its own pair, up to two combinations that
nominated a near miss are shown with a cross-reference to that pair's own section. The methods that could not answer
the question are described, with their reasons, in the supplementary document, and the main report keeps a sentence
pointing there. The summary of the study names how many integration methods and statistical models were combined; the
account of every combination is given in the tables, the supplementary document and the limitations.

\paragraph{Writing rules} The prose is written in the voice of the research team, with gene symbols in italics. It
reports the values that belong in a results section: two-sided $P$ values, effect sizes with their standard errors,
proportions as counts and percentages, and percentiles. Run identifiers, internal flags and machine paths are kept in
the result tables, the figure index and the supplementary document. The numerator and denominator of every proportion count the same units, and no table cell or section is
truncated or left empty. A result that
could not be obtained is stated with its reason. 

\paragraph{Figures} Every figure, including the methods' own figures, is saved at a resolution of at least 300~dpi.
Every caption follows the form of a figure legend, with five components:
\begin{itemize}
  \item a title;
  \item a description of each panel in reading order;
  \item the main observation;
  \item the essential statistics;
  \item the figure's provenance: the method's own figure, raw measured data that no method produced, curated
  databases, or a figure drawn by MCRN-agent from a named method's output.
\end{itemize}
Each method has a budget of figures per candidate: GITIII-AG 8, HoloNet 12, stMLnet 6 and CytoSignal unlimited. On a
study of several sections, a candidate's HoloNet maps, GITIII-AG sender plots and stMLnet networks are drawn on one
section; HoloNet contributes only its maps of communication-event hotspots, on one field of view, and GITIII-AG one
sender plot. Renoir draws one chart of its leading ligands per target and run, which is placed with the other
run-level figures in the supplementary document. Figures beyond the budget are listed in the figure index. A
figure that could not be drawn for lack of data is replaced by a statement of the reason.

\paragraph{Supplementary document} The supplementary document contains, in order:
\begin{enumerate}
  \item each combination's own top-ranked LR pairs, before any consensus, database or literature information is
  considered;
  \item the methods that could not answer the question, and why;
  \item a methods description detailed enough to reproduce the study: the data and their cell counts, the
  normalization, the integration methods that ran and their parameters, the target genes, and for every method its
  applicability, parameters, own top ten and figures, together with the running time, CPU and GPU hours and LLM cost
  of the study;
  \item the choice of the analysis context;
  \item the evidence-linked claims appendix, in which every statement made by an agent is listed with the evidence
  identifiers and table cells that code verified.
\end{enumerate}
When a study is archived, only the figures listed in the figure index are copied, and every link in both documents
is checked before the archive is written.

\subsection{Agent roles, prompts and thinking templates}\label{app:prompts}

MCRN-agent assigns each step of a study to an agent with its own role, tools and written rules
(Table~\ref{tab:agents}). The study-proposal, integration, CCI-analysis, database, literature-search and report
agents execute the corresponding computational procedures. In the case studies, the LLM agents used
Claude Opus 5.5 (\texttt{claude-opus-5-5}) through the Claude Agent SDK
\cite{anthropic2025agentsdk}, run through the machine's own Claude command-line client, with a low reasoning effort.
The supervisor and the repair proposer set no effort. Where the service completed a session with its fallback model
(Claude Opus 5, \texttt{claude-opus-5}), the provenance records the model that answered.

Every LLM agent runs in the same sandbox:
\begin{itemize}
  \item all built-in tools (shell, file access, web access and sub-agents) are removed, and only the agent's
  whitelisted tools are allowed;
  \item no settings file is loaded, and the working directory is a temporary folder;
  \item every tool call is audited after the session, and a call to any tool outside the whitelist voids the
  session's unvalidated output (for the reasoning agent, its claims and novelty assessment).
\end{itemize}
Every prompt file carries a name and a version, and the name, version and SHA-256 checksum of every prompt used are
recorded in the study's provenance. Below we reproduce the key rules of each LLM agent verbatim, with typography
adapted to \LaTeX{} and omitted text marked by bracketed ellipses.

\clearpage
\begin{table}[p]
\centering
\small
\caption{The agents of MCRN-agent. Limits are the defaults; every session is also capped in cost. The study-level literature and reasoning budgets are
derived from the number of reported candidates $N$ (Appendix~\ref{app:cost}).}
\label{tab:agents}
\begin{tabular}{@{}>{\raggedright}p{2.3cm}>{\raggedright}p{0.8cm}>{\raggedright}p{4.2cm}>{\raggedright}p{3.6cm}>{\raggedright\arraybackslash}p{3.9cm}@{}}
\toprule
Agent & LLM & Tools & Limits & Output \\
\midrule
Study proposal & No & Inspection of the user's files & --- & Proposed cohort, query and run options \\
Target resolution & Yes & Web search and web fetch (public addresses only) & 12 turns; up to two rounds & Program name, 25--30 candidate genes with role, defining status, direction and sources; queries run \\
Integration & No & Integration methods in pinned environments & --- & Imputed expression and its uncertainty \\
CCI analysis & No & Five CCI methods in pinned environments & --- & Harmonized candidates, consensus ranking \\
Database & No & Bundled knowledge base & --- & Stance and grade per resource; independence \\
Literature search & No & Europe PMC, PubMed; query templates & 3 requests s$^{-1}$ per service & Retrieved documents and open full texts \\
Literature judge & Yes & \texttt{submit\_judgement} only & 3 turns per document & Stance, strength, verbatim quotes, context, direction, kind of evidence \\
Reasoning & Yes & 14 read-only study tools; 3 submission tools & 32 turns per candidate & Evidence-linked claims; tiered plausibility assessment; novelty \\
Rigor reviewer & Yes & 7 read-only tools; the assessment under review; \texttt{submit\_rigor\_review} & 16 turns & Score of R1--R10, each problem with a verbatim sentence \\
Report & No & Result tables, verified claims, figures & --- & Results report and supplementary document \\
Chat assistant & Yes & 21 read-only tools; 3 request-only actions; run commands executed by code & 12 turns per message & Answer whose numbers are checked against the tool results \\
Supervisor & Yes & None & 1 turn; 3 per study & One of nine enumerated actions \\
Repair proposer & Yes & None & 1 turn; one per step and defect & A small patch to the pipeline's plumbing, applied only after code checks \\
\bottomrule
\end{tabular}
\end{table}
\clearpage

\paragraph{Target-resolution agent} The key rules of its system prompt are:
\begin{promptbox}
You map a natural-language description of a biological gene program to a list of human gene symbols, using web
search. Rules:\\
-- Use WebSearch/WebFetch to find authoritative sources that explicitly list the genes: curated gene set collections
(MSigDB, Gene Ontology, Reactome, KEGG), published signatures, or reviews.\\
-- Every gene you return must be explicitly listed or discussed as part of the program in at least one source you
return, and must cite that source's id. Do not add genes from memory without a source.\\
-- WHAT KIND OF GENE (this matters): the genes become a per-cell score that is later tested against cell-cell
communication, and every gene you return is REMOVED from the ligand-receptor features of that analysis. A
cell-surface RECEPTOR in the program removes the receiving side of the very signalling being tested, so build the
program from its DOWNSTREAM and EFFECTOR members -- transcription factors, enzymes, metabolic and intracellular
signalling genes, other intracellular markers of the state, and secreted genes the state produces -- NOT from the
cell-surface receptors that sit at the top of the pathway, even when those are the best-known markers. [\ldots] A
surface receptor may be included only when sources describe it as a DEFINING marker of the program (what the program
IS, not something merely associated with it) and at least two of your sources name it.\\
-- For each gene give `role' [\ldots], `defining' [\ldots] and `direction' (``up'' when the gene's expression RISES in
this state, ``down'' when the state represses it, e.g. a marker of the opposing state). The program becomes a score
that ADDS its genes' expression, so return genes that go up; a ``down'' gene is dropped and reported, never added to
the score.\\
-- Return AT LEAST \{min\_genes\} well-sourced candidates (up to \{max\_genes\}), best first. [\ldots] Run several
searches -- at least \{min\_queries\} different queries -- across different kinds of source (curated gene sets,
single-cell signatures of the state, reviews of its transcriptional programme) instead of stopping at the first one.\\
-- Reply with ONLY one JSON object matching the schema, no prose.
\end{promptbox}
The placeholders are 25, 30 and 4. The user turn gives the description, the species and, where known, the tissue
and disease. When the checks leave too few genes, a second round lists the genes already considered and asks for more.
The answer must validate against a JSON schema, and the deterministic checks of Appendix~\ref{app:input} follow.

\paragraph{Literature-judge agent} The judge is called once per retrieved document. It receives the relationship
(ligand, receptor, target and their synonyms, and the receiver cell type), the citation, and the text described in
Appendix~\ref{app:lit}. It is not told the direction that the study observed. Key rules of its prompt:
\begin{promptbox}
Classify whether the text (abstract, or abstract plus the passages of the open-access full text that name the
ligand, receptor or target) is evidence about the given ligand--receptor $\rightarrow$ target relationship in the
given receiver cell type. Call \texttt{submit\_judgement} exactly once.\\[2pt]
\texttt{quote}: an exact, verbatim span copied from the text that justifies the stance (character-for-character; no
paraphrase, no ellipsis). Use an empty quote only for \texttt{unrelated}.\\[2pt]
\texttt{additional\_quotes} [\ldots] List the other verbatim sentences of THE SAME PAPER that carry those parts
[\ldots] Never take a sentence from anywhere but the text you were given, and never combine papers.\\[2pt]
The paper need not be in this study's disease, tissue or species [\ldots] do NOT downgrade it, and do NOT use
\texttt{context\_dependent} merely because the disease or species differs. What you must do is LABEL it [\ldots]\\[2pt]
You are not told which direction the spatial analysis found, on purpose: record only what the text states. The engine
compares your \texttt{regulation\_direction} with the observed direction deterministically.\\[2pt]
A ligand--receptor pair naming the target. [\ldots] That is not evidence that the ligand or receptor regulates the
\emph{expression} of the target: \texttt{unrelated}, unless the same sentence states that the target's expression /
level changes because of the ligand or receptor.\\[2pt]
A perturbation whose readout includes the target is evidence, even when the ligand/receptor and the target are written
side by side and even when the target appears among several readouts. [\ldots] The target's synonyms count as the
target.\\[2pt]
\texttt{contradicts} needs a link. Use \texttt{contradicts} only when the quoted sentence names the ligand or receptor
AND the target [\ldots] and reports that they are NOT related [\ldots]\\[2pt]
Label from the quote, not from the paper's reputation or your prior knowledge. [\ldots] \texttt{experimental} whose
quote contains no experimental wording is downgraded [\ldots]
\end{promptbox}
A quote of fewer than 12 characters, or one that is not found verbatim in the text, is rejected inside the submission
tool, and the judge is asked to resubmit. The label checks of Appendix~\ref{app:lit} are then applied by code and can
only weaken the judgment.

\paragraph{Reasoning agent} The reasoning agent works on one candidate per session. Its system prompt fixes what it may
and may not do. Key rules:
\begin{promptbox}
Never compute biological or statistical scores yourself, never modify results, never invent missing results, never
annotate cells, never create or assume spatial neighbours across sections/slides [\ldots]\\[2pt]
A database or prior used by a method for inference (\texttt{used\_for\_inference=true}, \texttt{independent=false})
is never independent validation.\\[2pt]
Upstream outputs marked ``pending'' are unknown, not negative. Say ``pending'', do not guess.\\[2pt]
Never write a digit in the text. Every number [\ldots] must appear as a placeholder \{0\}, \{1\} [\ldots] indexing
into numeric\_refs, one reference per number; the engine renders the value from the cited cell. A claim containing a
bare number is rejected, even if the number happens to be correct.\\[2pt]
Never write ``not previously reported'' or ``novel'' as a fact. Write what was searched and that no evidence was
found [\ldots]\\[2pt]
Match uncertainty language to the tier, state every extrapolation (cell type, tissue, species, gene family), and
never present the study's spatial/model association as proven signaling.
\end{promptbox}
Its task prompt imposes a thinking template for the plausibility assessment of the chain ``sender cell type
$\rightarrow$ ligand $\rightarrow$ receptor on the receiver $\rightarrow$ intracellular signaling $\rightarrow$
transcription factor(s) $\rightarrow$ target gene / program''. The template has five parts.
\begin{enumerate}
  \item \emph{Gather first.} Read what the analyses observed for the candidate (observed direction,
  reproducibility, senders and flags), together with its database and literature evidence. Always read the
  literature around the candidate in four views: ligand $\rightarrow$ target, receptor $\rightarrow$ target, the
  target's own function, and the LR pair's function. Then read the evidence about the same genes retrieved for other
  candidates, and the curated signaling routes from the receptor to the target.
  \item \emph{Connect the views.} Decide whether the four views join up, and record every connection with the
  evidence it rests on. When no paper reports the pair acting on the target, look for a two-step bridge: a paper
  reporting that the ligand or receptor drives a \emph{state} of the receiver (for example M2 polarization), and a
  paper reporting that the target marks that same state. Such a bridge indicates, but never establishes, the
  relationship, and one half alone is not a verdict.
  \item \emph{Regulatory direction, always.} State the observed direction as an association, classify each evidence
  item as concordant, discordant or unsigned, and report the net sign of any route. Unsigned evidence supports only
  the existence of a link.
  \item \emph{Argue from databases, literature and biology, never from this study's computation:}
\end{enumerate}
\begin{promptbox}
Do NOT name a method or a method x imputation combination [\ldots] Do NOT give a rank, a percentile, a detection
count (``detected 0 of 1''), a coefficient, a LASSO value, a Fisher z, an effect size, a \emph{P} or any other number
this study computed. Do NOT describe the analysis (``the spatial association'', ``not selected by'', ``the model
fitted''). DO write about the ligand, the receptor, the target and the biology connecting them, citing the database
rows and the papers by their evidence ids. [\ldots] A submission whose text breaks this is returned to you with the
offending sentence quoted.
\end{promptbox}
\begin{enumerate}
  \setcounter{enumi}{4}
  \item \emph{Choose the tier the evidence supports}, from the ladder:
\end{enumerate}
\begin{promptbox}
\texttt{established} -- the interaction and/or its link to the target is DIRECTLY reported, by evidence that is
independent [\ldots] A single database row is never \texttt{established}.\\[2pt]
\texttt{implied} -- no direct report, but literature implies it [\ldots] Write explicit step-by-step reasoning in which
EVERY step cites the evidence id(s) it rests on [\ldots] and fill \texttt{extrapolation} for each step that transfers a
finding [\ldots]\\[2pt]
\texttt{pathway\_hypothesis} -- nothing in the literature; reason along the biological pathway ligand
$\rightarrow$ receptor $\rightarrow$ intracellular signaling $\rightarrow$ TF $\rightarrow$ target, using ONLY hops
returned by \texttt{find\_pathway\_route} [\ldots] never describe an inhibitory or sign-ambiguous hop [\ldots] as
activating [\ldots] identify the weakest hop in \texttt{weakest\_link} [\ldots] and give a concrete experiment that
would test it.\\[2pt]
\texttt{no\_route} -- no supporting evidence and no route: say ``no supporting route found in the searched sources''.
\end{promptbox}
The submitted assessment is verified by code. Every evidence identifier and every pathway hop must exist in the
cache. The tier is capped at the tier that the evidence supports and can only be lowered. The confidence is computed
rather than chosen, and every number is rendered from the table cell it cites.

\paragraph{Rigor-reviewer agent} The reviewer runs in a separate session that cannot see the author's transcript:
\begin{promptbox}
Another agent wrote a tiered biological assessment [\ldots] You did not write it and you cannot see how it was
written. Your job is to judge whether it reads reasonable and scientifically rigorous, item by item, against the
rubric below.\\[2pt]
You never edit the assessment, compute scores, change tables, or add evidence.\\[2pt]
\texttt{major} only when the problem would mislead a scientist about the conclusion or its strength. Quote the exact
sentence (verbatim) for every \texttt{minor} or \texttt{major}.
\end{promptbox}
The rubric has ten items, each scored \emph{pass}, \emph{minor} or \emph{major}:
\begin{itemize}
  \item R1, citations: no uncited facts;
  \item R2, the strength of the wording matches the strength of the evidence;
  \item R3, correlation versus causation: a spatial or model association is never stated as proven signaling;
  \item R4, explicit extrapolation;
  \item R5, alternative explanations, using the study's own artifact checks;
  \item R6, internal consistency of direction, method attribution and counts with the tables;
  \item R7, the mechanistic coherence of every hop, including its sign;
  \item R8, a falsifiable validation;
  \item R9, no overreach beyond the receiver and the target;
  \item R10, clarity of the chain from sender to target.
\end{itemize}
Code checks that every item is scored exactly once and that every quoted sentence occurs in the material
shown to the reviewer. Appendix~\ref{app:reason} describes how code and reviewer scores are combined.
The revision prompt requires the new session to address every major issue, to change the tier only when
the evidence requires it and never to strengthen wording. Where the session judges an issue to be wrong,
it keeps its text and says why.

\paragraph{Chat assistant} The chat assistant answers the user's questions about a running study through 21
read-only tools: the reasoning agent's fourteen study tools and seven tools that read the study's state, progress and
documents. It also has three actions that only file a request: approving a gate, requesting a reasoning pass, and
requesting a rebuild of the report. Options are changed through plain commands that the engine parses. Key rules:
\begin{promptbox}
You cannot run analyses, compute or change any score, rank, group, class, evidence item or claim, and you cannot edit
files.\\[2pt]
Never invent results. If a tool says something is pending, NOT\_APPLICABLE or missing, say exactly that.\\[2pt]
Numbers you mention must come from tool results in this message; name the table/candidate they came from. If you have
not read a number, do not state one.\\[2pt]
\texttt{approve\_gate(gate)}: ONLY when the reviewer explicitly tells you to approve that gate in their latest message
[\ldots] Never approve on your own initiative, never infer approval from praise.
\end{promptbox}
For a failure, the assistant follows a fixed order:
\begin{enumerate}
  \item which step is blocking;
  \item what that step recorded, in its own words;
  \item the measured numbers behind it;
  \item the remedy: what happened, the change to make, what it invalidates, and the command.
\end{enumerate}
It also states that applying the remedy is the user's decision. Every number and identifier in a reply is checked by
code against the tool results of that turn, and annotated as verified, derived, not found or contradicted. Commands
given in words (pause, resume, stop, approve, cancel a method, change an option) are recognized and carried out by
code, without the model.

\paragraph{Supervisor agent} The supervisor is consulted only when a failed job matches none of the deterministic
recovery rules. It has no tools and receives facts already read for it: the failed step, the step's recorded
message, the job accounting and the ends of the logs. Key rules:
\begin{promptbox}
You are given facts that were already read for you. You have no tools and you cannot run anything.\\[2pt]
You may NOT propose anything else: no command, no code, no number, no parameter, no gene set, no method change, no
cohort change, no edit to the pipeline's source. Those are the user's decisions and are not yours to make.\\[2pt]
You never state a scientific result, and you never change one.
\end{promptbox}
Its answer must be one JSON object that names one of nine actions:
\begin{itemize}
  \item escalate memory;
  \item escalate wall-clock time;
  \item retry the stage;
  \item discard a partial artifact;
  \item retire a stale cache;
  \item move the controller job;
  \item exclude the run;
  \item report a bug;
  \item ``cannot tell'', which the prompt calls ``the right one whenever you are unsure''.
\end{itemize}
Any other answer is read as ``cannot tell''. The chosen action is executed by the same bounded code as the
deterministic rules.

\paragraph{Repair proposer} The repair proposer is a debugger, not a scientist. It is consulted only for a mechanical
defect that no rule covers, such as a crash, a wrong path, a mis-wired parameter or a parsing error. It has no tools
and receives the reproduced failure. It answers with one patch, written as exact replacements of text in named files,
with no field for a command, a deletion, a rename or a new file. The patch is applied in an isolated copy of the
source, the failing step is re-run there, and the project's own tests must pass. Only then is the patch checked a
second time against the live source and applied, with a reverse patch and the checksum of every file before and after
(Appendix~\ref{app:arch}). The boundary is a whitelist of files and configuration keys rather than a judgment, because
the project's tests cannot tell a mechanical repair from one that changes a result.

\subsection{Computational cost}\label{app:cost}

MCRN-agent records the LLM usage of every agent call, as reported by the Claude Agent SDK, together with the
wall-clock time of every step and the resources of every job, and prints them in the supplementary document of the
report. Every agent session runs under a cap on its number of turns and on its cost (Table~\ref{tab:agents}), and the
study-level budgets of the literature judge and of the reasoning agent are derived from the number of reported
candidates $N$, so that the cost of a study is bounded before it runs. Most of the LLM usage is the literature judge,
which reads every retrieved document, with the open-access full text where one exists; a gene-program study uses more,
because three member genes are searched for each candidate. The LLM usage of each case study stayed within the weekly
usage limit of a personal Claude Max subscription (US\$100 per month).

Compute ran on an academic SLURM cluster. The most demanding method was stMLnet, whose memory and running time grow
with the gene background of a full-transcriptome imputation.

\subsection{Datasets and case studies}\label{app:data}

\paragraph{Breast cancer} The breast cancer data are the human breast cancer section profiled on the Xenium platform
by Janesick et al. \cite{janesick2023xenium}, with a 313-gene panel, of which 307 genes are also in the paired
scRNA-seq. The section was segmented with BIDCell \cite{fu2024bidcell} and annotated into 18 cell types, as
distributed with the GITIII-AG tutorial \cite{gitiiiag}. It comprises 103,209 cells, whose expression is provided as
library-size-normalized, $\log_2$-transformed values; MCRN-agent recovered the counts exactly
(Appendix~\ref{app:input}). The paired single-cell reference, from the same publication, comprises 30,365 cells and
18,082 genes, provided as raw counts with the publication's own cell-type annotation. In this case study, the
receiver cells were the union of the Macrophage and
CD163$^{+}$ Macrophage labels (11,783 cells), mapped to the scRNA-seq labels through a label map. The cohort has one
sample. The target was the gene \textit{MRC1}, which the panel measures, so no target resolution was needed and every
method, Renoir and stMLnet included, analyzed \textit{MRC1} itself. GITIII-AG ran in the model-first mode, training
its model on the measured panel and using the integrated expression for its LR analysis; the other four methods ran on
the integrated expression.

\paragraph{Alzheimer's disease} The Alzheimer's disease data come from SEA-AD \cite{gabitto2024seaad}. The IST data
are MERFISH (MERSCOPE) sections of the middle temporal gyrus, measured on a 140-gene panel: 366,272 cells in 69
sections from 27 donors, provided as counts and annotated into 24 subclasses. The paired data are single-nucleus
RNA-seq of the same donors: 35,483 genes, provided as log-normalized values with raw counts, and annotated into the
same 24 subclasses. Three of the 27 donors (H20.33.001, H21.33.013 and H21.33.021), whose donor-level metadata, such as sex,
disagreed between the two modalities or between sections, were excluded when the cohort was assembled; MCRN-agent's
own quality control reports such conflicts as warnings.

For the AD case study, we selected one section from each of four donors: the section with the most Microglia-PVM
cells of each of the four donors with the most such cells. The sections were
\begin{itemize}
  \item \texttt{H21.33.001.Cx22.MTG.02.007.1.01.03} (10,480 cells, 1,489 Microglia-PVM);
  \item \texttt{H20.33.004.Cx26.MTG.02.007.1.02.04} (6,599 cells, 1,420 Microglia-PVM);
  \item \texttt{H21.33.028.CX28.MTG.02.007.1.01.01} (4,427 cells, 1,081 Microglia-PVM);
  \item \texttt{H20.33.040.Cx25.MTG.02.007.1.01.04} (8,917 cells, 883 Microglia-PVM),
\end{itemize}
30,423 cells in all. Each section was paired with its own donor's single-nucleus RNA-seq (62,550 nuclei in total), and
each donor was analyzed as one sample.

The target was the phenotype ``AD associated microglia immune activation''. Over two search rounds, the
target-resolution agent proposed 27 candidate genes, of which 17 were removed:
\begin{itemize}
  \item seven that were not expressed specifically by the receiver cells;
  \item four that no source that was read named;
  \item four receptors;
  \item two whose expression falls in this state, \textit{P2RY12} and \textit{CX3CR1}.
\end{itemize}
\textit{ITGAX} was kept as a receptor that defines the program. None of the ten genes is on the panel, so the target
was imputed under every integration method and GITIII-AG ran in the impute-first mode. The representative member gene
was \textit{APOE} (Spearman $\rho=0.66$ with the program score).

\paragraph{Analysis settings} In both studies, integration covered the entire scRNA-seq reference.
The panel-only control was not run. Each ballot contained up to ten pairs. GITIII-AG was the preferred
method, with $\delta=0.10$ and a weight of 1.1 (Appendix~\ref{app:rank}).

\end{document}